\documentclass[aps,prl,reprint,superscriptaddress,nofootinbib,nobibnotes,longbibliography]{revtex4-2}

\usepackage[T1]{fontenc}
\usepackage{amsmath,amssymb,amsthm,mathtools,mathrsfs}
\usepackage{graphicx}
\usepackage[colorlinks=true,citecolor=blue,linkcolor=blue,urlcolor=blue]{hyperref}

\hypersetup{pdftitle={No-go theorems for optimal quantum error correction with unknown noise}}
\usepackage{microtype}
\newtheorem{theorem}{Theorem}
\AddToHook{env/theorem/begin}{\interlinepenalty=10000\relax}
\begin{document}
\microtypesetup{activate=false}
\title{No-go theorems for optimal quantum error correction with unknown noise}

\makeatletter
\let\singleauthornote\frontmatter@footnote
\newcommand{\separateauthornotes}[1]{%
  \begingroup
  \def\@join##1##2##3{%
    \if\relax\detokenize{##2}\relax\else ##2\comma@space\fi
    \singleauthornote{##3}}%
  #1\endgroup}
\AddToHook{cmd/doauthor/before}{\let\frontmatter@footnote\separateauthornotes}
\makeatother
\author{Caisheng Cheng}
\thanks{These authors contribute equally to this work.}
\email{ccs112202@mail.ustc.edu.cn}
\affiliation{Hefei National Laboratory for Physical Sciences at Microscale and Department of Modern Physics, University of Science and Technology of China, Hefei, Anhui, China}
\affiliation{Shanghai Branch, CAS Centre for Excellence and Synergetic Innovation Centre in Quantum Information and Quantum Physics, University of Science and Technology of China, Shanghai 201315, China}
\affiliation{Shanghai Research Center for Quantum Sciences, Shanghai 201315, China}

\author{Chenxu Li}
\thanks{These authors contribute equally to this work.}
\affiliation{Center for Quantum Information, Institute for Interdisciplinary Information Sciences (IIIS), Tsinghua University, Beijing 100084, China}

\begin{abstract}
Quantum error correction can protect quantum information without identifying the error that occurred.
For a fixed code, we show that no deterministic quantum protocol using a bounded number of queries can attain the optimal entanglement fidelity for every unknown noise channel.
Allowing a small additive loss $\delta>0$ in fidelity makes the task possible with finitely many queries, at a cost exponential in the number of physical qubits.
For any known encoding of $k\geq1$ logical qubits into $n>k$ physical qubits, the optimal number of additional queries is $\Theta(4^n/\delta^2)$.
The same scaling holds for the worst-case entanglement fidelity.
We believe our no-go results indicate that high-performance quantum error correction requires the receiver to acquire information about the noise or to rely on prior constraints on its structure.
\end{abstract}
\maketitle
\microtypesetup{activate=true}
\raggedbottom

\emph{Introduction}---Quantum error correction has extended the lifetime of quantum information stored in superconducting cavities~\cite{Ofek2016,Hu2019,Gertler2021,Sivak2023,Brock2025}.
In experiments with surface and color codes, increasing the code distance has reduced the logical error rate per round~\cite{GoogleQuantumAI2023Scaling,GoogleQuantumAI2025Threshold,Lacroix2025Color,Eickbusch2025Dynamic,Bluvstein2026}.
In a stabilizer code, the syndrome guides the choice of correction~\cite{Cramer2016,Egan2021,RyanAnderson2021,Krinner2022} and, for Pauli noise, reveals no information about the encoded state~\cite{Calderbank1996Codes,Gottesman1997Stabilizer}.
Errors that act identically on the code space need never be distinguished~\cite{Dennis2002Memory,Terhal2015Memories}.
When the same recovery corrects every error in a set, it also corrects any mixture of them, regardless of their probabilities~\cite{Knill1997QEC}.
If we can correct errors without knowing which one occurred, how much do we need to know about the noise process that produces them?

The probabilities matter when errors with the same syndrome require different corrections.
Consider two Pauli errors that differ by a nontrivial logical Pauli operator~\cite{Kitaev2003Anyons} and occur with probabilities $p$ and $1-p$.
Undoing the more likely error maximizes the probability of successful correction.
For general Pauli noise, we group errors with the same syndrome by their logical action and correct the most probable class~\cite{Bravyi2014Decoding,Chubb2021Models,Pelchat2013,Fischer2024}.
Bias and correlations can change this choice~\cite{Tuckett2020Thresholds,Higgott2023,Bluvstein2024,Darmawan2025,Darmawan2018}.
For coherent noise, however, amplitudes associated with the same syndrome can interfere~\cite{Bravyi2018,Huang2019,Beale2018}.
To assess recovery for arbitrary noise, we test how well it preserves entanglement~\cite{Schumacher1996}, as in studies of bosonic codes~\cite{Albert2018,Schlegel2022,Li2021}.
We encode and transmit half of a maximally entangled pair, keeping the reference inaccessible to the decoder.
After decoding, the probability of projecting the pair onto its initial state is the entanglement fidelity for the maximally mixed logical input.
For a fixed code and known noise, the maximum of this fidelity over all decoders gives our benchmark~\cite{Fletcher2007Recovery,Zheng2024Codes}.

Even partial knowledge of the noise can guide decoding~\cite{Kay2014Thresholds}.
Codes and decoders can be tailored to a known dephasing bias~\cite{Tuckett2018Bias,Tuckett2019Bias,BonillaAtaides2021XZZX,Putterman2025}, and a recovery can be optimized over a family of noise models~\cite{Kosut2008}.
The receiver can also learn from error correction itself.
A syndrome guides the correction in one run, and the statistics of many runs help us interpret that same syndrome.
For some Pauli channels, these statistics determine the physical error rates~\cite{Wagner2021Estimation,Wagner2022Pauli}.
They may determine the logical error probabilities even when the physical rates cannot be inferred uniquely~\cite{Wagner2023Logical,Zheng2026Syndromes}.
Syndrome records help calibrate decoding weights~\cite{Huo2017,Spitz2018,Remm2026Syndromes,Takou2025Graphs} and train neural decoders in simulations~\cite{Torlai2017,Baireuther2018,Maskara2019,Baireuther2019} and experiments~\cite{Bausch2024}.
For the two Pauli errors above, however, every value of $p$ gives the same syndrome record.

To learn $p$, the receiver can send half of a fresh maximally entangled pair through the encoder and the same memoryless channel.
This time the receiver keeps the reference.
The two errors produce orthogonal joint states, so a joint measurement identifies the error on each probe.
Knowing whether $p>1/2$ suffices to choose an optimal correction.
Yet every finite sequence of these outcomes can occur for values of $p$ on either side of $1/2$.
More generally, additional queries allow one to estimate Pauli error statistics~\cite{Flammia2020Estimation,Harper2020Noise,Harper2021Sparse,Flammia2021Population}, selected channel properties~\cite{Chen2022Estimation,Seif2026Learning,Caro2024,Kunjummen2023,Levy2024}, or the entire channel to a prescribed accuracy~\cite{Mele2026}.
The receiver may also store the probe outputs in a quantum memory~\cite{Huang2021,Huang2022} and process them jointly with the noisy data without first estimating the channel~\cite{Bisio2010Learning,Chiribella2009Networks}.
One natural target is the Petz recovery map, or transpose channel~\cite{Ng2010,Biswas2024Petz}, which achieves near-optimal fidelity~\cite{Barnum2002Recovery,Zheng2025GKP,Li2025Condition}.
Even then, finitely many queries cannot implement this map exactly for all channels~\cite{Li2026Petz}.
In optimal quantum error correction, however, the receiver is free to choose any decoder that attains the maximum fidelity.
Can a single deterministic protocol use finitely many additional queries to attain this maximum for every noise channel?

In this work, we show that no deterministic quantum protocol with a finite bound on the number of additional queries can achieve optimal quantum error correction for every unknown noise channel.
This result, conjectured for quantum circuits~\cite{Cheng2026Switch}, holds even when the queries have no fixed causal order.
Allowing a small additive loss $\delta>0$ in fidelity makes the task possible.
For any known encoding of $k\geq 1$ logical qubits into $n>k$ physical qubits, $\Theta(4^n/\delta^2)$ additional queries are necessary and sufficient to achieve an entanglement fidelity within $\delta$ of the optimum uniformly over all noise channels.
The same scaling holds for the worst-case entanglement fidelity, obtained by minimizing over all logical inputs for each decoder~\cite{Beny2010Conditions,Beny2011Simulation}.
At fixed high accuracy, the cost grows exponentially with the number of physical qubits even for a single logical qubit.
We believe our no-go results indicate that high-performance quantum error correction requires the receiver to acquire information about the noise or to rely on prior constraints on its structure.

\emph{Optimal quantum error correction with unknown noise}---%
Let $V\colon\mathcal H_L\to\mathcal H_B$ be a known isometry encoding $k\geq1$ logical qubits into $n>k$ physical qubits.
To test the transmission, we apply $\mathcal V(\rho)=V\rho V^\dagger$ to half of a maximally entangled pair $L'L$ and send the encoded state through the noise channel $\mathcal N\colon B\to B$.
The receiver applies a decoding channel $\mathcal D\colon B\to L$ without access to the reference $L'$.
The probability of projecting the decoded pair onto its initial state is the entanglement fidelity $F_{\mathrm e}(\mathcal D\circ\mathcal N\circ\mathcal V)$.
When $\mathcal N$ is known, the receiver can optimize the decoder for that channel, attaining $F_{\mathrm{opt}}(\mathcal N)=\max_{\mathcal D}F_{\mathrm e}(\mathcal D\circ\mathcal N\circ\mathcal V)$.

When $\mathcal N$ is unknown, the receiver must choose a single deterministic protocol $\mathfrak S$ for all noise channels.
We allow up to $q$ additional uses of the same memoryless channel per branch of the protocol, counting each use as one query.
This count includes queries made before the data arrive.
The receiver may query $\mathcal N$ on any state of $B$, possibly entangled with a quantum memory.
Each query returns only the channel output, which the receiver can use to choose subsequent inputs or retain for joint processing with the noisy data.
Averaging over all internal measurement outcomes yields the decoder $\mathcal B_{\mathcal N}=\mathfrak S(\mathcal N,\ldots,\mathcal N)$.
Thus the same protocol can implement different decoders for different noise channels.

For a given tolerance $\delta\geq0$, we require $\mathcal B_{\mathcal N}$ to achieve an entanglement fidelity within $\delta$ of $F_{\mathrm{opt}}(\mathcal N)$ for every noise channel $\mathcal N$,
\begin{equation}
  \sup_{\mathcal N:B\to B}
  \bigl[F_{\mathrm{opt}}(\mathcal N)
  -F_{\mathrm e}(\mathcal B_{\mathcal N}\circ\mathcal N\circ\mathcal V)\bigr]\leq\delta .
  \label{eq:loss}
\end{equation}
The query complexity $Q_{\mathrm{QEC}}(k,n,\delta)$ is the smallest number of additional queries with which a quantum circuit can satisfy Eq.~\eqref{eq:loss}.
If no such circuit exists, we set $Q_{\mathrm{QEC}}=\infty$.
To rule out a universally optimal protocol at $\delta=0$, it suffices to consider noise channels that the code can correct perfectly.
For each such channel, $F_{\mathrm{opt}}(\mathcal N)=1$, so Eq.~\eqref{eq:loss} requires the decoded pair to return to its initial maximally entangled state with certainty.
Since the joint output determines the logical channel uniquely, this is equivalent to $\mathcal B_{\mathcal N}\circ\mathcal N\circ\mathcal V=\mathrm{id}_L$.
A perfect decoder exists for each of these channels.
The question is whether a single protocol can implement the required recovery for every one of them with finitely many queries.

\emph{Impossibility of optimal quantum error correction}---%
No finite number of queries suffices.

\begin{theorem}\label{thm:exact}
For any known encoding of $k\geq1$ logical qubits into $n>k$ physical qubits, no deterministic quantum protocol using a bounded number of queries can achieve optimal quantum error correction for every unknown noise channel, even with no prescribed causal order among the queries.
\end{theorem}

Consider two perfectly correctable channels for which the same syndrome calls for different logical corrections.
Since $n>k$, choose an isometry $V_1$ into $B$ with $V^\dagger V_1=0$.
For $b=0,1$, let $W_b$ exchange $V|\psi\rangle$ and $V_1 Z_1^b|\psi\rangle$ for every $|\psi\rangle$ and fix the orthogonal complement.
Here $Z_1$ acts on the first logical qubit.
For $\mathcal N_b(X)=(X+W_b XW_b^\dagger)/2$,
\begin{equation}
 \mathcal N_b(V\rho V^\dagger)
 =\tfrac12 V\rho V^\dagger+\tfrac12 V_1 Z_1^b\rho Z_1^b V_1^\dagger .
 \label{eq:copies}
\end{equation}
The syndrome reveals whether the state moved to the orthogonal copy. Knowing $b$, the receiver can undo $Z_1^b$ there.

With the other qubits fixed, a transfer gives $V_1|+\rangle$ both for $|+\rangle$ under $\mathcal N_0$ and for $|-\rangle$ under $\mathcal N_1$.
Since each target is pure, both terms in Eq.~\eqref{eq:copies} must decode to it.
A common decoder would have to send the same state to orthogonal outputs.

Queries can yield different decoders, but each channel contains $\mathrm{id}_B$ with weight $1/2$.
A deterministic supermap is linear in each slot and maps every tuple of channels to a channel~\cite{Wechs,Quintino}.
Expanding all $q$ slots gives both decoders a common component $\mathcal D_0=\mathfrak S(\mathrm{id}_B,\ldots,\mathrm{id}_B)$ of weight $2^{-q}$.
The data still undergo $\mathcal N_b$.
By nonnegativity of each term in the Bell failure probability,
\begin{equation}
 1-F_{\mathrm e}(\mathcal B_{\mathcal N_b}\circ\mathcal N_b\circ\mathcal V)
 \geq 2^{-q}\big[1-F_{\mathrm e}(\mathcal D_0\circ\mathcal N_b\circ\mathcal V)\big] .
 \label{eq:common}
\end{equation}
Optimality at finite $q$ would therefore force $\mathcal D_0$ to correct both channels perfectly, a contradiction.
We give the full proof for deterministic supermaps in Secs.~S1 and S2 of the Supplemental Material~\cite{SupplementalMaterial}.

\emph{Approaching optimal quantum error correction}---%
The contradiction in Eq.~\eqref{eq:common} requires only that $2^{-q}>0$.
At finite accuracy the size of this weight matters.
On a probe the receiver can choose $V|+\rangle$.
One transfer then identifies $b$, since a logical $X_1$ measurement distinguishes $V_1|+\rangle$ from $V_1|-\rangle$.
If all $q$ probes stay in the code, with probability $2^{-q}$, the receiver guesses $b$ uniformly.

On the data the receiver measures only the syndrome and uses the inferred $b$ to correct a transfer.
A wrong guess leaves a logical $Z_1$ precisely when the data are transferred.
Since $Z_1$ takes the Bell state to an orthogonal state, the loss is $2^{-q}/4$.
For this pair $O(\log(1/\delta))$ queries suffice.
For arbitrary noise the cost at fixed high accuracy is exponential in $n$.

\begin{theorem}\label{thm:approx}
For any known encoding with $n>k\geq1$ and $0<\delta\leq1/4$,
\begin{equation}
 Q_{\mathrm{QEC}}(k,n,\delta)=\Theta\!\left(\frac{4^n}{\delta^2}\right).
 \label{eq:rate}
\end{equation}
The lower bound holds for all deterministic supermaps.
Parallel queries suffice for the upper bound.
\end{theorem}

In Eq.~\eqref{eq:copies} measuring which copy is occupied preserves every logical superposition.
When the two subspaces carry amplitudes of the same qubit with a common environment record, this measurement destroys their relative phase.

Split $B$ into equal halves and write $d=2^k$, $d_B=2^n$, $\ell=d_B/d-1$.
For $0<a\leq1$ choose the first $\ell$ Kraus operators of $\mathcal N_U\circ\mathcal V$ as
\begin{equation}
 K_s|0,j\rangle=\frac{A_s|j\rangle}{\sqrt\ell},\qquad
 K_s|1,j\rangle=\frac{a\,U_s|j\rangle}{\sqrt\ell}.
 \label{eq:coherence}
\end{equation}
Here $j$ indexes the remaining qubits.
The $A_s|j\rangle$ form a known orthonormal set in the first half, and the $U_s|j\rangle$ are the $h=(d_B-d)/2$ columns of an unknown isometry $U$ into the second.
A final Kraus operator sends $|1,j\rangle$ to $\sqrt{1-a^2}\,C|j\rangle$ in a known orthogonal copy in the first half and annihilates $|0,j\rangle$.
On $B$ the noise first dephases between the code and its orthogonal complement, leaving the latter intact.

For $|+,j\rangle$ the population in the second half is $a^2/2$, but the coherence between the halves is linear in $a$.
Knowing $U$, the receiver can coherently map $A_s|j\rangle$ and $U_s|j\rangle$ back to $|0,j\rangle$ and $|1,j\rangle$ for each $s$.
The decoder $\mathcal D_U$ also maps $C|j\rangle$ to $|1,j\rangle$, leaving only dephasing,
\begin{equation}
 (\mathcal D_U\circ\mathcal N_U\circ\mathcal V)(\rho)
 =\tfrac{1+a}{2}\rho+\tfrac{1-a}{2}Z_1\rho Z_1 .
 \label{eq:dephasing}
\end{equation}

Reversing the sign of $U$ reverses the coherence at fixed populations. On a Bell pair this amounts to applying $Z_1$ to the reference.
For any fixed decoder the fidelities $f_\pm=F_{\mathrm e}(\mathcal D\circ\mathcal N_{\pm U}\circ\mathcal V)$ are thus probabilities of orthogonal Bell outcomes on the same state, so $2f_+-1\leq f_+-f_-$.
Before decoding, the two joint states differ by an operator with nonzero eigenvalues $\pm a/\ell$, each $\ell$ times.
Their trace distance $a$ bounds $f_+-f_-$, so Eq.~\eqref{eq:dephasing} attains the optimum $(1+a)/2$.

How much of the gain $a/2$ over complete dephasing can $q$ queries retain?
Set $\mathcal D=\mathcal B_{\mathcal N_U}$ for both signs, changing only the data channel in $f_-$.
The difference involves all $h$ column pairs.
Take $U$ to be the first $h$ columns of a unitary drawn from Haar measure.

We rotate each column in turn toward the same unused column.
Haar invariance relates the mean difference to derivatives of the decoder Kraus operators.
The shared column lets us apply trace preservation once to the entire sum.
Each derivative is a sum over query slots.
After the Kraus sum and output trace, cross terms in the squared norm vanish as mixed derivatives of the normalization for independently rotated slots.
The diagonal terms sum to at most $qa^2$, giving $h|\mathbb E_U(f_+-f_-)|\leq a^2\sqrt q$.
One factor of $a$ comes from the transmitted coherence and the other from differentiating a query amplitude. Hence
\begin{equation}
\begin{aligned}
 \delta &\geq \tfrac{1+a}{2}-\mathbb E_U f_+\\
 &\geq \tfrac12\big[a-\mathbb E_U(f_+-f_-)\big]
 \geq \frac a2\left(1-\frac{a\sqrt q}{h}\right).
\end{aligned}
\label{eq:gain}
\end{equation}
For $a=4\delta$, retaining half the gain requires $q\geq h^2/(64\delta^2)$, where $h\geq d_B/4$.

To estimate coherences for arbitrary noise, the receiver keeps the reference of a Bell probe $\Phi_L$ and encodes the other half.
The joint output $\rho_{L'B}=[\mathrm{id}_{L'}\otimes(\mathcal N\circ\mathcal V)](\Phi_L)$ determines the score of any decoder via its effect $E_{\mathcal D}=(\mathrm{id}_{L'}\otimes\mathcal D^\dagger)(\Phi_L)$,
\begin{equation}
 F_{\mathrm e}(\mathcal D\circ\mathcal N\circ\mathcal V)=\operatorname{Tr}(E_{\mathcal D}\rho_{L'B}).
 \label{eq:effect}
\end{equation}
Keyl's collective measurement~\cite{Keyl,OW} on $q$ copies prepared in parallel gives an estimate $\widehat\rho$ with mean squared Hilbert--Schmidt error at most $2dd_B/q$.
Choose the decoder maximizing the estimated score.
Let $E$ be its effect and $E_*$ an optimal effect for $\rho_{L'B}$.
Since $0\leq E_{\mathcal D}\leq I$ and $\operatorname{Tr}E_{\mathcal D}=d_B/d$, we have $\|E_*-E\|_2^2\leq2d_B/d$.
Optimality on $\widehat\rho$ and Cauchy--Schwarz give
\begin{equation}
\begin{aligned}
 &F_{\mathrm{opt}}(\mathcal N)-F_{\mathrm e}(\mathcal B_{\mathcal N}\circ\mathcal N\circ\mathcal V)\\
 &\quad\leq\mathbb E\operatorname{Tr}[(E_*-E)(\rho_{L'B}-\widehat\rho)]\\
 &\quad\leq\sqrt{\frac{2d_B}{d}\,\mathbb E\|\widehat\rho-\rho_{L'B}\|_2^2}
 \leq\frac{2d_B}{\sqrt q}.
\end{aligned}
\label{eq:est}
\end{equation}
The $1/d$ in the effect bound cancels the $d$ in the error.
For $n=k+1$ this confirms the exponential dependence on $k$ conjectured in Ref.~\cite{Cheng2026Switch}.
We prove the lower and upper bounds in Secs.~S3.A and S3.B of the Supplemental Material~\cite{SupplementalMaterial}, respectively.

\emph{Worst-case entanglement fidelity}---%
Unit Bell fidelity guarantees perfect recovery for every input.
At finite accuracy the Bell test gives little weight to a small, poorly protected subspace.
For a purification of $\sigma$, let $F_{\mathrm e}(\sigma,\Lambda)$ be the probability of projecting the output of $\mathrm{id}\otimes\Lambda$ back onto that purification.
The Bell test uses $\sigma=I_L/d$.
To protect all inputs with one decoder~\cite{Beny2010Conditions,Beny2011Simulation}, define
\begin{equation}
\begin{aligned}
 F_{\mathrm{wc}}(\Lambda)&=\min_\sigma F_{\mathrm e}(\sigma,\Lambda),\\
 F^{\mathrm{wc}}_{\mathrm{opt}}(\mathcal N)&=\max_{\mathcal D}
 F_{\mathrm{wc}}(\mathcal D\circ\mathcal N\circ\mathcal V).
\end{aligned}
\label{eq:wc}
\end{equation}
Using these fidelities in Eq.~\eqref{eq:loss} defines $Q_{\mathrm{wc}}(k,n,\delta)$.
We average over private outcomes before minimizing.
By Eq.~\eqref{eq:common} no finite protocol corrects both channels perfectly, so $Q_{\mathrm{wc}}(k,n,0)=\infty$.

\begin{theorem}\label{thm:worst}
For any known encoding with $n>k\geq1$ and $0<\delta\leq1/4$,
\begin{equation}
 Q_{\mathrm{wc}}(k,n,\delta)=\Theta\!\left(\frac{4^n}{\delta^2}\right).
 \label{eq:wcrate}
\end{equation}
The lower bound holds for all deterministic supermaps.
An adaptive circuit attains the upper bound using only encoded probes before the data arrive.
\end{theorem}

For the dephasing in Eq.~\eqref{eq:dephasing}, a purification overlaps its image under $Z_1$ by $\operatorname{Tr}(\sigma Z_1)$, giving
\begin{equation}
 F_{\mathrm e}(\sigma,\mathcal D_U\circ\mathcal N_U\circ\mathcal V)
 =\tfrac{1+a}{2}+\tfrac{1-a}{2}|\operatorname{Tr}(\sigma Z_1)|^2 .
 \label{eq:wcphase}
\end{equation}
The Bell input attains the minimum for $\mathcal D_U$.
No decoder's minimum can exceed its Bell fidelity.
Thus $F^{\mathrm{wc}}_{\mathrm{opt}}(\mathcal N_U)=F_{\mathrm{opt}}(\mathcal N_U)=(1+a)/2$, and the lower bound in Eq.~\eqref{eq:gain} carries over.

For a general input the score is $d^2\operatorname{Tr}(E_{\mathcal D}r\rho_{L'B}r)$ with $r=\sigma^T$ on the reference.
Setting $r=I/d$ recovers Eq.~\eqref{eq:effect}.
An input concentrated on a small subspace can spoil the cancellation in Eq.~\eqref{eq:est}.
Where to concentrate the probes depends on the least protected input, which in turn depends on the decoder chosen from the probe data.
Writing $\Lambda_{\mathcal N}=\mathcal B_{\mathcal N}\circ\mathcal N\circ\mathcal V$, we require
\begin{equation}
 \sup_{\mathcal N,\sigma}\big[F^{\mathrm{wc}}_{\mathrm{opt}}(\mathcal N)
 -F_{\mathrm e}(\sigma,\Lambda_{\mathcal N})\big]\leq\delta .
 \label{eq:pairs}
\end{equation}
First let the receiver choose probes for a known finite ensemble $\mu$ of pairs $(\mathcal N,\sigma)$.
Only $\mathcal N$ can be queried.
Each outcome updates the probabilities of the pairs.
These posterior weights determine both the mean input $m$ and the mixture $\overline{\mathcal D}$ of optimal worst-case decoders.

For the actual channel let $\Lambda_*$ and $\overline\Lambda$ be the logical channels with its optimal decoder and $\overline{\mathcal D}$, respectively.
Since $F_{\mathrm e}(m,\Lambda_*)\geq F^{\mathrm{wc}}_{\mathrm{opt}}(\mathcal N)$, we can compare decoders on $m$, then inputs under $\overline\Lambda$,
\begin{equation}
\begin{aligned}
 &F^{\mathrm{wc}}_{\mathrm{opt}}(\mathcal N)-F_{\mathrm e}(\sigma,\overline\Lambda)\\
 &\quad\leq\big[F_{\mathrm e}(m,\Lambda_*)-F_{\mathrm e}(m,\overline\Lambda)\big]\\
 &\qquad+\big[F_{\mathrm e}(m,\overline\Lambda)-F_{\mathrm e}(\sigma,\overline\Lambda)\big].
\end{aligned}
\label{eq:comparisons}
\end{equation}
For the first difference we preserve coherence in the probes as the decoder did between the paths in Eq.~\eqref{eq:coherence}.
Separate probes of two spectral bands $r_i,r_j$ of $m^T$ miss $r_i\rho_{L'B}r_j$.
Superposing the probes with a qubit labeling the bands reveals this term in the off-diagonal output block.

For the second difference the receiver interferes a purification of $m$ with a randomly sampled eigenstate of $m$ through $\overline\Lambda$.
Let $G$ be the gradient of $F_{\mathrm e}(\,\cdot\,,\overline\Lambda)$ at $m$ on its support.
Inverse probability weighting gives an unbiased estimate $\widehat G$ for each pair.
With $m'$ the updated mean, convexity and conditioning on the new record give
\[
\begin{aligned}
 &\mathbb E[F_{\mathrm e}(m,\overline\Lambda)-F_{\mathrm e}(\sigma,\overline\Lambda)]\\
 &\quad\leq\mathbb E\operatorname{Tr}[(m-\sigma)G]
 =\mathbb E\operatorname{Tr}[(m-m')\widehat G].
\end{aligned}
\]
Thus a change in the posterior mean replaces the unknown input in the bound.
For each measured block in the first comparison, the same argument pairs the change in $\overline{\mathcal D}$ with the difference between a fresh estimate and its prediction.

In each round the receiver records $\overline{\mathcal D}$ and randomly selects an experiment.
The expected decreases in $\operatorname{Tr}\sqrt m$ and $\log\det(I+dE_{\overline{\mathcal D}})$ control the updates and telescope.
The sampling probabilities offset the scale dependence of the variances. A joint Cauchy--Schwarz bound then depends on the total band weight $\sum_j w_j\leq1$.

Mixing the recorded decoders uniformly over $Td_B^2$ rounds bounds the mean of the bracket in Eq.~\eqref{eq:pairs} by $O(T^{-1/2})$.
Stopping before exceeding $q=O(Td_B^2)$ queries and then using a fixed decoder changes the mean by at most $e^{-T}$.

The same cap holds on every branch for every $\mu$, but the circuit still depends on $\mu$.
Let $g(\mathfrak S,\mu)$ denote this mean for a private mixture $\mathfrak S$ of calibration circuits obeying the cap.
The averaged score operator and benchmark range over a compact convex set.
As $g$ is continuous and separately affine, minimax~\cite{SionWC} gives
\[
 \inf_{\mathfrak S}\max_\mu g(\mathfrak S,\mu)
 =\max_\mu\inf_{\mathfrak S}g(\mathfrak S,\mu)\leq c/\sqrt T
\]
for a numerical constant $c$.
Choose a finite mixture within $1/\sqrt T$ of the infimum.
Taking $\mu$ concentrated on any single pair gives Eq.~\eqref{eq:pairs} for $T=\lceil(c+1)^2/\delta^2\rceil$.
Thus one protocol suffices for all channels and inputs.
Minimizing the fidelity over logical inputs leaves the asymptotic query cost unchanged.
The full proof of Theorem~\ref{thm:worst} is given in Sec.~S4 of the Supplemental Material~\cite{SupplementalMaterial}.

\emph{Discussion}---%
If a set of errors admits a common recovery, we can correct them without knowing which one occurred or how likely each was.
The choice of that set already reflects what we know about the noise.
Even when no common recovery exists, prior information can greatly reduce the cost of approaching optimality.
For the two channels in Eq.~\eqref{eq:copies}, the syndrome reveals a transfer to the orthogonal copy but leaves open whether to apply $Z_1$.
Knowing the two candidates allows the receiver to prepare a probe for which the same transfer settles this question.
No finite number of queries guarantees perfect recovery, yet $O(\log(1/\delta))$ queries suffice to achieve a fidelity of at least $1-\delta$, irrespective of the number of physical qubits.

Suppose instead that all we know about the noise is that the code can correct it perfectly.
Even with this promise, the query cost can grow exponentially.
To see why, set $a=1$ in Eq.~\eqref{eq:coherence}.
The noise preserves the relative phase between the two components of the first logical qubit.
Knowing $U$, the receiver can pair each $A_s|j\rangle$ with $U_s|j\rangle$ and recombine the two components coherently.
Equation~\eqref{eq:dephasing} then gives perfect recovery for every $U$.
By Eq.~\eqref{eq:gain}, any deterministic supermap that guarantees a fixed high fidelity uniformly over $U$ requires exponentially many queries under either fidelity criterion.
The difficulty here lies entirely in recovering quantum information that the noise has preserved.

We therefore regard information about the noise as a resource for quantum error correction.
In both examples, the gap to optimality accounts for the entire infidelity.
In general, this gap adds to the infidelity that remains even with an optimal decoder.
As the code distance increases, this residual infidelity may fall well below $\delta$.
The decoder we use can then remain within $\delta$ of the optimum even if its own fidelity stops improving.

Experiments with quantum memories have shown that the logical error rate per round can fall as the code distance increases~\cite{GoogleQuantumAI2023Scaling,GoogleQuantumAI2025Threshold}.
To test how much of this improvement depends on what the decoder knows, one could decode the same records twice at each distance.
The first pass would use weights that account for a known noise bias~\cite{Tuckett2020Thresholds}.
For the second, one would refine these weights using a separate set of syndrome records~\cite{Huo2017,Spitz2018}.
Varying the size of this set would let us estimate how much calibration data the decoder needs to keep the logical error rate falling as the code distance grows.

\emph{Acknowledgments}---%
While writing our paper on the quantum switch~\cite{Cheng2026Switch}, we realized that optimal recovery under unknown noise deserved a study of its own.
The human authors completed the proofs in the Supplemental Material.
We thank Astra for assistance with the literature search and for helping us correct errors and revise the manuscript.
Astra also offered suggestions and physical insight that helped us tighten the upper and lower bounds until they matched up to constant factors.

C.\ C.\ is supported by the National Natural Science Foundation of China (Grant No.~124B1017).
C.\ L.\ is supported by the National Natural Science Foundation of China (Grant No.~12575023) and the Innovation Program for Quantum Science and Technology (Grant Nos.~2021ZD0300804 and 2021ZD0300702).

\let\letterbibfont\bibfont
\renewcommand{\bibfont}{\letterbibfont\baselineskip=.94\baselineskip\relax
  \interlinepenalty=10000\relax}

\nocite{Schumacher1996,Choi,Fletcher2007Recovery,Wechs,Quintino}
\nocite{Chiribella2009Networks,Knill1997QEC,Nielsen,Keyl,OW}
\nocite{Beny2010Conditions,ZLwc,PSTWwc,SpectrumWC,CNwc}
\nocite{SionWC}
\bibliographystyle{apsrev4-2-compact}
\bibliography{refs}

@article{Schumacher,
  author = {B. Schumacher},
  title = {Sending entanglement through noisy quantum channels},
  journal = {Phys. Rev. A},
  volume = {54},
  number = {4},
  pages = {2614--2628},
  year = {1996},
  doi = {10.1103/PhysRevA.54.2614}
}

@article{Choi,
  author = {Man-Duen Choi},
  title = {Completely positive linear maps on complex matrices},
  journal = {Linear Algebra Appl.},
  volume = {10},
  number = {3},
  pages = {285--290},
  year = {1975},
  doi = {10.1016/0024-3795(75)90075-0}
}

@article{Fletcher,
  author = {A. S. Fletcher and P. W. Shor and M. Z. Win},
  title = {Optimum quantum error recovery using semidefinite programming},
  journal = {Phys. Rev. A},
  volume = {75},
  number = {1},
  pages = {012338},
  year = {2007},
  doi = {10.1103/PhysRevA.75.012338}
}

@article{Wechs,
  author = {Julian Wechs and Hippolyte Dourdent and Alastair A. Abbott and Cyril Branciard},
  title = {Quantum circuits with classical versus quantum control of causal order},
  journal = {PRX Quantum},
  volume = {2},
  number = {3},
  pages = {030335},
  year = {2021},
  doi = {10.1103/PRXQuantum.2.030335}
}

@article{Quintino,
  author = {Quintino, Marco T{\'u}lio and Ebler, Daniel},
  title = {{Deterministic transformations between unitary operations: Exponential advantage with adaptive quantum circuits and the power of indefinite causality}},
  journal = {Quantum},
  volume = {6},
  pages = {679},
  year = {2022},
  doi = {10.22331/q-2022-03-31-679}
}

@article{CDP,
  author = {G. Chiribella and G. M. D'Ariano and P. Perinotti},
  title = {Theoretical framework for quantum networks},
  journal = {Phys. Rev. A},
  volume = {80},
  number = {2},
  pages = {022339},
  year = {2009},
  doi = {10.1103/PhysRevA.80.022339}
}

@article{KL,
  author = {Emanuel Knill and Raymond Laflamme},
  title = {Theory of quantum error-correcting codes},
  journal = {Phys. Rev. A},
  volume = {55},
  number = {2},
  pages = {900--911},
  year = {1997},
  doi = {10.1103/PhysRevA.55.900}
}

@article{Nielsen,
  author = {M. A. Nielsen and C. M. Caves and B. Schumacher and H. Barnum},
  title = {Information-theoretic approach to quantum error correction and reversible measurement},
  journal = {Proc. R. Soc. Lond. A},
  volume = {454},
  number = {1969},
  pages = {277--304},
  year = {1998},
  doi = {10.1098/rspa.1998.0160}
}

@article{Keyl,
  author = {M. Keyl},
  title = {Quantum state estimation and large deviations},
  journal = {Rev. Math. Phys.},
  volume = {18},
  number = {1},
  pages = {19--60},
  year = {2006},
  doi = {10.1142/S0129055X06002565}
}

@inproceedings{OW,
  author = {Ryan O'Donnell and John Wright},
  title = {Efficient quantum tomography},
  booktitle = {Proceedings of the 48th Annual ACM Symposium on Theory of Computing (STOC '16)},
  publisher = {ACM},
  pages = {899--912},
  year = {2016},
  doi = {10.1145/2897518.2897544}
}

@article{BOwc,
  author = {C. B{\'e}ny and O. Oreshkov},
  title = {General conditions for approximate quantum error correction and near-optimal recovery channels},
  journal = {Phys. Rev. Lett.},
  volume = {104},
  number = {12},
  pages = {120501},
  year = {2010},
  doi = {10.1103/PhysRevLett.104.120501}
}

@inproceedings{ZLwc,
  author = {Julian Zimmert and Tor Lattimore},
  title = {Connections between mirror descent, {Thompson} sampling and the information ratio},
  booktitle = {Advances in Neural Information Processing Systems},
  volume = {32},
  publisher = {Curran Associates, Inc.},
  pages = {11973--11982},
  year = {2019},
  url = {https://proceedings.neurips.cc/paper/2019/hash/92cf3f7ef90630755b955924254e6ec4-Abstract.html}
}

@inproceedings{PSTWwc,
  author = {Angelos Pelecanos and Jack Spilecki and Ewin Tang and John Wright},
  title = {Mixed state tomography reduces to pure state tomography},
  booktitle = {Proceedings of the 67th IEEE Symposium on Foundations of Computer Science (FOCS)},
  publisher = {IEEE},
  year = {2026},
  url = {https://focs.computer.org/2026/main-program/}
}

@inproceedings{SpectrumWC,
  author = {Angelos Pelecanos and Jack Spilecki and Ewin Tang and John Wright},
  title = {The {Keyl--Werner} algorithm is not optimal for spectrum estimation},
  booktitle = {Proceedings of the 67th IEEE Symposium on Foundations of Computer Science (FOCS)},
  publisher = {IEEE},
  year = {2026},
  url = {https://focs.computer.org/2026/main-program/}
}

@article{CNwc,
  author = {Beno{\^\i}t Collins and Ion Nechita},
  title = {Random matrix techniques in quantum information theory},
  journal = {J. Math. Phys.},
  volume = {57},
  number = {1},
  pages = {015215},
  year = {2016},
  doi = {10.1063/1.4936880}
}

@article{SionWC,
  author = {Maurice Sion},
  title = {On general minimax theorems},
  journal = {Pacific J. Math.},
  volume = {8},
  number = {1},
  pages = {171--176},
  year = {1958},
  doi = {10.2140/pjm.1958.8.171}
}

@article{Ofek2016,
  author = {Ofek, Nissim and
            Petrenko, Andrei and
            Heeres, Reinier and
            Reinhold, Philip and
            Leghtas, Zaki and
            Vlastakis, Brian and
            Liu, Yehan and
            Frunzio, Luigi and
            Girvin, S. M. and
            Jiang, L. and
            Mirrahimi, Mazyar and
            Devoret, M. H. and
            Schoelkopf, R. J.},
  title = {{Extending the lifetime of a quantum bit with error correction in superconducting circuits}},
  journal = {Nature},
  volume = {536},
  number = {7617},
  pages = {441--445},
  year = {2016},
  doi = {10.1038/nature18949}
}

@article{Hu2019,
  author = {Hu, L. and
            Ma, Y. and
            Cai, W. and
            Mu, X. and
            Xu, Y. and
            Wang, W. and
            Wu, Y. and
            Wang, H. and
            Song, Y. P. and
            Zou, C.-L. and
            Girvin, S. M. and
            Duan, L-M. and
            Sun, L.},
  title = {{Quantum error correction and universal gate set operation on a binomial bosonic logical qubit}},
  journal = {Nat. Phys.},
  volume = {15},
  number = {5},
  pages = {503--508},
  year = {2019},
  doi = {10.1038/s41567-018-0414-3}
}

@article{Gertler2021,
  author = {Gertler, Jeffrey M. and
            Baker, Brian and
            Li, Juliang and
            Shirol, Shruti and
            Koch, Jens and
            Wang, Chen},
  title = {{Protecting a bosonic qubit with autonomous quantum error correction}},
  journal = {Nature},
  volume = {590},
  number = {7845},
  pages = {243--248},
  year = {2021},
  doi = {10.1038/s41586-021-03257-0}
}

@article{Sivak2023,
  author = {Sivak, V. V. and
            Eickbusch, A. and
            Royer, B. and
            Singh, S. and
            Tsioutsios, I. and
            Ganjam, S. and
            Miano, A. and
            Brock, B. L. and
            Ding, A. Z. and
            Frunzio, L. and
            Girvin, S. M. and
            Schoelkopf, R. J. and
            Devoret, M. H.},
  title = {{Real-time quantum error correction beyond break-even}},
  journal = {Nature},
  volume = {616},
  number = {7955},
  pages = {50--55},
  year = {2023},
  doi = {10.1038/s41586-023-05782-6}
}

@article{Brock2025,
  author = {Brock, Benjamin L. and
            Singh, Shraddha and
            Eickbusch, Alec and
            Sivak, Volodymyr V. and
            Ding, Andy Z. and
            Frunzio, Luigi and
            Girvin, Steven M. and
            Devoret, Michel H.},
  title = {{Quantum error correction of qudits beyond break-even}},
  journal = {Nature},
  volume = {641},
  number = {8063},
  pages = {612--618},
  year = {2025},
  doi = {10.1038/s41586-025-08899-y}
}

@article{GoogleQuantumAI2023Scaling,
  author = {{Google Quantum AI}},
  title = {{Suppressing quantum errors by scaling a surface code logical qubit}},
  journal = {Nature},
  volume = {614},
  number = {7949},
  pages = {676--681},
  year = {2023},
  doi = {10.1038/s41586-022-05434-1}
}

@article{GoogleQuantumAI2025Threshold,
  author = {{Google Quantum AI and Collaborators}},
  title = {{Quantum error correction below the surface code threshold}},
  journal = {Nature},
  volume = {638},
  number = {8052},
  pages = {920--926},
  year = {2025},
  doi = {10.1038/s41586-024-08449-y}
}

@article{Lacroix2025Color,
  author = {Lacroix, N. and
            Bourassa, A. and
            Heras, F. J. H. and
            Zhang, L. M. and
            Bausch, J. and
            Senior, A. W. and
            Edlich, T. and
            Shutty, N. and
            Sivak, V. and
            Bengtsson, A. and
            McEwen, M. and
            Higgott, O. and
            Kafri, D. and
            Claes, J. and
            Morvan, A. and
            Chen, Z. and
            Zalcman, A. and
            Madhuk, S. and
            Acharya, R. and
            Aghababaie Beni, L. and
            Aigeldinger, G. and
            Alcaraz, R. and
            Andersen, T. I. and
            Ansmann, M. and
            Arute, F. and
            Arya, K. and
            Asfaw, A. and
            Atalaya, J. and
            Babbush, R. and
            Ballard, B. and
            Bardin, J. C. and
            Bilmes, A. and
            Blackwell, S. and
            Bovaird, J. and
            Bowers, D. and
            Brill, L. and
            Broughton, M. and
            Browne, D. A. and
            Buchea, B. and
            Buckley, B. B. and
            Burger, T. and
            Burkett, B. and
            Bushnell, N. and
            Cabrera, A. and
            Campero, J. and
            Chang, H.-S. and
            Chiaro, B. and
            Chih, L.-Y. and
            Cleland, A. Y. and
            Cogan, J. and
            Collins, R. and
            Conner, P. and
            Courtney, W. and
            Crook, A. L. and
            Curtin, B. and
            Das, S. and
            Demura, S. and
            De Lorenzo, L. and
            Di Paolo, A. and
            Donohoe, P. and
            Drozdov, I. and
            Dunsworth, A. and
            Eickbusch, A. and
            Elbag, A. Moshe and
            Elzouka, M. and
            Erickson, C. and
            Ferreira, V. S. and
            Flores Burgos, L. and
            Forati, E. and
            Fowler, A. G. and
            Foxen, B. and
            Ganjam, S. and
            Garcia, G. and
            Gasca, R. and
            Genois, {\'E}. and
            Giang, W. and
            Gilboa, D. and
            Gosula, R. and
            Grajales Dau, A. and
            Graumann, D. and
            Greene, A. and
            Gross, J. A. and
            Ha, T. and
            Habegger, S. and
            Hansen, M. and
            Harrigan, M. P. and
            Harrington, S. D. and
            Heslin, S. and
            Heu, P. and
            Hiltermann, R. and
            Hilton, J. and
            Hong, S. and
            Huang, H.-Y. and
            Huff, A. and
            Huggins, W. J. and
            Jeffrey, E. and
            Jiang, Z. and
            Jin, X. and
            Joshi, C. and
            Juhas, P. and
            Kabel, A. and
            Kang, H. and
            Karamlou, A. H. and
            Kechedzhi, K. and
            Khaire, T. and
            Khattar, T. and
            Khezri, M. and
            Kim, S. and
            Klimov, P. V. and
            Kobrin, B. and
            Korotkov, A. N. and
            Kostritsa, F. and
            Kreikebaum, J. Mark and
            Kurilovich, V. D. and
            Landhuis, D. and
            Lange-Dei, T. and
            Langley, B. W. and
            Laptev, P. and
            Lau, K.-M. and
            Ledford, J. and
            Lee, K. and
            Lester, B. J. and
            Le Guevel, L. and
            Li, W. Yan and
            Li, Y. and
            Lill, A. T. and
            Livingston, W. P. and
            Locharla, A. and
            Lucero, E. and
            Lundahl, D. and
            Lunt, A. and
            Maloney, A. and
            Mandr{\`a}, S. and
            Martin, L. S. and
            Martin, O. and
            Maxfield, C. and
            McClean, J. R. and
            Meeks, S. and
            Megrant, A. and
            Miao, K. C. and
            Molavi, R. and
            Molina, S. and
            Montazeri, S. and
            Movassagh, R. and
            Neill, C. and
            Newman, M. and
            Nguyen, A. and
            Nguyen, M. and
            Ni, C.-H. and
            Niu, M. Y. and
            Oas, L. and
            Oliver, W. D. and
            Orosco, R. and
            Ottosson, K. and
            Pizzuto, A. and
            Potter, R. and
            Pritchard, O. and
            Quintana, C. and
            Ramachandran, G. and
            Reagor, M. J. and
            Resnick, R. and
            Rhodes, D. M. and
            Roberts, G. and
            Rosenberg, E. and
            Rosenfeld, E. and
            Rossi, E. and
            Roushan, P. and
            Sankaragomathi, K. and
            Schurkus, H. F. and
            Shearn, M. J. and
            Shorter, A. and
            Shvarts, V. and
            Small, S. and
            Smith, W. Clarke and
            Springer, S. and
            Sterling, G. and
            Suchard, J. and
            Szasz, A. and
            Sztein, A. and
            Thor, D. and
            Tomita, E. and
            Torres, A. and
            Torunbalci, M. Mert and
            Vaishnav, A. and
            Vargas, J. and
            Vdovichev, S. and
            Vidal, G. and
            Vollgraff Heidweiller, C. and
            Waltman, S. and
            Waltz, J. and
            Wang, S. X. and
            Ware, B. and
            Weidel, T. and
            White, T. and
            Wong, K. and
            Woo, B. W. K. and
            Woodson, M. and
            Xing, C. and
            Yao, Z. Jamie and
            Yeh, P. and
            Ying, B. and
            Yoo, J. and
            Yosri, N. and
            Young, G. and
            Zhang, Y. and
            Zhu, N. and
            Zobrist, N. and
            Neven, H. and
            Kohli, P. and
            Davies, A. and
            Boixo, S. and
            Kelly, J. and
            Jones, C. and
            Gidney, C. and
            Satzinger, K. J.},
  title = {{Scaling and logic in the colour code on a superconducting quantum processor}},
  journal = {Nature},
  volume = {645},
  number = {8081},
  pages = {614--619},
  year = {2025},
  doi = {10.1038/s41586-025-09061-4}
}

@article{Eickbusch2025Dynamic,
  author = {Eickbusch, Alec and
            McEwen, Matt and
            Sivak, Volodymyr and
            Bourassa, Alexandre and
            Atalaya, Juan and
            Claes, Jahan and
            Kafri, Dvir and
            Gidney, Craig and
            Warren, Christopher W. and
            Gross, Jonathan and
            Opremcak, Alex and
            Zobrist, Nicholas and
            Miao, Kevin C. and
            Roberts, Gabrielle and
            Satzinger, Kevin J. and
            Bengtsson, Andreas and
            Neeley, Matthew and
            Livingston, William P. and
            Greene, Alex and
            Acharya, Rajeev and
            Aghababaie Beni, Laleh and
            Aigeldinger, Georg and
            Alcaraz, Ross and
            Andersen, Trond I. and
            Ansmann, Markus and
            Arute, Frank and
            Arya, Kunal and
            Asfaw, Abraham and
            Babbush, Ryan and
            Ballard, Brian and
            Bardin, Joseph C. and
            Bilmes, Alexander and
            Bovaird, Jenna and
            Bowers, Dylan and
            Brill, Leon and
            Broughton, Michael and
            Browne, David A. and
            Buchea, Brett and
            Buckley, Bob B. and
            Burger, Tim and
            Burkett, Brian and
            Bushnell, Nicholas and
            Cabrera, Anthony and
            Campero, Juan and
            Chang, Hung-Shen and
            Chiaro, Ben and
            Chih, Liang-Ying and
            Cleland, Agnetta Y. and
            Cogan, Josh and
            Collins, Roberto and
            Conner, Paul and
            Courtney, William and
            Crook, Alexander L. and
            Curtin, Ben and
            Das, Sayan and
            Del Toro Barba, Alexander and
            Demura, Sean and
            De Lorenzo, Laura and
            Di Paolo, Agustin and
            Donohoe, Paul and
            Drozdov, Ilya K. and
            Dunsworth, Andrew and
            Elbag, Aviv Moshe and
            Elzouka, Mahmoud and
            Erickson, Catherine and
            Ferreira, Vinicius S. and
            Flores Burgos, Leslie and
            Forati, Ebrahim and
            Fowler, Austin G. and
            Foxen, Brooks and
            Ganjam, Suhas and
            Garcia, Gonzalo and
            Gasca, Robert and
            Genois, {\'E}lie and
            Giang, William and
            Gilboa, Dar and
            Gosula, Raja and
            Grajales Dau, Alejandro and
            Graumann, Dietrich and
            Ha, Tan and
            Habegger, Steve and
            Hamilton, Michael C. and
            Hansen, Monica and
            Harrigan, Matthew P. and
            Harrington, Sean D. and
            Heslin, Stephen and
            Heu, Paula and
            Higgott, Oscar and
            Hiltermann, Reno and
            Hilton, Jeremy and
            Huang, Hsin-Yuan and
            Huff, Ashley and
            Huggins, William J. and
            Jeffrey, Evan and
            Jiang, Zhang and
            Jin, Xiaoxuan and
            Jones, Cody and
            Joshi, Chaitali and
            Juhas, Pavol and
            Kabel, Andreas and
            Kang, Hui and
            Karamlou, Amir H. and
            Kechedzhi, Kostyantyn and
            Khaire, Trupti and
            Khattar, Tanuj and
            Khezri, Mostafa and
            Kim, Seon and
            Kobrin, Bryce and
            Korotkov, Alexander N. and
            Kostritsa, Fedor and
            Kreikebaum, John Mark and
            Kurilovich, Vladislav D. and
            Landhuis, David and
            Lange-Dei, Tiano and
            Langley, Brandon W. and
            Lau, Kim-Ming and
            Ledford, Justin and
            Lee, Kenny and
            Lester, Brian J. and
            Le Guevel, Lo{\"i}ck and
            Li, Wing Yan and
            Lill, Alexander T. and
            Locharla, Aditya and
            Lucero, Erik and
            Lundahl, Daniel and
            Lunt, Aaron and
            Madhuk, Sid and
            Maloney, Ashley and
            Mandr{\`a}, Salvatore and
            Martin, Leigh S. and
            Martin, Orion and
            Maxfield, Cameron and
            McClean, Jarrod R. and
            Meeks, Seneca and
            Megrant, Anthony and
            Molavi, Reza and
            Molina, Sebastian and
            Montazeri, Shirin and
            Movassagh, Ramis and
            Newman, Michael and
            Nguyen, Anthony and
            Nguyen, Murray and
            Ni, Chia-Hung and
            Oas, Logan and
            Orosco, Raymond and
            Ottosson, Kristoffer and
            Pizzuto, Alex and
            Potter, Rebecca and
            Pritchard, Orion and
            Quintana, Chris and
            Ramachandran, Ganesh and
            Reagor, Matthew J. and
            Rhodes, David M. and
            Rosenberg, Eliott and
            Rossi, Elizabeth and
            Sankaragomathi, Kannan and
            Schurkus, Henry F. and
            Shearn, Michael J. and
            Shorter, Aaron and
            Shutty, Noah and
            Shvarts, Vladimir and
            Small, Spencer and
            Smith, W. Clarke and
            Springer, Sofia and
            Sterling, George and
            Suchard, Jordan and
            Szasz, Aaron and
            Sztein, Alex and
            Thor, Douglas and
            Tomita, Eifu and
            Torres, Alfredo and
            Torunbalci, M. Mert and
            Vaishnav, Abeer and
            Vargas, Justin and
            Vdovichev, Sergey and
            Vidal, Guifre and
            Vollgraff Heidweiller, Catherine and
            Waltman, Steven and
            Waltz, Jonathan and
            Wang, Shannon X. and
            Ware, Brayden and
            Weidel, Travis and
            White, Theodore and
            Wong, Kristi and
            Woo, Bryan W. K. and
            Woodson, Maddy and
            Xing, Cheng and
            Yao, Z. Jamie and
            Yeh, Ping and
            Ying, Bicheng and
            Yoo, Juhwan and
            Yosri, Noureldin and
            Young, Grayson and
            Zalcman, Adam and
            Zhang, Yaxing and
            Zhu, Ningfeng and
            Boixo, Sergio and
            Kelly, Julian and
            Smelyanskiy, Vadim and
            Neven, Hartmut and
            Bacon, Dave and
            Chen, Zijun and
            Klimov, Paul V. and
            Roushan, Pedram and
            Neill, Charles and
            Chen, Yu and
            Morvan, Alexis},
  title = {{Demonstration of dynamic surface codes}},
  journal = {Nat. Phys.},
  volume = {21},
  number = {12},
  pages = {1994--2001},
  year = {2025},
  doi = {10.1038/s41567-025-03070-w}
}

@article{Bluvstein2026,
  author = {Bluvstein, Dolev and
            Geim, Alexandra A. and
            Li, Sophie H. and
            Evered, Simon J. and
            Bonilla Ataides, J. Pablo and
            Baranes, Gefen and
            Gu, Andi and
            Manovitz, Tom and
            Xu, Muqing and
            Kalinowski, Marcin and
            Majidy, Shayan and
            Kokail, Christian and
            Maskara, Nishad and
            Trapp, Elias C. and
            Stewart, Luke M. and
            Hollerith, Simon and
            Zhou, Hengyun and
            Gullans, Michael J. and
            Yelin, Susanne F. and
            Greiner, Markus and
            Vuleti{\'c}, Vladan and
            Cain, Madelyn and
            Lukin, Mikhail D.},
  title = {{A fault-tolerant neutral-atom architecture for universal quantum computation}},
  journal = {Nature},
  volume = {649},
  number = {8095},
  pages = {39--46},
  year = {2026},
  doi = {10.1038/s41586-025-09848-5}
}

@article{Cramer2016,
  author = {Cramer, J. and
            Kalb, N. and
            Rol, M. A. and
            Hensen, B. and
            Blok, M. S. and
            Markham, M. and
            Twitchen, D. J. and
            Hanson, R. and
            Taminiau, T. H.},
  title = {{Repeated quantum error correction on a continuously encoded qubit by real-time feedback}},
  journal = {Nat. Commun.},
  volume = {7},
  number = {1},
  pages = {11526},
  year = {2016},
  doi = {10.1038/ncomms11526}
}

@article{Egan2021,
  author = {Egan, Laird and
            Debroy, Dripto M. and
            Noel, Crystal and
            Risinger, Andrew and
            Zhu, Daiwei and
            Biswas, Debopriyo and
            Newman, Michael and
            Li, Muyuan and
            Brown, Kenneth R. and
            Cetina, Marko and
            Monroe, Christopher},
  title = {{Fault-tolerant control of an error-corrected qubit}},
  journal = {Nature},
  volume = {598},
  number = {7880},
  pages = {281--286},
  year = {2021},
  doi = {10.1038/s41586-021-03928-y}
}

@article{RyanAnderson2021,
  author = {Ryan-Anderson, C. and
            Bohnet, J. G. and
            Lee, K. and
            Gresh, D. and
            Hankin, A. and
            Gaebler, J. P. and
            Francois, D. and
            Chernoguzov, A. and
            Lucchetti, D. and
            Brown, N. C. and
            Gatterman, T. M. and
            Halit, S. K. and
            Gilmore, K. and
            Gerber, J. A. and
            Neyenhuis, B. and
            Hayes, D. and
            Stutz, R. P.},
  title = {{Realization of Real-Time Fault-Tolerant Quantum Error Correction}},
  journal = {Phys. Rev. X},
  volume = {11},
  number = {4},
  pages = {041058},
  year = {2021},
  doi = {10.1103/PhysRevX.11.041058}
}

@article{Krinner2022,
  author = {Krinner, Sebastian and
            Lacroix, Nathan and
            Remm, Ants and
            Di Paolo, Agustin and
            Genois, Elie and
            Leroux, Catherine and
            Hellings, Christoph and
            Lazar, Stefania and
            Swiadek, Francois and
            Herrmann, Johannes and
            Norris, Graham J. and
            Andersen, Christian Kraglund and
            M{\"u}ller, Markus and
            Blais, Alexandre and
            Eichler, Christopher and
            Wallraff, Andreas},
  title = {{Realizing repeated quantum error correction in a distance-three surface code}},
  journal = {Nature},
  volume = {605},
  number = {7911},
  pages = {669--674},
  year = {2022},
  doi = {10.1038/s41586-022-04566-8}
}

@article{Calderbank1996Codes,
  author = {Calderbank, A. R. and
            Shor, Peter W.},
  title = {{Good quantum error-correcting codes exist}},
  journal = {Phys. Rev. A},
  volume = {54},
  number = {2},
  pages = {1098--1105},
  year = {1996},
  doi = {10.1103/PhysRevA.54.1098}
}

@phdthesis{Gottesman1997Stabilizer,
  author = {Gottesman, Daniel Eric},
  title = {{Stabilizer Codes and Quantum Error Correction}},
  school = {California Institute of Technology},
  year = {1997},
  doi = {10.7907/rzr7-dt72},
  url = {https://doi.org/10.7907/rzr7-dt72}
}

@article{Dennis2002Memory,
  author = {Dennis, Eric and
            Kitaev, Alexei and
            Landahl, Andrew and
            Preskill, John},
  title = {{Topological quantum memory}},
  journal = {J. Math. Phys.},
  volume = {43},
  number = {9},
  pages = {4452--4505},
  year = {2002},
  doi = {10.1063/1.1499754}
}

@article{Terhal2015Memories,
  author = {Terhal, Barbara M.},
  title = {{Quantum error correction for quantum memories}},
  journal = {Rev. Mod. Phys.},
  volume = {87},
  number = {2},
  pages = {307--346},
  year = {2015},
  doi = {10.1103/RevModPhys.87.307}
}

@article{Knill1997QEC,
  author = {Knill, Emanuel and
            Laflamme, Raymond},
  title = {{Theory of quantum error-correcting codes}},
  journal = {Phys. Rev. A},
  volume = {55},
  number = {2},
  pages = {900--911},
  year = {1997},
  doi = {10.1103/PhysRevA.55.900}
}

@article{Kitaev2003Anyons,
  author = {Kitaev, A. {\relax Yu}.},
  title = {{Fault-tolerant quantum computation by anyons}},
  journal = {Ann. Phys. (N.Y.)},
  volume = {303},
  number = {1},
  pages = {2--30},
  year = {2003},
  doi = {10.1016/S0003-4916(02)00018-0}
}

@article{Bravyi2014Decoding,
  author = {Bravyi, Sergey and
            Suchara, Martin and
            Vargo, Alexander},
  title = {{Efficient algorithms for maximum likelihood decoding in the surface code}},
  journal = {Phys. Rev. A},
  volume = {90},
  number = {3},
  pages = {032326},
  year = {2014},
  doi = {10.1103/PhysRevA.90.032326}
}

@article{Chubb2021Models,
  author = {Chubb, Christopher T. and
            Flammia, Steven T.},
  title = {{Statistical mechanical models for quantum codes with correlated noise}},
  journal = {Ann. Inst. Henri Poincar{\'e} Comb. Phys. Interact.},
  volume = {8},
  number = {2},
  pages = {269--321},
  year = {2021},
  doi = {10.4171/AIHPD/105}
}

@article{Pelchat2013,
  author = {Pelchat, Emilie and
            Poulin, David},
  title = {{Degenerate Viterbi Decoding}},
  journal = {IEEE Trans. Inf. Theory},
  volume = {59},
  number = {6},
  pages = {3915--3921},
  year = {2013},
  doi = {10.1109/TIT.2013.2246815}
}

@article{Fischer2024,
  author = {Fischer, Alex and
            Miyake, Akimasa},
  title = {{Hardness results for decoding the surface code with Pauli noise}},
  journal = {Quantum},
  volume = {8},
  pages = {1511},
  year = {2024},
  doi = {10.22331/q-2024-10-28-1511}
}

@article{Tuckett2020Thresholds,
  author = {Tuckett, David K. and
            Bartlett, Stephen D. and
            Flammia, Steven T. and
            Brown, Benjamin J.},
  title = {{Fault-Tolerant Thresholds for the Surface Code in Excess of 5\% under Biased Noise}},
  journal = {Phys. Rev. Lett.},
  volume = {124},
  number = {13},
  pages = {130501},
  year = {2020},
  doi = {10.1103/PhysRevLett.124.130501}
}

@article{Higgott2023,
  author = {Higgott, Oscar and
            Bohdanowicz, Thomas C. and
            Kubica, Aleksander and
            Flammia, Steven T. and
            Campbell, Earl T.},
  title = {{Improved Decoding of Circuit Noise and Fragile Boundaries of Tailored Surface Codes}},
  journal = {Phys. Rev. X},
  volume = {13},
  number = {3},
  pages = {031007},
  year = {2023},
  doi = {10.1103/PhysRevX.13.031007}
}

@article{Bluvstein2024,
  author = {Bluvstein, Dolev and
            Evered, Simon J. and
            Geim, Alexandra A. and
            Li, Sophie H. and
            Zhou, Hengyun and
            Manovitz, Tom and
            Ebadi, Sepehr and
            Cain, Madelyn and
            Kalinowski, Marcin and
            Hangleiter, Dominik and
            Bonilla Ataides, J. Pablo and
            Maskara, Nishad and
            Cong, Iris and
            Gao, Xun and
            Sales Rodriguez, Pedro and
            Karolyshyn, Thomas and
            Semeghini, Giulia and
            Gullans, Michael J. and
            Greiner, Markus and
            Vuleti{\'c}, Vladan and
            Lukin, Mikhail D.},
  title = {{Logical quantum processor based on reconfigurable atom arrays}},
  journal = {Nature},
  volume = {626},
  number = {7997},
  pages = {58--65},
  year = {2024},
  doi = {10.1038/s41586-023-06927-3}
}

@article{Darmawan2025,
  author = {Darmawan, Andrew S.},
  title = {{Optimal adaptation of surface-code decoders to local noise}},
  journal = {Phys. Rev. A},
  volume = {112},
  number = {4},
  pages = {042431},
  year = {2025},
  doi = {10.1103/r2dc-qcrx}
}

@article{Darmawan2018,
  author = {Darmawan, Andrew S. and
            Poulin, David},
  title = {{Linear-time general decoding algorithm for the surface code}},
  journal = {Phys. Rev. E},
  volume = {97},
  number = {5},
  pages = {051302(R)},
  year = {2018},
  doi = {10.1103/PhysRevE.97.051302}
}

@article{Bravyi2018,
  author = {Bravyi, Sergey and
            Englbrecht, Matthias and
            K{\"o}nig, Robert and
            Peard, Nolan},
  title = {{Correcting coherent errors with surface codes}},
  journal = {npj Quantum Inf.},
  volume = {4},
  number = {1},
  pages = {55},
  year = {2018},
  doi = {10.1038/s41534-018-0106-y}
}

@article{Huang2019,
  author = {Huang, Eric and
            Doherty, Andrew C. and
            Flammia, Steven},
  title = {{Performance of quantum error correction with coherent errors}},
  journal = {Phys. Rev. A},
  volume = {99},
  number = {2},
  pages = {022313},
  year = {2019},
  doi = {10.1103/PhysRevA.99.022313}
}

@article{Beale2018,
  author = {Beale, Stefanie J. and
            Wallman, Joel J. and
            Guti{\'e}rrez, Mauricio and
            Brown, Kenneth R. and
            Laflamme, Raymond},
  title = {{Quantum Error Correction Decoheres Noise}},
  journal = {Phys. Rev. Lett.},
  volume = {121},
  number = {19},
  pages = {190501},
  year = {2018},
  doi = {10.1103/PhysRevLett.121.190501}
}

@article{Schumacher1996,
  author = {Schumacher, Benjamin},
  title = {{Sending entanglement through noisy quantum channels}},
  journal = {Phys. Rev. A},
  volume = {54},
  number = {4},
  pages = {2614--2628},
  year = {1996},
  doi = {10.1103/PhysRevA.54.2614}
}

@article{Albert2018,
  author = {Albert, Victor V. and
            Noh, Kyungjoo and
            Duivenvoorden, Kasper and
            Young, Dylan J. and
            Brierley, R. T. and
            Reinhold, Philip and
            Vuillot, Christophe and
            Li, Linshu and
            Shen, Chao and
            Girvin, S. M. and
            Terhal, Barbara M. and
            Jiang, Liang},
  title = {{Performance and structure of single-mode bosonic codes}},
  journal = {Phys. Rev. A},
  volume = {97},
  number = {3},
  pages = {032346},
  year = {2018},
  doi = {10.1103/PhysRevA.97.032346}
}

@article{Schlegel2022,
  author = {Schlegel, David S. and
            Minganti, Fabrizio and
            Savona, Vincenzo},
  title = {{Quantum error correction using squeezed Schr{\"o}dinger cat states}},
  journal = {Phys. Rev. A},
  volume = {106},
  number = {2},
  pages = {022431},
  year = {2022},
  doi = {10.1103/PhysRevA.106.022431}
}

@article{Li2021,
  author = {Li, Linshu and
            Young, Dylan J. and
            Albert, Victor V. and
            Noh, Kyungjoo and
            Zou, Chang-Ling and
            Jiang, Liang},
  title = {{Phase-engineered bosonic quantum codes}},
  journal = {Phys. Rev. A},
  volume = {103},
  number = {6},
  pages = {062427},
  year = {2021},
  doi = {10.1103/PhysRevA.103.062427}
}

@article{Fletcher2007Recovery,
  author = {Fletcher, Andrew S. and
            Shor, Peter W. and
            Win, Moe Z.},
  title = {{Optimum quantum error recovery using semidefinite programming}},
  journal = {Phys. Rev. A},
  volume = {75},
  number = {1},
  pages = {012338},
  year = {2007},
  doi = {10.1103/PhysRevA.75.012338}
}

@article{Zheng2024Codes,
  author = {Zheng, Guo and
            He, Wenhao and
            Lee, Gideon and
            Jiang, Liang},
  title = {{Near-Optimal Performance of Quantum Error Correction Codes}},
  journal = {Phys. Rev. Lett.},
  volume = {132},
  number = {25},
  pages = {250602},
  year = {2024},
  doi = {10.1103/PhysRevLett.132.250602}
}

@article{Ng2010,
  author = {Ng, Hui Khoon and
            Mandayam, Prabha},
  title = {{Simple approach to approximate quantum error correction based on the transpose channel}},
  journal = {Phys. Rev. A},
  volume = {81},
  number = {6},
  pages = {062342},
  year = {2010},
  doi = {10.1103/PhysRevA.81.062342}
}

@article{Biswas2024Petz,
  author = {Biswas, Debjyoti and
            Vaidya, Gaurav M. and
            Mandayam, Prabha},
  title = {{Noise-adapted recovery circuits for quantum error correction}},
  journal = {Phys. Rev. Research},
  volume = {6},
  number = {4},
  pages = {043034},
  year = {2024},
  doi = {10.1103/PhysRevResearch.6.043034}
}

@article{Barnum2002Recovery,
  author = {Barnum, H. and
            Knill, E.},
  title = {{Reversing quantum dynamics with near-optimal quantum and classical fidelity}},
  journal = {J. Math. Phys.},
  volume = {43},
  number = {5},
  pages = {2097--2106},
  year = {2002},
  doi = {10.1063/1.1459754},
  note = {{E}rratum, \href{https://doi.org/10.1063/5.0325563}{J. Math. Phys. \textbf{67}, 059901 (2026)}}
}

@article{Zheng2025GKP,
  author = {Zheng, Guo and
            He, Wenhao and
            Lee, Gideon and
            Noh, Kyungjoo and
            Jiang, Liang},
  title = {{Performance and Achievable Rates of the Gottesman-Kitaev-Preskill Code for Pure-Loss and Amplification Channels}},
  journal = {PRX Quantum},
  volume = {6},
  number = {3},
  pages = {030314},
  year = {2025},
  doi = {10.1103/gh1c-xyn1}
}

@article{Li2025Condition,
  author = {Li, Bikun and
            Wang, Zhaoyou and
            Zheng, Guo and
            Wong, Yat and
            Jiang, Liang},
  title = {{Optimality Condition for the Petz Map}},
  journal = {Phys. Rev. Lett.},
  volume = {134},
  number = {20},
  pages = {200602},
  year = {2025},
  doi = {10.1103/PhysRevLett.134.200602}
}

@article{Kay2014Thresholds,
  author = {Kay, Alastair},
  title = {{Implications of ignorance for quantum-error-correction thresholds}},
  journal = {Phys. Rev. A},
  volume = {89},
  number = {3},
  pages = {032328},
  year = {2014},
  doi = {10.1103/PhysRevA.89.032328}
}

@article{Tuckett2018Bias,
  author = {Tuckett, David K. and
            Bartlett, Stephen D. and
            Flammia, Steven T.},
  title = {{Ultrahigh Error Threshold for Surface Codes with Biased Noise}},
  journal = {Phys. Rev. Lett.},
  volume = {120},
  number = {5},
  pages = {050505},
  year = {2018},
  doi = {10.1103/PhysRevLett.120.050505}
}

@article{Tuckett2019Bias,
  author = {Tuckett, David K. and
            Darmawan, Andrew S. and
            Chubb, Christopher T. and
            Bravyi, Sergey and
            Bartlett, Stephen D. and
            Flammia, Steven T.},
  title = {{Tailoring Surface Codes for Highly Biased Noise}},
  journal = {Phys. Rev. X},
  volume = {9},
  number = {4},
  pages = {041031},
  year = {2019},
  doi = {10.1103/PhysRevX.9.041031}
}

@article{BonillaAtaides2021XZZX,
  author = {Bonilla Ataides, J. Pablo and
            Tuckett, David K. and
            Bartlett, Stephen D. and
            Flammia, Steven T. and
            Brown, Benjamin J.},
  title = {{The XZZX surface code}},
  journal = {Nat. Commun.},
  volume = {12},
  number = {1},
  pages = {2172},
  year = {2021},
  doi = {10.1038/s41467-021-22274-1}
}

@article{Putterman2025,
  author = {Putterman, Harald and
            Noh, Kyungjoo and
            Hann, Connor T. and
            MacCabe, Gregory S. and
            Aghaeimeibodi, Shahriar and
            Patel, Rishi N. and
            Lee, Menyoung and
            Jones, William M. and
            Moradinejad, Hesam and
            Rodriguez, Roberto and
            Mahuli, Neha and
            Rose, Jefferson and
            Owens, John Clai and
            Levine, Harry and
            Rosenfeld, Emma and
            Reinhold, Philip and
            Moncelsi, Lorenzo and
            Alcid, Joshua Ari and
            Alidoust, Nasser and
            Arrangoiz-Arriola, Patricio and
            Barnett, James and
            Bienias, Przemyslaw and
            Carson, Hugh A. and
            Chen, Cliff and
            Chen, Li and
            Chinkezian, Harutiun and
            Chisholm, Eric M. and
            Chou, Ming-Han and
            Clerk, Aashish and
            Clifford, Andrew and
            Cosmic, R. and
            Curiel, Ana Valdes and
            Davis, Erik and
            DeLorenzo, Laura and
            D'Ewart, J. Mitchell and
            Diky, Art and
            D'Souza, Nathan and
            Dumitrescu, Philipp T. and
            Eisenmann, Shmuel and
            Elkhouly, Essam and
            Evenbly, Glen and
            Fang, Michael T. and
            Fang, Yawen and
            Fling, Matthew J. and
            Fon, Warren and
            Garcia, Gabriel and
            Gorshkov, Alexey V. and
            Grant, Julia A. and
            Gray, Mason J. and
            Grimberg, Sebastian and
            Grimsmo, Arne L. and
            Haim, Arbel and
            Hand, Justin and
            He, Yuan and
            Hernandez, Mike and
            Hover, David and
            Hung, Jimmy S. C. and
            Hunt, Matthew and
            Iverson, Joe and
            Jarrige, Ignace and
            Jaskula, Jean-Christophe and
            Jiang, Liang and
            Kalaee, Mahmoud and
            Karabalin, Rassul and
            Karalekas, Peter J. and
            Keller, Andrew J. and
            Khalajhedayati, Amirhossein and
            Kubica, Aleksander and
            Lee, Hanho and
            Leroux, Catherine and
            Lieu, Simon and
            Ly, Victor and
            Madrigal, Keven Villegas and
            Marcaud, Guillaume and
            McCabe, Gavin and
            Miles, Cody and
            Milsted, Ashley and
            Minguzzi, Joaquin and
            Mishra, Anurag and
            Mukherjee, Biswaroop and
            Naghiloo, Mahdi and
            Oblepias, Eric and
            Ortuno, Gerson and
            Pagdilao, Jason and
            Pancotti, Nicola and
            Panduro, Ashley and
            Paquette, JP and
            Park, Minje and
            Peairs, Gregory A. and
            Perello, David and
            Peterson, Eric C. and
            Ponte, Sophia and
            Preskill, John and
            Qiao, Johnson and
            Refael, Gil and
            Resnick, Rachel and
            Retzker, Alex and
            Reyna, Omar A. and
            Runyan, Marc and
            Ryan, Colm A. and
            Sahmoud, Abdulrahman and
            Sanchez, Ernesto and
            Sanil, Rohan and
            Sankar, Krishanu and
            Sato, Yuki and
            Scaffidi, Thomas and
            Siavoshi, Salome and
            Sivarajah, Prasahnt and
            Skogland, Trenton and
            Su, Chun-Ju and
            Swenson, Loren J. and
            Teo, Stephanie M. and
            Tomada, Astrid and
            Torlai, Giacomo and
            Wollack, E. Alex and
            Ye, Yufeng and
            Zerrudo, Jessica A. and
            Zhang, Kailing and
            Brand{\~a}o, Fernando G. S. L. and
            Matheny, Matthew H. and
            Painter, Oskar},
  title = {{Hardware-efficient quantum error correction via concatenated bosonic qubits}},
  journal = {Nature},
  volume = {638},
  number = {8052},
  pages = {927--934},
  year = {2025},
  doi = {10.1038/s41586-025-08642-7}
}

@article{Kosut2008,
  author = {Kosut, Robert L. and
            Shabani, Alireza and
            Lidar, Daniel A.},
  title = {{Robust Quantum Error Correction via Convex Optimization}},
  journal = {Phys. Rev. Lett.},
  volume = {100},
  number = {2},
  pages = {020502},
  year = {2008},
  doi = {10.1103/PhysRevLett.100.020502}
}

@article{Wagner2021Estimation,
  author = {Wagner, Thomas and
            Kampermann, Hermann and
            Bru{\ss}, Dagmar and
            Kliesch, Martin},
  title = {{Optimal noise estimation from syndrome statistics of quantum codes}},
  journal = {Phys. Rev. Research},
  volume = {3},
  number = {1},
  pages = {013292},
  year = {2021},
  doi = {10.1103/PhysRevResearch.3.013292}
}

@article{Wagner2022Pauli,
  author = {Wagner, Thomas and
            Kampermann, Hermann and
            Bru{\ss}, Dagmar and
            Kliesch, Martin},
  title = {{Pauli channels can be estimated from syndrome measurements in quantum error correction}},
  journal = {Quantum},
  volume = {6},
  pages = {809},
  year = {2022},
  doi = {10.22331/q-2022-09-19-809}
}

@article{Wagner2023Logical,
  author = {Wagner, Thomas and
            Kampermann, Hermann and
            Bru{\ss}, Dagmar and
            Kliesch, Martin},
  title = {{Learning Logical Pauli Noise in Quantum Error Correction}},
  journal = {Phys. Rev. Lett.},
  volume = {130},
  number = {20},
  pages = {200601},
  year = {2023},
  doi = {10.1103/PhysRevLett.130.200601}
}

@misc{Zheng2026Syndromes,
  author = {Zheng, Han and
            Chu, Chia-Tung and
            Chen, Senrui and
            Manes, Argyris Giannisis and
            Lee, Su-un and
            Zhou, Sisi and
            Jiang, Liang},
  title = {{Efficient learning of logical noise from syndrome data}},
  year = {2026},
  eprint = {2601.22286v2},
  archivePrefix = {arXiv}
}

@article{Huo2017,
  author = {Huo, Ming-Xia and
            Li, Ying},
  title = {{Learning time-dependent noise to reduce logical errors: real time error rate estimation in quantum error correction}},
  journal = {New J. Phys.},
  volume = {19},
  number = {12},
  pages = {123032},
  year = {2017},
  doi = {10.1088/1367-2630/aa916e}
}

@article{Spitz2018,
  author = {Spitz, Stephen T. and
            Tarasinski, Brian and
            Beenakker, Carlo W. J. and
            O'Brien, Thomas E.},
  title = {{Adaptive Weight Estimator for Quantum Error Correction in a Time-Dependent Environment}},
  journal = {Adv. Quantum Technol.},
  volume = {1},
  number = {1},
  pages = {1800012},
  year = {2018},
  doi = {10.1002/qute.201800012}
}

@article{Remm2026Syndromes,
  author = {Remm, Ants and
            Lacroix, Nathan and
            B{\"o}deker, Lukas and
            Genois, Elie and
            Hellings, Christoph and
            Swiadek, Fran{\c c}ois and
            Norris, Graham J. and
            Eichler, Christopher and
            Blais, Alexandre and
            M{\"u}ller, Markus and
            Krinner, Sebastian and
            Wallraff, Andreas},
  title = {{Experimentally informed decoding of stabilizer codes based on syndrome correlations}},
  journal = {Phys. Rev. Research},
  volume = {8},
  number = {1},
  pages = {013044},
  year = {2026},
  doi = {10.1103/z1ng-wg3k}
}

@article{Takou2025Graphs,
  author = {Takou, Evangelia and
            Brown, Kenneth R.},
  title = {{Estimating decoding graphs and hypergraphs of memory quantum error-correction experiments}},
  journal = {Phys. Rev. A},
  volume = {112},
  number = {5},
  pages = {052414},
  year = {2025},
  doi = {10.1103/qcz4-nx4r}
}

@article{Torlai2017,
  author = {Torlai, Giacomo and
            Melko, Roger G.},
  title = {{Neural Decoder for Topological Codes}},
  journal = {Phys. Rev. Lett.},
  volume = {119},
  number = {3},
  pages = {030501},
  year = {2017},
  doi = {10.1103/PhysRevLett.119.030501}
}

@article{Baireuther2018,
  author = {Baireuther, Paul and
            O'Brien, Thomas E. and
            Tarasinski, Brian and
            Beenakker, Carlo W. J.},
  title = {{Machine-learning-assisted correction of correlated qubit errors in a topological code}},
  journal = {Quantum},
  volume = {2},
  pages = {48},
  year = {2018},
  doi = {10.22331/q-2018-01-29-48}
}

@article{Maskara2019,
  author = {Maskara, Nishad and
            Kubica, Aleksander and
            Jochym-O'Connor, Tomas},
  title = {{Advantages of versatile neural-network decoding for topological codes}},
  journal = {Phys. Rev. A},
  volume = {99},
  number = {5},
  pages = {052351},
  year = {2019},
  doi = {10.1103/PhysRevA.99.052351}
}

@article{Baireuther2019,
  author = {Baireuther, P and
            Caio, M D and
            Criger, B and
            Beenakker, C W J and
            O'Brien, T E},
  title = {{Neural network decoder for topological color codes with circuit level noise}},
  journal = {New J. Phys.},
  volume = {21},
  number = {1},
  pages = {013003},
  year = {2019},
  doi = {10.1088/1367-2630/aaf29e}
}

@article{Bausch2024,
  author = {Bausch, Johannes and
            Senior, Andrew W. and
            Heras, Francisco J. H. and
            Edlich, Thomas and
            Davies, Alex and
            Newman, Michael and
            Jones, Cody and
            Satzinger, Kevin and
            Niu, Murphy Yuezhen and
            Blackwell, Sam and
            Holland, George and
            Kafri, Dvir and
            Atalaya, Juan and
            Gidney, Craig and
            Hassabis, Demis and
            Boixo, Sergio and
            Neven, Hartmut and
            Kohli, Pushmeet},
  title = {{Learning high-accuracy error decoding for quantum processors}},
  journal = {Nature},
  volume = {635},
  number = {8040},
  pages = {834--840},
  year = {2024},
  doi = {10.1038/s41586-024-08148-8}
}

@article{Flammia2020Estimation,
  author = {Flammia, Steven T. and
            Wallman, Joel J.},
  title = {{Efficient Estimation of Pauli Channels}},
  journal = {ACM Trans. Quantum Comput.},
  volume = {1},
  number = {1},
  pages = {1--32},
  eid = {3},
  year = {2020},
  doi = {10.1145/3408039}
}

@article{Harper2020Noise,
  author = {Harper, Robin and
            Flammia, Steven T. and
            Wallman, Joel J.},
  title = {{Efficient learning of quantum noise}},
  journal = {Nat. Phys.},
  volume = {16},
  number = {12},
  pages = {1184--1188},
  year = {2020},
  doi = {10.1038/s41567-020-0992-8}
}

@article{Harper2021Sparse,
  author = {Harper, Robin and
            Yu, Wenjun and
            Flammia, Steven T.},
  title = {{Fast Estimation of Sparse Quantum Noise}},
  journal = {PRX Quantum},
  volume = {2},
  number = {1},
  pages = {010322},
  year = {2021},
  doi = {10.1103/PRXQuantum.2.010322}
}

@article{Flammia2021Population,
  author = {Flammia, Steven T. and
            O'Donnell, Ryan},
  title = {{Pauli error estimation via Population Recovery}},
  journal = {Quantum},
  volume = {5},
  pages = {549},
  year = {2021},
  doi = {10.22331/q-2021-09-23-549}
}

@article{Chen2022Estimation,
  author = {Chen, Senrui and
            Zhou, Sisi and
            Seif, Alireza and
            Jiang, Liang},
  title = {{Quantum advantages for Pauli channel estimation}},
  journal = {Phys. Rev. A},
  volume = {105},
  number = {3},
  pages = {032435},
  year = {2022},
  doi = {10.1103/PhysRevA.105.032435}
}

@article{Seif2026Learning,
  author = {Seif, Alireza and
            Chen, Senrui and
            Majumder, Swarnadeep and
            Liao, Haoran and
            Wang, Derek S. and
            Malekakhlagh, Moein and
            Javadi-Abhari, Ali and
            Jiang, Liang and
            Minev, Zlatko K.},
  title = {{Entanglement-enhanced learning of quantum processes at scale}},
  journal = {Nat. Commun.},
  volume = {17},
  number = {1},
  pages = {9000},
  year = {2026},
  doi = {10.1038/s41467-026-75553-0}
}

@article{Caro2024,
  author = {Caro, Matthias C.},
  title = {{Learning Quantum Processes and Hamiltonians via the Pauli Transfer Matrix}},
  journal = {ACM Trans. Quantum Comput.},
  volume = {5},
  number = {2},
  pages = {1--53},
  eid = {14},
  year = {2024},
  doi = {10.1145/3670418}
}

@article{Kunjummen2023,
  author = {Kunjummen, Jonathan and
            Tran, Minh C. and
            Carney, Daniel and
            Taylor, Jacob M.},
  title = {{Shadow process tomography of quantum channels}},
  journal = {Phys. Rev. A},
  volume = {107},
  number = {4},
  pages = {042403},
  year = {2023},
  doi = {10.1103/PhysRevA.107.042403}
}

@article{Levy2024,
  author = {Levy, Ryan and
            Luo, Di and
            Clark, Bryan K.},
  title = {{Classical shadows for quantum process tomography on near-term quantum computers}},
  journal = {Phys. Rev. Research},
  volume = {6},
  number = {1},
  pages = {013029},
  year = {2024},
  doi = {10.1103/PhysRevResearch.6.013029}
}

@article{Mele2026,
  author = {Mele, Antonio Anna and
            Bittel, Lennart},
  title = {{Optimal learning of quantum channels in diamond distance}},
  journal = {Nat. Phys.},
  year = {2026},
  doi = {10.1038/s41567-026-03499-7}
}

@article{Huang2021,
  author = {Huang, Hsin-Yuan and
            Kueng, Richard and
            Preskill, John},
  title = {{Information-Theoretic Bounds on Quantum Advantage in Machine Learning}},
  journal = {Phys. Rev. Lett.},
  volume = {126},
  number = {19},
  pages = {190505},
  year = {2021},
  doi = {10.1103/PhysRevLett.126.190505}
}

@article{Huang2022,
  author = {Huang, Hsin-Yuan and
            Broughton, Michael and
            Cotler, Jordan and
            Chen, Sitan and
            Li, Jerry and
            Mohseni, Masoud and
            Neven, Hartmut and
            Babbush, Ryan and
            Kueng, Richard and
            Preskill, John and
            McClean, Jarrod R.},
  title = {{Quantum advantage in learning from experiments}},
  journal = {Science},
  volume = {376},
  number = {6598},
  pages = {1182--1186},
  year = {2022},
  doi = {10.1126/science.abn7293}
}

@article{Bisio2010Learning,
  author = {Bisio, Alessandro and
            Chiribella, Giulio and
            D'Ariano, Giacomo Mauro and
            Facchini, Stefano and
            Perinotti, Paolo},
  title = {{Optimal quantum learning of a unitary transformation}},
  journal = {Phys. Rev. A},
  volume = {81},
  number = {3},
  pages = {032324},
  year = {2010},
  doi = {10.1103/PhysRevA.81.032324}
}

@article{Chiribella2009Networks,
  author = {Chiribella, Giulio and
            D'Ariano, Giacomo Mauro and
            Perinotti, Paolo},
  title = {{Theoretical framework for quantum networks}},
  journal = {Phys. Rev. A},
  volume = {80},
  number = {2},
  pages = {022339},
  year = {2009},
  doi = {10.1103/PhysRevA.80.022339}
}

@misc{Li2026Petz,
  author = {Li, Chenxu and
            Cheng, Caisheng},
  title = {{The price of reversing unknown quantum noise}},
  year = {2026},
  eprint = {2612.29409v1},
  archivePrefix = {arXiv}
}

@misc{Cheng2026Switch,
  author = {Cheng, Caisheng and
            Li, Chenxu},
  title = {{Simulating the quantum switch and Stinespring dilation with quantum circuits is too inefficient to be possible}},
  year = {2026},
  eprint = {2611.10615v5},
  archivePrefix = {arXiv}
}

@article{Beny2010Conditions,
  author = {B{\'e}ny, C{\'e}dric and
            Oreshkov, Ognyan},
  title = {{General Conditions for Approximate Quantum Error Correction and Near-Optimal Recovery Channels}},
  journal = {Phys. Rev. Lett.},
  volume = {104},
  number = {12},
  pages = {120501},
  year = {2010},
  doi = {10.1103/PhysRevLett.104.120501}
}

@article{Beny2011Simulation,
  author = {B{\'e}ny, C{\'e}dric and
            Oreshkov, Ognyan},
  title = {{Approximate simulation of quantum channels}},
  journal = {Phys. Rev. A},
  volume = {84},
  number = {2},
  pages = {022333},
  year = {2011},
  doi = {10.1103/PhysRevA.84.022333}
}

@FOOTNOTE{SupplementalMaterial,
  key = {SupplementalMaterial},
  note = {See the Supplemental Material following this Letter for the query model and the full proofs of Theorems~1--3. It includes Refs.~\cite{Schumacher1996,Choi,Fletcher2007Recovery,Wechs,Quintino,Chiribella2009Networks,Knill1997QEC,Nielsen,Keyl,OW,Beny2010Conditions,ZLwc,PSTWwc,SpectrumWC,CNwc,SionWC}.}
}
\end{document}


\raggedbottom
\clubpenalty=10000
\widowpenalty=10000
\displaywidowpenalty=10000

\title{\texorpdfstring{Supplemental Material for\\``No-go theorems for optimal quantum error correction with unknown noise''}%
                      {Supplemental Material for No-go theorems for optimal quantum error correction with unknown noise}}

\makeatletter
\let\singleauthornote\frontmatter@footnote
\newcommand{\separateauthornotes}[1]{%
  \begingroup
  \def\@join##1##2##3{%
    \if\relax\detokenize{##2}\relax\else ##2\comma@space\fi
    \singleauthornote{##3}}%
  #1\endgroup}
\AddToHook{cmd/doauthor/before}{\let\frontmatter@footnote\separateauthornotes}
\makeatother
\author{Caisheng Cheng}
\thanks{These authors contribute equally to this work.}
\email{ccs112202@mail.ustc.edu.cn}
\affiliation{Hefei National Laboratory for Physical Sciences at Microscale and Department of Modern Physics, University of Science and Technology of China, Hefei, Anhui, China}
\affiliation{Shanghai Branch, CAS Centre for Excellence and Synergetic Innovation Centre in Quantum Information and Quantum Physics, University of Science and Technology of China, Shanghai 201315, China}
\affiliation{Shanghai Research Center for Quantum Sciences, Shanghai 201315, China}

\author{Chenxu Li}
\thanks{These authors contribute equally to this work.}
\affiliation{Center for Quantum Information, Institute for Interdisciplinary Information Sciences (IIIS), Tsinghua University, Beijing 100084, China}

\maketitle

Section~\ref{sec:recovery} introduces the query model for quantum error correction with a fixed encoding of $k$ logical qubits into $n>k$ physical qubits.
Section~\ref{sec:exact} proves that no deterministic protocol using finitely many additional queries can attain the optimal entanglement fidelity for every unknown noise channel.
Section~\ref{sec:approx} shows that the optimal query complexity for a fidelity loss of at most $\delta$ is $\Theta(4^n/\delta^2)$ for $0<\delta\leq1/4$.
The Bell test used here evaluates the entanglement fidelity of the maximally mixed logical state.
Section~\ref{sec:wc} establishes the same optimal scaling when we optimize a single decoder for the worst case over all logical input states.

\setcounter{tocdepth}{2}
\begingroup
\hypersetup{linkcolor=blue}
\tableofcontents
\endgroup
\newpage

\section{Quantum error correction and recovery channels}
\label{sec:recovery}

For a fixed quantum code, knowledge of the noise allows the receiver to
choose a recovery channel that maximizes the entanglement fidelity.
Can a single protocol attain this optimum for every unknown noise channel
given only finitely many additional uses of that channel?

Let $V\colon\HH_L\to\HH_B$ be a known isometry encoding $k$ logical qubits
into $n$ physical qubits, with $n>k\geq1$. We write $d=2^k$, $d_B=2^n$
and $\V(X)=VXV^\dagger$. To test how well the code preserves entanglement,
we prepare $\ket{\Phi_L}=d^{-1/2}\sum_{j=1}^d\ket j_{L'}\ket j_L$ and
transmit $L$ through the encoder followed by the noise channel
$\N\colon B\to B$. The receiver applies a decoding channel $\D\colon B\to L$
to the output without access to the reference $L'$.
We test the resulting state of $L'L$ with the Bell projection
$\Phi_L=\ket{\Phi_L}\!\bra{\Phi_L}$. The probability of passing this test
is the entanglement fidelity of the maximally mixed logical state
$I_L/d$~\cite{Schumacher}. In terms of the Kraus operators $N_i$ of $\N$
and $D_\mu$ of $\D$, we find
\begin{align}
 \Fe(\D\circ\N\circ\V)
 &=\Tr\!\left[\Phi_L\bigl(\id_{L'}\otimes(\D\circ\N\circ\V)\bigr)(\Phi_L)\right]
   =\sum_{\mu,i}\left|\bra{\Phi_L}(I_{L'}\otimes D_\mu N_i V)\ket{\Phi_L}\right|^2
   \nonumber\\
 &=\frac1{d^2}\sum_{\mu,i}\left|\sum_{j=1}^d\bra jD_\mu N_i V\ket j\right|^2
   =\frac1{d^2}\sum_{\mu,i}\left|\Tr(D_\mu N_i V)\right|^2 .
 \label{eq:bell}
\end{align}
For each pair $(i,\mu)$, the amplitudes from the different logical basis
states add coherently before the squared moduli are summed over the Kraus indices.

To optimize over decoders for a given $\N$, we evaluate the Bell
probability on the joint state $\rho_{L'B}$ just before decoding.
In the Heisenberg picture the decoder enters only through the effect
$E_{\D}$ obtained by pulling the Bell projection back through $\D$.
Thus the encoded noise and the adjoint of the decoder act on the same
projection $\Phi_L$ to give $\rho_{L'B}$ and $E_{\D}$, respectively.
We use the Choi representation~\cite{Choi} with the input copy
first, writing $\ketket K=\sum_j\ket j_X\otimes K\ket j$ for
$K\colon\HH_X\to\HH_Y$ and
$J^\M_{XY}=\sum_{j,r}\ket j\!\bra r_X\otimes\M(\ket j\!\bra r)$
for a linear map $\M\colon X\to Y$. In this convention $\M$ is a
channel precisely when $J^\M_{XY}\succeq0$ and $\Tr_Y J^\M_{XY}=I_X$.
Using $\D^\dagger(O)=\sum_\mu D_\mu^\dagger OD_\mu$, we find
\begin{align}
 \rho_{L'B}
 &=\bigl(\id_{L'}\otimes(\N\circ\V)\bigr)(\Phi_L)
   =\frac1d\sum_{j,r=1}^d\ket j\!\bra r_{L'}\otimes\N(V\ket j\!\bra r V^\dagger)
   =\frac{J^{\N\circ\V}_{L'B}}d
   =\frac1d\sum_i\ketket{N_iV}\!\brabra{N_iV},
   \nonumber\\
 \Tr_B\rho_{L'B}
 &=\frac1d\sum_{j,r=1}^d\ket j\!\bra r_{L'}\sum_i\bra r V^\dagger N_i^\dagger N_i V\ket j
   =\frac1d\sum_i\bigl(V^\dagger N_i^\dagger N_i V\bigr)^T
   =\frac{(V^\dagger V)^T}d=\frac{I_{L'}}d ,
 \label{eq:state}\\[2pt]
 E_{\D}
 &=(\id_{L'}\otimes\D^\dagger)(\Phi_L)
   =\frac1d\sum_{j,r=1}^d\ket j\!\bra r_{L'}\otimes\D^\dagger(\ket j\!\bra r)
   =\frac{J^{\D^\dagger}_{L'B}}d
   =\frac1d\sum_\mu\ketket{D_\mu^\dagger}\!\brabra{D_\mu^\dagger},
   \nonumber\\
 \Tr_{L'} E_{\D}
 &=\frac1d\sum_{\mu}\sum_{j=1}^dD_\mu^\dagger\ket j\!\bra jD_\mu
   =\frac1d\sum_\mu D_\mu^\dagger D_\mu
   =\frac{\D^\dagger(I_L)}d=\frac{I_B}d .
 \label{eq:effect}
\end{align}
Here $T$ denotes transposition in the chosen basis.
Since $\id_{L'}\otimes\D^\dagger$ is positive and unital,
$0\preceq E_{\D}\preceq I_{L'B}$, with $\Tr E_{\D}=d_B/d$
by Eq.~\eqref{eq:effect}. The Bell probability in Eq.~\eqref{eq:bell}
is thus linear in the effect,
\begin{align}
 \Fe(\D\circ\N\circ\V)
 &=\Tr\!\left[\Phi_L(\id_{L'}\otimes\D)(\rho_{L'B})\right]
   =\Tr\!\left[(\id_{L'}\otimes\D^\dagger)(\Phi_L)\rho_{L'B}\right]
   =\Tr(E_{\D}\rho_{L'B}) .
 \label{eq:overlap}
\end{align}
Conversely, let $E\succeq0$ satisfy $\Tr_{L'}E=I_B/d$. A decomposition
$dE=\sum_\mu\ketket{D_\mu^\dagger}\!\brabra{D_\mu^\dagger}$ into
positive operators of rank one gives
$\sum_\mu D_\mu^\dagger D_\mu=d\,\Tr_{L'}E=I_B$.
Hence $\D(X)=\sum_\mu D_\mu XD_\mu^\dagger$ is a decoding channel
and Eq.~\eqref{eq:effect} gives $E_{\D}=E$. Maximizing the entanglement
fidelity over all decoders therefore yields the semidefinite
program~\cite{Fletcher}
\begin{align}
 \Fopt(\N)
 =\max_{\D:B\to L}\Fe(\D\circ\N\circ\V)
 =\max_{\substack{E\succeq0\\ \Tr_{L'}E=I_B/d}}\Tr(E\rho_{L'B}).
 \label{eq:optimum}
\end{align}

The decoder attaining the maximum in Eq.~\eqref{eq:optimum} may depend on
$\N$. When the noise is unknown, we fix a single protocol~$\mathfrak S$
for all $\N$. The receiver has $q$ queries to the same memoryless channel
in addition to the original transmission. These queries induce the decoding
channel $\B_{\N}=\mathfrak S(\N,\ldots,\N)\colon B\to L$.

The noise enters Eq.~\eqref{eq:optimum} only through $\rho_{L'B}$.
One query prepares a copy of this state if the receiver encodes and
transmits half of a fresh maximally entangled pair. By retaining the
other half of each pair, the receiver can use $q$ parallel queries to
measure $\rho_{L'B}^{\otimes q}$ collectively.

More generally, an ordinary circuit can probe $\N$ on the full physical
space, with inputs entangled with a quantum memory. Each query returns
only the channel output. The circuit may choose inputs adaptively and
process the probes jointly with the data. Discarding the internal
measurement records leaves $\B_{\N}$. The bound $q$ applies on every
branch and includes calls made before the data arrive. Unused calls may
be made on auxiliary states and their outputs discarded. For $q=0$ the
decoder is fixed.

For $\delta\geq0$, let $Q_{\mathrm{QEC}}(k,n,\delta)$ be the least $q$
for which an ordinary circuit achieves
\begin{align}
 \sup_{\N:B\to B}\left[\Fopt(\N)-\Fe(\B_{\N}\circ\N\circ\V)\right]\leq\delta
 \label{eq:loss}
\end{align}
over all channels on $B$, with $Q_{\mathrm{QEC}}=\infty$ if no finite $q$
suffices. This minimum is independent of the encoding. Any other known
encoding has the form $V'=U_B V$ for a unitary $U_B$ on $B$. Then
$\N\circ\V'=(\N\circ\mathcal U_B)\circ\V$, where $\mathcal U_B(X)=U_B XU_B^\dagger$.
Prepending $U_B$ to each query simulates $\N\circ\mathcal U_B$ at the same
cost, and $U_B^\dagger$ gives the reverse simulation.

For the lower bounds we allow deterministic quantum supermaps with no
prescribed causal order among the queries~\cite{Wechs,Quintino}.
Let $\Lambda_r\colon X_r\to Y_r$ be the channel inserted in slot $r$,
where $X_r$ and $Y_r$ are copies of $B$. In the Choi representation
$\mathfrak S$ acts by a completely positive map from the joint system
$X_1Y_1\cdots X_qY_q$ to $BL$. This map has fixed Kraus operators
$M_\lambda$ and Choi operator $W_{\mathfrak S}\succeq0$, the process
matrix written with $BL$ first. Applying the identity
$\M(O)=\Tr_X[(O^T\otimes I_Y)J^\M_{XY}]$ to the product of the slot
Choi operators gives the link product~\cite{CDP,Wechs}
\begin{align}
 J^{\mathfrak S(\Lambda_1,\ldots,\Lambda_q)}_{BL}
 &=\Tr_{X_1Y_1\cdots X_qY_q}\!\left[W_{\mathfrak S}
   \left(I_{BL}\otimes(J^{\Lambda_1}_{X_1Y_1})^T\otimes\cdots
                   \otimes(J^{\Lambda_q}_{X_qY_q})^T\right)\right]
   \nonumber\\
 &=\sum_\lambda M_\lambda
   \left(J^{\Lambda_1}_{X_1Y_1}\otimes\cdots\otimes
         J^{\Lambda_q}_{X_qY_q}\right)M_\lambda^\dagger .
 \label{eq:process}
\end{align}
Determinism requires that the decoder preserve the trace for every
independent choice of the slot channels,
\begin{align}
 \Tr_L J^{\mathfrak S(\Lambda_1,\ldots,\Lambda_q)}_{BL}
 &=I_B\qquad\text{for all}\quad J^{\Lambda_r}_{X_rY_r}\succeq0,\quad
       \Tr_{Y_r}J^{\Lambda_r}_{X_rY_r}=I_{X_r}\quad(1\leq r\leq q).
 \label{eq:normalization}
\end{align}
Thus if $\N=\sum_a p_a\N_a$ is a mixture of channels, each
$\mathfrak S(\N_{a_1},\ldots,\N_{a_q})$ in the multilinear expansion
of $\B_{\N}$ is itself a decoding channel.

We can now express the Bell test directly in terms of the queries.
Inserting $J^\N=\sum_i\ketket{N_i}\!\brabra{N_i}$ in each slot of
Eq.~\eqref{eq:process} gives
${\ketket{D_\mu}=M_\lambda(\bigotimes_{r=1}^q\ketket{N_{i_r}})}$
for the Kraus operators of $\B_{\N}$, with $\mu=(\lambda,i_1,\ldots,i_q)$
and the empty tensor product equal to $1$. The original transmission
contributes a separate index $i_0$ to the Kraus operators $D_\mu N_{i_0}V$
of $\Lambda=\B_{\N}\circ\N\circ\V$. Using
$\ketket{DK}=(K^T\otimes I_L)\ketket D$, we obtain the failure probability
\begin{align}
 1-\Fe(\Lambda)
 &=\Tr\!\left[(I_{L'L}-\Phi_L)\frac{J^\Lambda_{L'L}}d\right]
   =\frac1d\sum_{\mu,i_0}
     \norm{(I_{L'L}-\Phi_L)\ketket{D_\mu N_{i_0}V}}^2
     \nonumber\\
 &=\frac1d\sum_{\lambda,i_0,\ldots,i_q}
     \norm{(I_{L'L}-\Phi_L)
       \big[(N_{i_0}V)^T\otimes I_L\big]M_\lambda
       \big(\ketket{N_{i_1}}\otimes\cdots\otimes\ketket{N_{i_q}}\big)}^2 .
 \label{eq:perfect}
\end{align}
For perfectly correctable noise, $\Fopt(\N)=1$ and this probability
equals the loss for that channel in Eq.~\eqref{eq:loss}. At the optimum
each squared norm in Eq.~\eqref{eq:perfect} vanishes, so that every
$D_\mu N_{i_0}V$ is proportional to $I_L$ and $\Lambda=\id_L$.
For a universally optimal protocol, the same $M_\lambda$ must make
all these terms vanish for every such $\N$.

\section{No-go theorem for optimal quantum error correction with unknown noise}
\label{sec:exact}

A fixed protocol can induce different decoders $\B_{\N}$ for different
noise channels. Equation~\eqref{eq:perfect} links their performance
through the same Kraus operators $M_\lambda$ of the supermap.

\begin{theorem}
\label{thm:exact}
Fix $n>k\geq1$, a known encoding isometry $V$ and $q<\infty$.
No deterministic quantum protocol using at most $q$ additional queries
to an unknown noise channel $\N\colon B\to B$ can achieve optimal
quantum error correction for every $\N$. This includes deterministic
supermaps with no prescribed causal order among the queries.
\end{theorem}

\begin{proof}
Suppose a single deterministic supermap $\mathfrak S$ with $q<\infty$
slots attains $\Fe(\B_{\N}\circ\N\circ\V)=\Fopt(\N)$ for every $\N$.
For each perfectly correctable channel, the failure probability in
Eq.~\eqref{eq:perfect} must then vanish.

Consider noise channels with a common identity component.
For any such $\N$, choose a Kraus representation with $N_0=\sqrt p\,I_B$
for some $p>0$. Taking $p\ketket{I_B}\!\brabra{I_B}$ from $J^\N$ in
every slot gives a contribution $p^q\D_0$ to $\B_{\N}$, where
$\D_0=\mathfrak S(\id_B,\ldots,\id_B)$. Writing
$\ketket{D_\lambda^{(0)}}=M_\lambda\ketket{I_B}^{\otimes q}$, we obtain
from Eqs.~\eqref{eq:process} and~\eqref{eq:normalization}
\begin{align}
 J^{\D_0}_{BL}
 &=\sum_\lambda M_\lambda
    \big(\ketket{I_B}\!\brabra{I_B}\big)^{\otimes q}M_\lambda^\dagger
   =\sum_\lambda\ketket{D_\lambda^{(0)}}\!\brabra{D_\lambda^{(0)}},
 \qquad
 \Tr_L J^{\D_0}_{BL}
   =\left(\sum_\lambda D_\lambda^{(0)\dagger}D_\lambda^{(0)}\right)^T=I_B .
 \label{eq:identitydecoder}
\end{align}
Thus $\D_0$ is a decoding channel independent of $\N$. For $q=0$ it is
the decoder of the protocol itself.

To isolate its contribution to the Bell test, we set
$i_1=\cdots=i_q=0$ in Eq.~\eqref{eq:perfect} while summing over all
$\lambda$ and all errors $i_0$ in the original transmission.
The nonnegativity of each squared norm gives
\begin{align}
 1-\Fe(\B_{\N}\circ\N\circ\V)
 &=\frac1d\sum_{\lambda,i_0,\ldots,i_q}
 \norm{(I_{L'L}-\Phi_L)
  \big[(N_{i_0}V)^T\otimes I_L\big]M_\lambda
  \big(\ketket{N_{i_1}}\otimes\cdots\otimes\ketket{N_{i_q}}\big)}^2
 \nonumber\\
 &\geq\frac1d\sum_{\lambda,i_0}
 \norm{(I_{L'L}-\Phi_L)
  \big[(N_{i_0}V)^T\otimes I_L\big]M_\lambda
  \big(\sqrt p\,\ketket{I_B}\otimes\cdots\otimes\sqrt p\,\ketket{I_B}\big)}^2
 \nonumber\\
 &=\frac{p^q}{d}\sum_{\lambda,i_0}
 \norm{(I_{L'L}-\Phi_L)
  \big[(N_{i_0}V)^T\otimes I_L\big]\ketket{D_\lambda^{(0)}}}^2
 =\frac{p^q}{d}\sum_{\lambda,i_0}
 \norm{(I_{L'L}-\Phi_L)\ketket{D_\lambda^{(0)}N_{i_0}V}}^2
 \nonumber\\
 &=\frac{p^q}{d}\sum_{\lambda,i_0}
 \brabra{D_\lambda^{(0)}N_{i_0}V}
 \left(I_{L'L}-\frac{\ketket{I_L}\!\brabra{I_L}}{d}\right)
 \ketket{D_\lambda^{(0)}N_{i_0}V}
 \nonumber\\
 &=\frac{p^q}{d}\sum_{\lambda,i_0}
 \left\{\Tr\!\left[V^\dagger N_{i_0}^\dagger D_\lambda^{(0)\dagger}
              D_\lambda^{(0)}N_{i_0}V\right]
       -\frac1d\left|\Tr(D_\lambda^{(0)}N_{i_0}V)\right|^2\right\}
 \nonumber\\
 &=p^q\left\{\frac1d\Tr\!\left[V^\dagger\sum_{i_0}N_{i_0}^\dagger
       \left(\sum_\lambda D_\lambda^{(0)\dagger}D_\lambda^{(0)}\right)
       N_{i_0}V\right]
       -\frac1{d^2}\sum_{\lambda,i_0}\left|\Tr(D_\lambda^{(0)}N_{i_0}V)\right|^2\right\}
 \nonumber\\
 &=p^q\left[1-\frac1{d^2}\sum_{\lambda,i_0}
        \left|\Tr(D_\lambda^{(0)}N_{i_0}V)\right|^2\right]
      =p^q\left[1-\Fe(\D_0\circ\N\circ\V)\right].
 \label{eq:common}
\end{align}
Here the trace reduces to $\Tr(V^\dagger V)=d$, since
$\sum_{i_0}N_{i_0}^\dagger(\sum_\lambda D_\lambda^{(0)\dagger}D_\lambda^{(0)})N_{i_0}
=\sum_{i_0}N_{i_0}^\dagger N_{i_0}=I_B$ by Eq.~\eqref{eq:identitydecoder}.
The remaining sum gives the fidelity in Eq.~\eqref{eq:bell}.

For each such $\N$ with $\Fopt(\N)=1$, our assumption makes the left
side of Eq.~\eqref{eq:common} vanish. Since $p^q>0$ for every finite
$q$, the same decoder $\D_0$ must attain $\Fe(\D_0\circ\N\circ\V)=1$,
or equivalently $\D_0\circ\N\circ\V=\id_L$, for all these channels.

We now construct channels for which the same syndrome requires different
logical corrections. Since $d_B\geq2d$, choose a second isometry
$V_1\colon\HH_L\to\HH_B$ with $V^\dagger V_1=0$. For each fixed
logical unitary $U_L$, we transfer the state to the orthogonal copy
of the code via $V_1U_L$ with probability $1/2$. To specify the noise on
arbitrary query inputs, write $\Pi=VV^\dagger$, $\Pi_1=V_1V_1^\dagger$
and extend the transfer to a unitary exchange on $B$,
\begin{align}
 W_{U_L}=V_1U_LV^\dagger+VU_L^\dagger V_1^\dagger+I_B-\Pi-\Pi_1,\qquad
 \N_{U_L}(X)=\tfrac12 X+\tfrac12 W_{U_L}XW_{U_L}^\dagger .
 \label{eq:exchange}
\end{align}
Here $W_{U_L}V=V_1U_L$, $W_{U_L}V_1=VU_L^\dagger$, and the exchange
fixes the orthogonal complement. Thus $W_{U_L}^\dagger=W_{U_L}$ and
$W_{U_L}^2=I_B$.

\begin{samepage}
In the bases induced by $V$ and $V_1$, the output for an encoded input has the block form
\begin{align}
 (\N_{U_L}\circ\V)(X)
 &=\frac12 VXV^\dagger+\frac12 W_{U_L}VXV^\dagger W_{U_L}^\dagger
   =\frac12 VXV^\dagger+\frac12 V_1U_LXU_L^\dagger V_1^\dagger
 \ \cong\ \frac12
 \begin{pmatrix}
 X&0&0\\
 0&U_LXU_L^\dagger&0\\
 0&0&0
 \end{pmatrix}.
 \label{eq:syndromes}
\end{align}
The last block is absent for $n=k+1$. For known $U_L$, the receiver
measures $\{\Pi,\Pi_1,I_B-\Pi-\Pi_1\}$, applies $V^\dagger$ or
$U_L^\dagger V_1^\dagger$ on the respective code spaces and prepares
a fixed state otherwise. Indeed, $N_0=I_B/\sqrt2$ and
$N_1=W_{U_L}/\sqrt2$ satisfy the Knill--Laflamme conditions~\cite{KL},
\begin{align}
 \begin{pmatrix}
  V^\dagger N_0^\dagger N_0V & V^\dagger N_0^\dagger N_1V\\
  V^\dagger N_1^\dagger N_0V & V^\dagger N_1^\dagger N_1V
 \end{pmatrix}
 &=\frac12
 \begin{pmatrix}
  V^\dagger V & V^\dagger V_1U_L\\
  U_L^\dagger V_1^\dagger V & U_L^\dagger V_1^\dagger V_1U_L
 \end{pmatrix}
 =\frac12
 \begin{pmatrix}
 I_L&0\\0&I_L
 \end{pmatrix}.
 \label{eq:individual}
\end{align}
\end{samepage}
Thus $\Fopt(\N_{U_L})=1$ for every $U_L$, and Eq.~\eqref{eq:common}
with $p=1/2$ requires the same fidelity for $\D_0$.
Substituting the two errors into the sum of squared norms for $\D_0$
and using $\Phi_L\ketket K=d^{-1}\Tr(K)\ketket{I_L}$, we find
\begin{align*}
 0&=1-\Fe(\D_0\circ\N_{U_L}\circ\V)
   =\frac1d\sum_{\lambda,i_0}
      \norm{(I_{L'L}-\Phi_L)\ketket{D_\lambda^{(0)}N_{i_0}V}}^2\\
  &=\frac1{2d}\sum_\lambda\left[
     \norm{(I_{L'L}-\Phi_L)\ketket{D_\lambda^{(0)}V}}^2
     +\norm{(I_{L'L}-\Phi_L)\ketket{D_\lambda^{(0)}V_1U_L}}^2\right]\\
  &=\frac1{2d}\sum_\lambda\left[
     \norm{\ketket{D_\lambda^{(0)}V}-
       \frac{\Tr(D_\lambda^{(0)}V)}d\ketket{I_L}}^2+
     \norm{\ketket{D_\lambda^{(0)}V_1U_L}-
       \frac{\Tr(D_\lambda^{(0)}V_1U_L)}d\ketket{I_L}}^2\right].
\end{align*}
Both squares vanish for every $\lambda$. In particular,
$D_\lambda^{(0)}V_1U_L=d^{-1}\Tr(D_\lambda^{(0)}V_1U_L)I_L$ for every
logical unitary $U_L$.

For a fixed $U_L$, Eq.~\eqref{eq:individual} pairs the identity with
$W_{U_L}$. A common decoder must also correct $W_{U_L}$ and $W_{U_L'}$
jointly~\cite{KL,Nielsen}. Inserting its completeness relation
from Eq.~\eqref{eq:identitydecoder} into the cross term gives
\begin{align}
 V^\dagger W_{U_L}^\dagger W_{U_L'}V
 &=V^\dagger W_{U_L}^\dagger
    \left(\sum_\lambda D_\lambda^{(0)\dagger}D_\lambda^{(0)}\right) W_{U_L'}V
   =\sum_\lambda(D_\lambda^{(0)}W_{U_L}V)^\dagger(D_\lambda^{(0)}W_{U_L'}V)
 \nonumber\\
 &=\sum_\lambda(D_\lambda^{(0)}V_1U_L)^\dagger(D_\lambda^{(0)}V_1U_L')
   =\frac1{d^2}\sum_\lambda
    \overline{\Tr(D_\lambda^{(0)}V_1U_L)}\,
              \Tr(D_\lambda^{(0)}V_1U_L')\,I_L .
 \label{eq:cross}
\end{align}
Directly from Eq.~\eqref{eq:exchange}, the same product is
$V^\dagger W_{U_L}^\dagger W_{U_L'}V=U_L^\dagger V_1^\dagger V_1U_L'
=U_L^\dagger U_L'$. Thus all logical unitaries would have to agree
up to a phase, which is impossible for $d\geq2$. Indeed, the same
input $V_1YV_1^\dagger$ would have to be decoded as $U_L^\dagger YU_L$
for every logical state $Y$ and every $U_L$. Hence no such protocol
attains $\Fopt(\N)$ for every $\N$, and $Q_{\mathrm{QEC}}(k,n,0)=\infty$.
\end{proof}

\begin{corollary}
\label{cor:pair}
For each such code, there are two individually correctable unital channels
of Kraus rank two for which no deterministic protocol with a finite query
bound attains both optima, even given both channel descriptions.
\end{corollary}

\begin{proof}
Set $U_L=I_L$ and $U_L'=Z_1$ (Pauli $Z$ on the first logical qubit)
in Eq.~\eqref{eq:exchange}. Each channel is unital with two linearly
independent Kraus operators mapping the code onto orthogonal subspaces.
Equation~\eqref{eq:normalization} still allows $\id_B$ in all slots.
By Eqs.~\eqref{eq:common} and~\eqref{eq:cross}, attaining both optima
would make $Z_1$ proportional to $I_L$.
\end{proof}

For a loss at most $\delta>0$ in Eq.~\eqref{eq:loss}, Eq.~\eqref{eq:common}
gives $1-\Fe(\D_0\circ\N_{U_L}\circ\V)\leq 2^q\delta$, a vacuous bound
once $2^{-q}\leq\delta$. The output in Eq.~\eqref{eq:syndromes} is block
diagonal. In Sec.~S3 we derive a sharper lower bound using noise that
preserves coherence between a known output subspace and an unknown one.
The population in the latter is quadratic in the transfer amplitude,
whereas the off-diagonal blocks can contribute to the entanglement
fidelity in Eq.~\eqref{eq:bell} to first order.

\section{Query complexity of approaching the optimal entanglement fidelity}
\label{sec:approx}

Section~S2 shows that no single deterministic protocol with finitely many
queries attains the optimal entanglement fidelity for every noise channel.
How many additional uses of the unknown channel are needed to bring
the fidelity within $\delta$ of its optimum uniformly over all channels?

\begin{theorem}
\label{thm:approx}
For any known encoding of $k$ logical qubits into $n$ physical qubits,
with $n>k\geq1$ and $0<\delta\leq1/4$, the query complexity of achieving
a loss of at most $\delta$ in Eq.~\eqref{eq:loss} is
\begin{align}
 Q_{\mathrm{QEC}}(k,n,\delta)=\Theta\!\left(\frac{4^n}{\delta^2}\right).
 \label{eq:scaling}
\end{align}
The implicit constants are independent of $k,n$ and $\delta$.
The lower bound holds for all deterministic quantum supermaps satisfying
Eq.~\eqref{eq:normalization}, irrespective of the causal order of the
queries. A parallel circuit achieves the matching upper bound.
\end{theorem}

\subsection{A lower bound from logical coherence}
\label{sec:coherence}

For a fixed decoder, the two syndromes in Eq.~\eqref{eq:syndromes}
contribute incoherently to the entanglement fidelity. To retain a
relative phase at the output, we let two components of a logical
qubit share the same environment record. One component reaches a
known subspace, while the other reaches an unknown orthogonal
subspace with amplitude $a$. The coherence between them will determine
how much the decoder can gain in entanglement fidelity.

Write $\ket{\alpha,j}=\iota_\alpha\ket j$ for the logical basis, where
$\alpha=0,1$ labels the first qubit and $1\leq j\leq m=d/2$. The two
isometries $\iota_\alpha$ have range projections
$P_\alpha=\iota_\alpha\iota_\alpha^\dagger$, so that $Z_1=P_0-P_1$.
Split $\HH_B=\HH_0\oplus\HH_1$ into two spaces of equal dimension.
For $\ell=2^{n-k}-1$, we can fill $\HH_0$ with $\ell+1$ orthogonal
copies of $\mathbb C^m$, with embeddings $A_1,\ldots,A_\ell,C$.
In $\HH_1$ take the first $h=m\ell=(d_B-d)/2$ columns of a Haar
distributed unitary as an isometry $U$, leaving $m$ columns unused.
With the same ordering in the two spaces, put
$A\ket{j,s}=A_s\ket j$ and $U\ket{j,s}=U_s\ket j=\ket{u_{js}}$.
Thus $A_t^\dagger A_s=U_t^\dagger U_s=\delta_{ts}I_m$.

For $0<a\leq1$ define the action of the noise on the code by the Kraus operators
\begin{align}
 K_s=\frac{A_s\iota_0^\dagger+aU_s\iota_1^\dagger}{\sqrt\ell}
 \quad(1\leq s\leq\ell),\qquad
 K_*=\sqrt{1-a^2}\,C\iota_1^\dagger .
 \label{eq:components}
\end{align}
The first $\ell$ operators satisfy $\sum_s K_s^\dagger K_s=P_0+a^2P_1$.
The remaining term $K_*^\dagger K_*=(1-a^2)P_1$ completes the normalization.
Since queries may probe the whole physical system, we specify $\N_U$
on $B$ by $G_s=K_sV^\dagger$, $G_*=K_*V^\dagger$ and
$G_\perp=I_B-VV^\dagger$. These give
$\sum_e G_e^\dagger G_e=VV^\dagger+G_\perp=I_B$.
For a logical input $X$ write $X_{\alpha\beta}=\iota_\alpha^\dagger X\iota_\beta$.
Using $A$ and $C$ to identify the outer two spaces in
$\ran A\oplus\HH_1\oplus\ran C$, we find
\begin{align}
 (\N_U\circ\V)(X)
 &=\frac1\ell\sum_s(A_s\iota_0^\dagger+aU_s\iota_1^\dagger)
       X(\iota_0 A_s^\dagger+a\iota_1U_s^\dagger)+(1-a^2)C X_{11}C^\dagger
 \nonumber\\
 &=\frac1\ell\sum_s\left(A_sX_{00}A_s^\dagger
 +aA_s X_{01} U_s^\dagger+aU_s X_{10} A_s^\dagger
 +a^2U_sX_{11}U_s^\dagger\right)+(1-a^2)CX_{11}C^\dagger
 \nonumber\\
 &\cong
 \begin{pmatrix}
 (X_{00}\otimes I_\ell)/\ell & a(X_{01}\otimes I_\ell)U^\dagger/\ell & 0\\[2pt]
 aU(X_{10}\otimes I_\ell)/\ell & a^2 U(X_{11}\otimes I_\ell)U^\dagger/\ell &0\\[2pt]
 0&0&(1-a^2)X_{11}
 \end{pmatrix}.
 \label{eq:coherentblocks}
\end{align}
The population in $\HH_1$ is $a^2\Tr X_{11}$, while both off-diagonal
blocks are linear in $a$. In particular, replacing $U$ by $-U$ leaves
the populations and the output subspaces unchanged and reverses the
sign of both off-diagonal blocks.

When $U$ is known, the receiver can return $A_s\ket j$ and $U_s\ket j$
to $\ket{0,j}$ and $\ket{1,j}$ with the same recovery operator.
Take $R_t=\iota_0 A_t^\dagger+\iota_1U_t^\dagger$ and $R_*=\iota_1 C^\dagger$.
As $\sum_tR_t^\dagger R_t+R_*^\dagger R_*=AA^\dagger+UU^\dagger+CC^\dagger$,
we complete the decoder $\D_U$ by preparing a fixed logical state on
the orthogonal complement.

\begin{samepage}
On the code we have $R_tK_*=R_*K_s=0$, $R_*K_*=\sqrt{1-a^2}\,P_1$, and
\begin{align}
 R_tK_s
 &=\frac1{\sqrt\ell}\left(\iota_0 A_t^\dagger A_s\iota_0^\dagger
  +a\iota_0 A_t^\dagger U_s\iota_1^\dagger
  +\iota_1 U_t^\dagger A_s\iota_0^\dagger
  +a\iota_1 U_t^\dagger U_s\iota_1^\dagger\right)
  =\frac{\delta_{ts}}{\sqrt\ell}(P_0+aP_1),\nonumber\\
 (\D_U\circ\N_U\circ\V)(X)
 &=\sum_{t,s}R_tK_sXK_s^\dagger R_t^\dagger+R_*K_*XK_*^\dagger R_*^\dagger
   =(P_0+aP_1)X(P_0+aP_1)+(1-a^2)P_1XP_1 \nonumber\\
 &=\begin{pmatrix} X_{00}&aX_{01}\\aX_{10}&X_{11}\end{pmatrix}
   =\frac{1+a}{2}X+\frac{1-a}{2}Z_1 X Z_1.
 \label{eq:logicaldephasing}
\end{align}
Only the first logical qubit undergoes dephasing. Since $\Tr Z_1=0$,
the two terms yield orthogonal Bell states and Eq.~\eqref{eq:bell}
gives $\Fe(\D_U\circ\N_U\circ\V)=(1+a)/2$.
\end{samepage}

To establish optimality, consider the contribution of the diagonal
blocks in Eq.~\eqref{eq:coherentblocks} to the Bell probability for
an arbitrary decoder $\D$. In the joint state of the reference and the
receiver, the two branches with record $s$ correspond to the normalized
vectors $\ket{\chi_{0s}}=\ketket{A_s\iota_0^\dagger}/\sqrt m$ and
$\ket{\chi_{1s}}=\ketket{U_s\iota_1^\dagger}/\sqrt m$.
Writing $\ket{\chi_*}=\ketket{C\iota_1^\dagger}/\sqrt m$ for the
remaining branch, Eq.~\eqref{eq:state} gives
\begin{align}
 \rho_U
 &=\frac1d\left(\sum_s\ketket{K_s}\!\brabra{K_s}
                         +\ketket{K_*}\!\brabra{K_*}\right)
 =\frac1{2\ell}\sum_s
 \big(\ket{\chi_{0s}}+a\ket{\chi_{1s}}\big)
 \big(\bra{\chi_{0s}}+a\bra{\chi_{1s}}\big)
 +\frac{1-a^2}{2}\ket{\chi_*}\!\bra{\chi_*}.
 \label{eq:pairedstate}
\end{align}
For each of these vectors $\ket\chi$, the support projection $P$ of
its marginal on $B$ has rank $m$. The fixed marginal of the decoding
effect in Eq.~\eqref{eq:effect} therefore implies
\begin{align}
 \bra\chi E_{\D}\ket\chi
 &=\Tr\!\left[E_{\D}\ket\chi\!\bra\chi\right]
 \leq\Tr\!\left[E_{\D}(I_{L'}\otimes P)\right]
 =\Tr\!\left[P\Tr_{L'} E_{\D}\right]
 =\frac{\Tr P}{d}=\frac12 .
 \label{eq:half}
\end{align}
We can separate the diagonal and off-diagonal contributions by
comparing $U$ and $-U$ with the same decoder $\D$. Write
$t_{\D}(U)=(2/\ell)\sum_s\bra{\chi_{0s}}E_{\D}\ket{\chi_{1s}}$.
By Eqs.~\eqref{eq:pairedstate} and~\eqref{eq:half}, only the diagonal blocks
contribute to the mean fidelity, whereas the difference measures
the coherence between the two branches,
\begin{align}
 \frac{\Fe(\D\circ\N_U\circ\V)+\Fe(\D\circ\N_{-U}\circ\V)}2
 &=\Tr\!\left[E_{\D}\frac{\rho_U+\rho_{-U}}2\right]
 \leq\frac{1+a^2}{4}+\frac{1-a^2}{4}=\frac12,\nonumber\\
 \Fe(\D\circ\N_U\circ\V)-\Fe(\D\circ\N_{-U}\circ\V)
 &=\Tr\!\left[E_{\D}(\rho_U-\rho_{-U})\right]
 =\frac{2a}{\ell}\re\sum_s\bra{\chi_{0s}}E_{\D}\ket{\chi_{1s}}
 =a\re t_{\D}(U).
 \label{eq:phase}
\end{align}
Indeed, $(\N_{-U}\circ\V)(X)=(\N_U\circ\V)(Z_1 X Z_1)$ by
Eq.~\eqref{eq:coherentblocks}. Since $(I_{L'}\otimes Z_1)\ket{\Phi_L}
=(Z_1^T\otimes I_L)\ket{\Phi_L}$, the two fidelities in
Eq.~\eqref{eq:phase} are the probabilities of the orthogonal Bell
outcomes $\ket{\Phi_L}$ and $(Z_1^T\otimes I_L)\ket{\Phi_L}$ on
$(\id_{L'}\otimes\D)(\rho_U)$.

By positivity, $|\bra{\chi_{0s}}E_{\D}\ket{\chi_{1s}}|^2\leq
\bra{\chi_{0s}}E_{\D}\ket{\chi_{0s}}\bra{\chi_{1s}}E_{\D}\ket{\chi_{1s}}\leq1/4$,
so $|t_{\D}(U)|\leq1$. Subtracting the overlap in Eq.~\eqref{eq:overlap}
from the fidelity attained by $\D_U$ yields
\begin{align}
 &\frac{1+a}{2}-\Fe(\D\circ\N_U\circ\V)
     =\frac{1+a}{2}-\Tr(E_{\D}\rho_U)\nonumber\\
 &\quad=\frac{1+a}{2}-\frac1{2\ell}\sum_s
    \left[\bra{\chi_{0s}}E_{\D}\ket{\chi_{0s}}
     +a^2\bra{\chi_{1s}}E_{\D}\ket{\chi_{1s}}
     +2a\re\bra{\chi_{0s}}E_{\D}\ket{\chi_{1s}}\right]
       -\frac{1-a^2}{2}\bra{\chi_*}E_{\D}\ket{\chi_*}\nonumber\\
 &\quad=\frac1{2\ell}\sum_s\left[
       \left(\frac12-\bra{\chi_{0s}}E_{\D}\ket{\chi_{0s}}\right)
       +a^2\left(\frac12-\bra{\chi_{1s}}E_{\D}\ket{\chi_{1s}}\right)\right]
       +\frac{1-a^2}{2}\left(\frac12-\bra{\chi_*}E_{\D}\ket{\chi_*}\right)
       +\frac a2\big[1-\re t_{\D}(U)\big]\nonumber\\
 &\quad\geq\frac a2\big[1-\re t_{\D}(U)\big]\geq0 .
 \label{eq:coherenceloss}
\end{align}
Thus $\Fopt(\N_U)=(1+a)/2$. Even the optimal decoder fails the Bell test with
probability $(1-a)/2$. For any $\D$ the excess failure probability
is at least half the gap between $a$ and the difference of Bell
probabilities in Eq.~\eqref{eq:phase}.

The decoder induced by a protocol with $q$ queries can itself depend
on $U$. Setting $t(U)=t_{\B_{\N_U}}(U)$ in Eq.~\eqref{eq:coherenceloss}
and averaging over $U$, we see that Eq.~\eqref{eq:loss} requires
$\delta\geq(a/2)(1-\re\E_U t(U))$. The coherence involves $h$ pairs of
columns, one in $A$ and one in $U$. We shall show that
\begin{align}
 \left|\E_U t(U)\right|\leq\frac{a\sqrt q}{h}.
 \label{eq:meanbound}
\end{align}
To separate the original transmission from the queries, use the Kraus
representation preceding Eq.~\eqref{eq:perfect}. For
$\mu=(\lambda,e_1,\ldots,e_q)$ we have
$\ketket{D_\mu(U)}=M_\lambda(\bigotimes_{r=1}^q\ketket{G_{e_r}})$,
where $M_\lambda$ is fixed by the protocol. Inserting
Eq.~\eqref{eq:effect} into $t(U)$ and using $d=2m$ and $h=m\ell$ gives
\begin{align}
 h\,t(U)
 &=\frac{2h}{d\ell}\sum_{\mu,s}
   \langle\chi_{0s}|D_\mu(U)^\dagger\rangle\!\rangle
   \langle\!\langle D_\mu(U)^\dagger|\chi_{1s}\rangle
 =\frac1m\sum_{\mu,s}
    \overline{\Tr\!\left(\iota_0^\dagger D_\mu(U) A_s\right)}
              \Tr\!\left(\iota_1^\dagger D_\mu(U) U_s\right)
 \nonumber\\
 &=\frac1m\sum_{\mu,j,s}
    \overline{\Tr\!\left(\iota_0^\dagger D_\mu(U) A_s\right)}
    \bra{1,j}D_\mu(U)\ket{u_{js}} .
 \label{eq:explicitoverlap}
\end{align}
The explicit column $\ket{u_{js}}$ in the last matrix element comes
from the transmission. All other dependence on $U$ enters through
the $q$ factors in the Kraus operators of the decoder.

Haar invariance allows us to transfer this column to a derivative of
the decoder. Let $\ket v$ be column $h+1$ of the Haar unitary from
which $U$ was drawn. For each $j,s$ we rotate the pair $u=u_{js},v$
by right multiplication, leaving the other columns fixed,
\begin{align}
 \begin{pmatrix}\ket{u(z)}&\ket{v(z)}\end{pmatrix}
 &=\begin{pmatrix}\ket u&\ket v\end{pmatrix}
 \frac1{\sqrt{1+|z|^2}}\begin{pmatrix}1&-\bar z\\z&1\end{pmatrix}
 =\frac1{\sqrt{1+|z|^2}}
 \begin{pmatrix}\ket u+z\ket v&\ket v-\bar z\ket u\end{pmatrix}.
 \label{eq:twocolumns}
\end{align}
Write $U_{js}(z)$ for the first $h$ columns after this rotation and
$\partial_{js}$ for $\partial_z$ at $z=0$ along the variation, with
$\partial_z=(\partial_x-\mathrm i\partial_y)/2$ for $z=x+\mathrm i y$.
At the origin $\partial_z u(z)=v$, $\partial_{\bar z}u(z)=0$ and
$\partial_{\bar z}v(z)=-u$. Each $D_\mu(U)$ is polynomial in the
entries of the first $h$ columns, so
$\partial_{\bar z}D_\mu(U_{js}(z))|_{z=0}=0$.
The Haar average over the full unitary is invariant under
Eq.~\eqref{eq:twocolumns}. Differentiating the smooth integrand on
this compact group, we find
\begin{align}
 0&=\left.\partial_{\bar z}\E\!\left[
 \overline{\Tr\!\left(\iota_0^\dagger D_\mu(U_{js}(z))A_s\right)}
 \bra{1,j}D_\mu(U_{js}(z))\ket{v(z)}\right]\right|_{z=0}\nonumber\\
 &=\E\!\left[
  \overline{\Tr\!\left(\iota_0^\dagger(\partial_{js}D_\mu) A_s\right)}
      \bra{1,j}D_\mu\ket v\right]
  -\E\!\left[\overline{\Tr\!\left(\iota_0^\dagger D_\mu A_s\right)}
      \bra{1,j}D_\mu\ket{u_{js}}\right].
 \label{eq:transfercolumn}
\end{align}
The same unused column $v$ occurs for every $s$. Thus the factor
$\bra{1,j}D_\mu\ket v$ is common to the entire sum over $s$ at fixed
$\mu,j$, where $D_\mu=D_\mu(U)$. Combining Eqs.~\eqref{eq:explicitoverlap}
and~\eqref{eq:transfercolumn} before applying Cauchy--Schwarz gives
\begin{align}
 h\,\E t(U)
 &=\frac1m\E\sum_{\mu,j}\overline{\Tr\!\left[\iota_0^\dagger
             \sum_s(\partial_{js}D_\mu)A_s\right]}\bra{1,j}D_\mu\ket v,\nonumber\\
 h^2|\E t(U)|^2
 &\leq\frac1{m^2}\left(\E\sum_{\mu,j}
    \left|\Tr\!\left[\iota_0^\dagger\sum_s(\partial_{js}D_\mu)A_s\right]\right|^2\right)
    \left(\E\sum_{\mu,j}|\bra{1,j}D_\mu\ket v|^2\right)
 \label{eq:derivativebound}
\end{align}
with $\sum_{\mu,j}|\bra{1,j}D_\mu\ket v|^2
=\bra v\sum_\mu D_\mu^\dagger P_1D_\mu\ket v
\leq\bra v\sum_\mu D_\mu^\dagger D_\mu\ket v=1$.

Only the Kraus operator with record $s$ varies under this rotation,
with $\dot G_{js,e}=\partial_{js}G_e=(a/\sqrt\ell)\delta_{es}
\ket v\bra{1,j}V^\dagger$.
Differentiating the product of Kraus vectors in $\ketket{D_\mu(U)}$
places the variation in each of the $q$ queries in turn,
\begin{align}
 \ketket{\partial_{js}D_\mu}
 &=\sum_{r=1}^q M_\lambda
 \left(\bigotimes_{i<r}\ketket{G_{e_i}}\otimes
       \ketket{\dot G_{js,e_r}}\otimes
       \bigotimes_{i>r}\ketket{G_{e_i}}\right)
 =\sum_{r=1}^q\ketket{D_\mu^{(r,js)}} .
 \label{eq:slotvariation}
\end{align}
In Eq.~\eqref{eq:derivativebound} the trace against $\iota_0^\dagger$
selects the same Bell amplitude from all these terms. We bound it by
the norm of the full vector before comparing different queries.
Using $\Tr(\iota_0^\dagger\iota_0)=m$ in the Hilbert--Schmidt
inequality and expanding the square, we obtain
\begin{align}
 h^2|\E t(U)|^2
 &\leq\frac1{m^2}\E\sum_{\mu,j}
   \left|\Tr\!\left[\iota_0^\dagger
       \sum_{r=1}^q\sum_{s=1}^\ell D_\mu^{(r,js)} A_s\right]\right|^2
 \nonumber\\
 &\leq\frac1{m^2}\E\sum_{\mu,j}\Tr(\iota_0^\dagger\iota_0)
    \Tr\!\left[\left(\sum_{r,s}D_\mu^{(r,js)} A_s\right)^\dagger
              \left(\sum_{r',s'}D_\mu^{(r',js')} A_{s'}\right)\right]\nonumber\\
 &=\frac1m\E\sum_{j=1}^m\sum_{r,r'=1}^q\sum_{s,s'=1}^{\ell}
   \Tr\!\left[A_s^\dagger
    \left(\sum_\mu D_\mu^{(r,js)\dagger}D_\mu^{(r',js')}\right) A_{s'}\right] .
 \label{eq:crosssum}
\end{align}
For distinct queries the two derivatives act on independently variable
channels in Eq.~\eqref{eq:normalization}. Within a single query, the
two amplitudes share the same Kraus index.

To evaluate the terms with $r<r'$, rotate column $u_{js}$ in slot
$r$ and column $u_{js'}$ in slot $r'$ by independent parameters $z,w$.
Each rotation starts from its own copy of the same unitary in
Eq.~\eqref{eq:twocolumns}, even when $s=s'$. Thus
$\Lambda_r=\N_{U_{js}(z)}$, $\Lambda_{r'}=\N_{U_{js'}(w)}$ and
$\Lambda_i=\N_U$ for $i\notin\{r,r'\}$. Write $J=J^{\N_U}$.
Since $\partial_{\bar z}G_e|_0=0$, the two derivatives of the slot
Choi operator are
\begin{align}
 \left.\partial_z J^{\N_{U_{js}(z)}}\right|_0
 &=\sum_e\ketket{\dot G_{js,e}}\!\brabra{G_e}
 =\frac a{\sqrt\ell}\left(\overline{V\ket{1,j}}\otimes\ket v\right)\brabra{G_s}
 \equiv\dot J_{js},\qquad
 \left.\partial_{\bar z} J^{\N_{U_{js}(z)}}\right|_0
 =\sum_e\ketket{G_e}\!\brabra{\dot G_{js,e}}=\dot J_{js}^\dagger .
 \label{eq:slotcross}
\end{align}
Using $\Tr_L(\ketket{D'}\!\brabra D)=(D^\dagger D')^T$ and
summing the records in the two slots independently, we can now
identify their contribution to Eq.~\eqref{eq:crosssum} with a mixed
derivative of the normalization in Eq.~\eqref{eq:normalization},
\begin{align}
 &\left(\sum_\mu D_\mu^{(r,js)\dagger}D_\mu^{(r',js')}\right)^T
 =\Tr_L\sum_{\lambda,e_1,\ldots,e_q}
             \ketket{D_\mu^{(r',js')}}\!\brabra{D_\mu^{(r,js)}}\nonumber\\
 &\quad=\Tr_L\sum_\lambda M_\lambda\!
 \left[J^{\otimes(r-1)}\otimes
 \left(\sum_e\ketket{G_e}\!\brabra{\dot G_{js,e}}\right)
 \otimes J^{\otimes(r'-r-1)}\otimes
 \left(\sum_f\ketket{\dot G_{js',f}}\!\brabra{G_f}\right)
 \otimes J^{\otimes(q-r')}\right]M_\lambda^\dagger\nonumber\\
 &\quad=\Tr_L\sum_\lambda M_\lambda
 \left[J^{\otimes(r-1)}\otimes\dot J_{js}^\dagger\otimes
 J^{\otimes(r'-r-1)}\otimes\dot J_{js'}\otimes J^{\otimes(q-r')}\right]
 M_\lambda^\dagger\nonumber\\
 &\quad=\left.\partial_{\bar z}\partial_w\Tr_L\sum_\lambda M_\lambda
 \left[J^{\otimes(r-1)}\otimes J^{\N_{U_{js}(z)}}\otimes
 J^{\otimes(r'-r-1)}\otimes J^{\N_{U_{js'}(w)}}\otimes J^{\otimes(q-r')}\right]
 M_\lambda^\dagger\right|_{z=w=0}\nonumber\\
 &\quad=\left.\partial_{\bar z}\partial_w
 \Tr_L J^{\mathfrak S(\Lambda_1,\ldots,\Lambda_q)}_{BL}
 \right|_{z=w=0}
 =\left.\partial_{\bar z}\partial_w I_B\right|_{z=w=0}=0 .
 \label{eq:distinctslots}
\end{align}
Here Eq.~\eqref{eq:process} applies to physical channels for every
$z,w$. Taking the adjoint treats $r>r'$. Thus the cancellation after
the Kraus sum and the output trace holds without a prescribed causal
order among the queries.

For $r=r'$ the contraction over the common environment record gives
\begin{align}
 \sum_e\ketket{\dot G_{js',e}}\!\brabra{\dot G_{js,e}}
 &=\frac{a^2}{\ell}\sum_e\delta_{es'}\delta_{es}
   \left(V\ket{1,j}\!\bra{1,j}V^\dagger\right)^T\otimes\ket v\!\bra v
 =\delta_{ss'}\frac{a^2}{\ell}
   \left(V\ket{1,j}\!\bra{1,j}V^\dagger\right)^T\otimes\ket v\!\bra v .
 \label{eq:singleslot}
\end{align}
For $s=s'$ the sum over $j$ describes, up to $a^2/\ell$, the operation
that prepares $\ket v$ upon the outcome $VP_1V^\dagger$. Preparing
$\ket v$ also on the complementary outcome completes this operation
to a channel. By positivity in Eq.~\eqref{eq:process} and normalization
in Eq.~\eqref{eq:normalization},
\begin{align}
 \left(\sum_{\mu,j}D_\mu^{(r,js)\dagger}D_\mu^{(r,js)}\right)^T
 &=\frac{a^2}{\ell}\Tr_L\sum_\lambda M_\lambda
 \left[J^{\otimes(r-1)}\otimes
 \big((VP_1V^\dagger)^T\otimes\ket v\!\bra v\big)
 \otimes J^{\otimes(q-r)}\right]M_\lambda^\dagger\nonumber\\
 &\preceq\frac{a^2}{\ell}\Tr_L\sum_\lambda M_\lambda
 \left[J^{\otimes(r-1)}\otimes
 \big(I_B\otimes\ket v\!\bra v\big)
 \otimes J^{\otimes(q-r)}\right]M_\lambda^\dagger
 =\frac{a^2}{\ell}I_B .
 \label{eq:slotdiagonal}
\end{align}

Only $r=r'$ and $s=s'$ survive in Eq.~\eqref{eq:crosssum} by
Eqs.~\eqref{eq:distinctslots} and~\eqref{eq:singleslot}.
Transposing the operator inequality in Eq.~\eqref{eq:slotdiagonal}
and using $A_s^\dagger A_s=I_m$, we find
\begin{align}
 h^2|\E t(U)|^2
 &\leq\frac1m\E\sum_{r=1}^q\sum_{s=1}^\ell
   \Tr\!\left[A_s^\dagger
   \left(\sum_{\mu,j}D_\mu^{(r,js)\dagger}D_\mu^{(r,js)}\right)A_s\right]
 \leq\frac1m\sum_{r=1}^q\sum_{s=1}^\ell
        \frac{a^2}{\ell}\Tr(A_s^\dagger A_s)=qa^2 .
 \label{eq:totalvariation}
\end{align}
This proves Eq.~\eqref{eq:meanbound}, including the empty sum for $q=0$.
Returning to the loss in Eq.~\eqref{eq:loss} and averaging
Eq.~\eqref{eq:coherenceloss} over the unknown isometry, we obtain
\begin{align}
 \delta
 &\geq\sup_\N\left[\Fopt(\N)-\Fe(\B_\N\circ\N\circ\V)\right]
 \geq \E_U\left[\tfrac{1+a}{2}-\Fe(\B_{\N_U}\circ\N_U\circ\V)\right]
 \geq\tfrac a2(1-\re\E_Ut(U))\geq\tfrac a2\left(1-\tfrac{a\sqrt q}{h}\right).
 \label{eq:worstloss}
\end{align}
For $a=4\delta\leq1$ the allowed loss is half the gain $a/2$ over
complete dephasing of the first logical qubit. Equation~\eqref{eq:worstloss}
then requires $a\sqrt q/h\geq1/2$, or
\begin{align}
 q\geq\frac{h^2}{64\delta^2}
  =\frac{(d_B-d)^2}{256\delta^2}
  \geq\frac{4^n}{1024\delta^2}.
 \label{eq:necessity}
\end{align}
The obstruction arises from the relative phase of a single logical
qubit, even though the Bell test probes all $k$ qubits.

\subsection{A matching upper bound from parallel queries}
\label{sec:parallel}

For the family in Eq.~\eqref{eq:coherentblocks} the gain in fidelity
over $1/2$ comes from specific off-diagonal blocks of the joint
state $\rho_{L'B}$. For arbitrary noise, Eq.~\eqref{eq:optimum} shows
that all dependence of the optimization on $\N$ lies in
$\rho=\rho_{L'B}=J^{\N\circ\V}/d$. The set of admissible decoding
effects is the same for every channel. This suggests estimating $\rho$
from parallel queries and optimizing the recovery on the estimate.

As in Sec.~S1, $q$ parallel queries give $\rho^{\otimes q}$ independently
of the original transmission. Suppose a collective measurement on these
copies yields one of finitely many estimates $\widehat\rho_x$, with
probabilities $p_x$. For each $x$ choose a decoder $\D_x$ whose effect
$E_x$ maximizes $\Tr(E\widehat\rho_x)$ subject to $E\succeq0$ and
$\Tr_{L'}E=I_B/d$. Since this marginal constraint is on the effect,
the optimization accepts any state estimate on $L'B$.

The resulting channel on the received data is $\B_\N=\sum_xp_x\D_x$.
If $E_*$ is optimal for the true state $\rho$, the choice of $E_x$
ensures $\Tr[(E_*-E_x)\widehat\rho_x]\leq0$. Using
Eqs.~\eqref{eq:effect}--\eqref{eq:optimum} to compare their fidelities
on $\rho$, we obtain
\begin{align}
 &\Fopt(\N)-\Fe(\B_{\N}\circ\N\circ\V)
 =\Tr(E_*\rho)-\sum_xp_x\Tr\!\left[\Phi_L(\id_{L'}\otimes\D_x)(\rho)\right]
 =\sum_xp_x\Tr\!\left[(E_*-E_x)\rho\right]\nonumber\\
 &\quad=\sum_xp_x\Tr\!\left[(E_*-E_x)(\rho-\widehat\rho_x)\right]
   +\sum_xp_x\left[
     \Tr(E_*\widehat\rho_x)
     -\max_{E\succeq0,\,\Tr_{L'}E=I_B/d}\Tr(E\widehat\rho_x)\right]\nonumber\\
 &\quad\leq\sum_xp_x\norm{E_*-E_x}_2\,\norm{\rho-\widehat\rho_x}_2
 \leq\left(\sum_xp_x\Tr\!\left[E_*^2+E_x^2-2E_*E_x\right]\right)^{1/2}
     \left(\E_x\norm{\widehat\rho_x-\rho}_2^2\right)^{1/2}\nonumber\\
 &\quad\leq
 \left(\sum_xp_x\left[\Tr_B\Tr_{L'}E_*+\Tr_B\Tr_{L'}E_x\right]\right)^{1/2}
     \left(\E_x\norm{\widehat\rho_x-\rho}_2^2\right)^{1/2}
 =\sqrt{\frac{2d_B}{d}\,\E_x\norm{\widehat\rho_x-\rho}_2^2}.
 \label{eq:effectrisk}
\end{align}
Here $\norm{\,\cdot\,}_2$ is the Hilbert--Schmidt norm. In the last
line we used $\Tr E^2\leq\Tr E=d_B/d$ for every feasible effect and
$\Tr(E_*E_x)=\Tr(E_x^{1/2}E_*E_x^{1/2})\geq0$.
The joint state has dimension $D=d\,d_B$. Since $(d_B/d)D=d_B^2$,
a mean squared error of order $D/q$ suffices to match the lower bound
in Eq.~\eqref{eq:necessity}. We shall obtain
\begin{align}
 \E_x\norm{\widehat\rho_x-\rho}_2^2\leq\frac{2D-2}{q}
 \qquad(q\geq1).
 \label{eq:riskgoal}
\end{align}

We first prove Eq.~\eqref{eq:riskgoal} for a continuous measurement
and then discretize it while preserving its mean squared error.
Permutation symmetry of $\rho^{\otimes q}$ allows us to measure
the Young diagram $\lambda$ before estimating the eigenbasis of $\rho$
in the corresponding representation of $\mathrm U(D)$.
In the Schur--Weyl decomposition
$(\mathbb C^D)^{\otimes q}=\bigoplus_{\lambda\vdash q,\,\ell(\lambda)\leq D}
\mathcal Q_\lambda\otimes\mathcal P_\lambda$, we write
the lengths of the $\ell(\lambda)$ rows as
$\lambda_1\geq\cdots\geq\lambda_D\geq0$, appending zeros as needed. Let $\Pi_\lambda$ project onto this summand,
$d_\lambda=\dim\mathcal Q_\lambda$, and
$P_\lambda=\ket\lambda\!\bra\lambda\otimes I_{\mathcal P_\lambda}$,
where $\ket\lambda$ is a unit highest weight vector in $\mathcal Q_\lambda$.

Conditioned on $\lambda$, the receiver performs the covariant
measurement of Keyl~\cite{Keyl,OW} generated by $\ket\lambda$.
For a unitary $W$ with columns $w_i$, put
$P_{\lambda,W}=W^{\otimes q}P_\lambda(W^\dagger)^{\otimes q}$.
With $dW$ the normalized Haar measure, the measurement element is
$d_\lambda P_{\lambda,W}\,dW$, since Schur's lemma gives
$d_\lambda\int P_{\lambda,W}\,dW=\Pi_\lambda$.
The joint probability of $x=(\lambda,W)$ and the corresponding
estimate are
\begin{align}
 p_\rho(\lambda,dW)
 &=d_\lambda\Tr\!\left[\rho^{\otimes q}W^{\otimes q}
 \big(\ket\lambda\!\bra\lambda\otimes I_{\mathcal P_\lambda}\big)
 (W^\dagger)^{\otimes q}\right]dW,\qquad
 \widehat\rho_x=\frac1q\sum_{i=1}^{D}\lambda_i\ket{w_i}\!\bra{w_i}.
 \label{eq:keyl}
\end{align}
We retain the full outcome $W$ even when some row lengths coincide.
Taking the expectation with respect to $p_\rho$ gives
\begin{align}
 q\,\E_x\norm{\widehat\rho_x-\rho}_2^2
 &=q\,\E_x\Tr\!\left[(\widehat\rho_x-\rho)^2\right]
 =\frac1q\E_x\sum_i\lambda_i^2
 -2q\,\E_x\Tr(\rho\widehat\rho_x)+q\Tr\rho^2 .
 \label{eq:twomoments}
\end{align}
The row lengths alone determine the purity of the estimate. Its
overlap with $\rho$ also depends on the measured basis.

\begin{samepage}
To evaluate the overlap, consider a fixed observable $H$ on one copy
and the collective generator $G(H)=\sum_{r=1}^q H^{(r)}$.
We express $G(H)$ as an integral over the measurement in
Eq.~\eqref{eq:keyl}. Write $H^W=W^\dagger HW$ and
$G_{ij}=G(\ket i\!\bra j)$, extending $G$ by linearity. The highest
weight conditions $G_{ii}P_\lambda=\lambda_iP_\lambda$ and
$G_{ij}P_\lambda=0$ for $i<j$ give
\begin{align}
 G(H)P_{\lambda,W}
 &=W^{\otimes q}\left(\sum_{i,j}H^W_{ij}G_{ij}\right)P_\lambda(W^\dagger)^{\otimes q}\nonumber\\
 &=W^{\otimes q}\left[\sum_i\lambda_i H^W_{ii}P_\lambda+
     \sum_{i<j}\big(H^W_{ij}G_{ij}P_\lambda+H^W_{ji}G_{ji}P_\lambda\big)\right]
       (W^\dagger)^{\otimes q}\nonumber\\
 &=q\Tr(H\widehat\rho_x)P_{\lambda,W}
   +\sum_{i<j}H^W_{ji}W^{\otimes q}G_{ji}P_\lambda(W^\dagger)^{\otimes q}.
 \label{eq:generators}
\end{align}
\end{samepage}
The first term contains the desired overlap for $H=\rho$. The
lowering operators in the second term generate variations of the
projection along its unitary orbit.

For $i<j$ rotate $w_i,w_j$ in that order as in
Eq.~\eqref{eq:twocolumns} and denote the resulting unitary by $W(z)$.
At the origin $\partial_z w_i(z)=w_j$ and
$\partial_z\bra{w_j(z)}=-\bra{w_i}$. Using
$P_\lambda G_{ji}=(G_{ij}P_\lambda)^\dagger=0$, we find
\begin{align}
 \left.\partial_z H^{W(z)}_{ji}\right|_0
 &=\left.\partial_z\frac{(\bra{w_j}-z\bra{w_i})H
                          (\ket{w_i}+z\ket{w_j})}{1+|z|^2}\right|_0
 =H^W_{jj}-H^W_{ii},\nonumber\\
 \left.\partial_z P_{\lambda,W(z)}\right|_0
 &=W^{\otimes q}(G_{ji}P_\lambda-P_\lambda G_{ji})(W^\dagger)^{\otimes q}
 =W^{\otimes q}G_{ji}P_\lambda(W^\dagger)^{\otimes q}.
 \label{eq:flagrotation}
\end{align}
Right invariance of Haar measure makes the integral of
$H^{W(z)}_{ji}P_{\lambda,W(z)}$ independent of $z$. Hence
\begin{align}
 0&=\left.\partial_z\int H^{W(z)}_{ji}P_{\lambda,W(z)}\,dW\right|_0
  =\int\left[(H^W_{jj}-H^W_{ii})P_{\lambda,W}
       +H^W_{ji}W^{\otimes q}G_{ji}P_\lambda(W^\dagger)^{\otimes q}\right]dW .
 \label{eq:momentibp}
\end{align}
Each lowering operator thus contributes a difference of diagonal
matrix elements. In the sum over pairs, $H^W_{ii}$ occurs $D-i$
times with a plus sign and $i-1$ times with a minus sign. Integrating
Eq.~\eqref{eq:generators} over the orbit gives
\begin{align}
 G(H)\Pi_\lambda
 &=d_\lambda\int\left[\sum_i\lambda_i H^W_{ii}P_{\lambda,W}
 +\sum_{i<j}H^W_{ji}W^{\otimes q}G_{ji}P_\lambda(W^\dagger)^{\otimes q}
 \right]dW \nonumber\\
 &=d_\lambda\int\left[\sum_i\lambda_i H^W_{ii}
        +\sum_{i<j}(H^W_{ii}-H^W_{jj})\right]P_{\lambda,W}\,dW \nonumber\\
 &=d_\lambda\int\sum_{i=1}^D\big[\lambda_i+(D-i)-(i-1)\big]
 H^W_{ii}P_{\lambda,W}\,dW
 =d_\lambda\int\sum_{i=1}^D(\lambda_i+D+1-2i)
        \bra{w_i}H\ket{w_i}P_{\lambda,W}\,dW .
 \label{eq:shiftedmoment}
\end{align}
Write $c_i=D+1-2i$ and $C_W=\sum_i c_i\ket{w_i}\!\bra{w_i}$.
Taking the trace against $\rho^{\otimes q}$ converts the Haar integral
in Eq.~\eqref{eq:shiftedmoment} into an average with the probabilities
in Eq.~\eqref{eq:keyl}. Summing over the diagrams gives
\begin{align}
 \E_x\Tr\!\left[H(q\widehat\rho_x+C_W)\right]
 &=\sum_\lambda d_\lambda\int\sum_i(\lambda_i+c_i)\bra{w_i}H\ket{w_i}
     \Tr\!\left[\rho^{\otimes q}P_{\lambda,W}\right]dW\nonumber\\
 &=\sum_\lambda\Tr\!\left[\rho^{\otimes q}G(H)\Pi_\lambda\right]
 =\sum_{r=1}^q\Tr\!\left[\rho^{\otimes q}H^{(r)}\right]=q\Tr(\rho H).
 \label{eq:firstmoment}
\end{align}
This gives the bias $\E_x\widehat\rho_x-\rho=-\E_x C_W/q$ of the
estimate used to choose the decoder. In particular, setting $H=\rho$
expresses the mean overlap in Eq.~\eqref{eq:twomoments} in terms of
the shift $C_W$,
\begin{align}
 \E_x\Tr\!\left[\rho(q\widehat\rho_x+C_W)\right]=q\Tr\rho^2 .
 \label{eq:fixedstate}
\end{align}

\begin{samepage}
The purity in Eq.~\eqref{eq:twomoments} involves the estimate
twice at the same outcome. Since $H$ in Eq.~\eqref{eq:firstmoment}
is fixed, the corresponding average with $H=\widehat\rho_x$ requires
a separate calculation. The combination
$q\Tr[\widehat\rho_x(q\widehat\rho_x+C_W)]=\sum_i\lambda_i(\lambda_i+c_i)$
is independent of $W$. We can evaluate its mean by computing the
quadratic Casimir $\sum_{i,j}G_{ij}G_{ji}$ on the individual tensor
factors and on the Schur--Weyl summands.\par\nopagebreak[4]

On the tensor product, two matrix units contracted on the same copy
give $D I$ after summation. On distinct copies $r,r'$ their contraction
gives the swap $F_{rr'}$. On the highest weight space, the terms with
$i<j$ instead reduce to commutators, since $G_{ij}P_\lambda=0$ and
$[G_{ij},G_{ji}]=G_{ii}-G_{jj}$. Explicitly,
\begin{align}
 \sum_{i,j}G_{ij}G_{ji}
 &=\sum_{r=1}^q\sum_{i,j}(\ket i\!\bra i)^{(r)}
 +\sum_{r\ne r'}\sum_{i,j}(\ket i\!\bra j)^{(r)}(\ket j\!\bra i)^{(r')}
 =qD I+\sum_{r\ne r'}F_{rr'},\nonumber\\
 \sum_{i,j}G_{ij}G_{ji}P_\lambda
 &=\left[\sum_i G_{ii}^2+\sum_{i<j}(G_{ij}G_{ji}+G_{ji}G_{ij})\right]P_\lambda
 =\left[\sum_i G_{ii}^2+\sum_{i<j}
       \big([G_{ij},G_{ji}]+2G_{ji}G_{ij}\big)\right]P_\lambda\nonumber\\
 &=\left[\sum_i\lambda_i^2+\sum_{i<j}(\lambda_i-\lambda_j)\right]P_\lambda
 =\sum_i\lambda_i(\lambda_i+c_i)P_\lambda .
 \label{eq:casimirvalue}
\end{align}
\end{samepage}
The Casimir commutes with $W^{\otimes q}$ and acts trivially on
$\mathcal P_\lambda$. Its eigenvalue on the highest weight space
therefore extends to the entire irreducible representation, giving
\begin{align}
 \sum_\lambda\left[\sum_i\lambda_i(\lambda_i+c_i)\right]\Pi_\lambda
 =\sum_{i,j}G_{ij}G_{ji}=qD I+\sum_{r\ne r'} F_{rr'} .
 \label{eq:casimirspectral}
\end{align}
The diagram $\lambda$ occurs with probability
$\Tr(\rho^{\otimes q}\Pi_\lambda)$. Taking the expectation of
Eq.~\eqref{eq:casimirspectral} and using
$\Tr(\rho^{\otimes q}F_{rr'})=\Tr\rho^2$ for $r\ne r'$ gives the
counterpart of Eq.~\eqref{eq:fixedstate} for the estimate,
\begin{align}
 \E_x\Tr\!\left[\widehat\rho_x(q\widehat\rho_x+C_W)\right]
 &=\frac1q\sum_\lambda\int p_\rho(\lambda,dW)
      \sum_{i,j}\lambda_i(\lambda_j+c_j)|\langle w_i|w_j\rangle|^2
 =\frac1q\sum_\lambda\Tr\!\left[\rho^{\otimes q}\Pi_\lambda\right]
           \sum_i\lambda_i(\lambda_i+c_i)\nonumber\\
 &=\frac1q\Tr\!\left[\rho^{\otimes q}
     \sum_\lambda\left(\sum_i\lambda_i(\lambda_i+c_i)\right)\Pi_\lambda\right]
 =\frac1q\Tr\!\left[\rho^{\otimes q}
       \left(qD I+\sum_{r\ne r'}F_{rr'}\right)\right]\nonumber\\
 &=D+\frac1q\sum_{r\ne r'}\Tr\!\left[\rho^{\otimes q}F_{rr'}\right]
 =D+(q-1)\Tr\rho^2 .
 \label{eq:measuredstate}
\end{align}

Subtracting Eq.~\eqref{eq:fixedstate} from Eq.~\eqref{eq:measuredstate}
gives $\E_x\Tr[(\widehat\rho_x-\rho)(q\widehat\rho_x+C_W)]
=D-\Tr\rho^2$. Substituting this difference and the bias from
Eq.~\eqref{eq:firstmoment} into the mean squared error, we find
\begin{align}
 q\,\E_x\norm{\widehat\rho_x-\rho}_2^2
 &=\E_x\Tr\!\left[(\widehat\rho_x-\rho)(q\widehat\rho_x+C_W)\right]
 -q\Tr\!\left[(\E_x\widehat\rho_x-\rho)\rho\right]
 -\E_x\Tr\!\left[(\widehat\rho_x-\rho)C_W\right]\nonumber\\
 &=D-\Tr\rho^2+\E_x\Tr(\rho C_W)-\E_x\Tr\!\left[(\widehat\rho_x-\rho)C_W\right].
 \label{eq:riskshift}
\end{align}
It remains to determine the sign of $\E_x\Tr[(\widehat\rho_x-\rho)C_W]$.
For a fixed unitary $W_0$,
the largest eigenvalue of $G(C_{W_0})$ in the $\lambda$ summand is
$\sum_i c_i\lambda_i$. By unitary covariance it suffices to take
$W_0=I$. Since $[G(C_I),G_{ij}]=2(j-i)G_{ij}$ for $i<j$, all raising
operators annihilate a maximal eigenvector in this summand, placing it
in the highest weight space.

It follows that $G(C_{W_0})\preceq
\sum_\lambda(\sum_i c_i\lambda_i)\Pi_\lambda$ for every $W_0$.
The upper bound is independent of the basis, so we may average this
operator inequality over the actual marginal distribution of $W$
in Eq.~\eqref{eq:keyl}. Using $q\Tr(\widehat\rho_x C_W)=\sum_i c_i\lambda_i$
and $q\Tr(\rho C_W)=\Tr[\rho^{\otimes q}G(C_W)]$, we obtain
\begin{align}
 q\,\E_x\Tr\!\left[(\widehat\rho_x-\rho)C_W\right]
 &=\sum_\lambda\Tr\!\left[\rho^{\otimes q}\Pi_\lambda\right]\sum_i c_i\lambda_i
    -q\,\E_x\sum_i c_i\bra{w_i}\rho\ket{w_i}\nonumber\\
 &=\Tr\!\left[\rho^{\otimes q}\sum_\lambda
    \Big(\sum_i c_i\lambda_i\Big)\Pi_\lambda\right]
   -\E_W\Tr\!\left[\rho^{\otimes q}\sum_{r=1}^q C_W^{(r)}\right]\nonumber\\
 &=\E_W\Tr\!\left[\rho^{\otimes q}
    \left(\sum_\lambda\Big(\sum_i c_i\lambda_i\Big)\Pi_\lambda-G(C_W)\right)\right]
 \geq0 .
 \label{eq:weightbound}
\end{align}
\begin{samepage}
To isolate the largest coefficient $c_1=D-1$ in the remaining term
of Eq.~\eqref{eq:riskshift}, write
$C_W=(D-3)I+2\ket{w_1}\!\bra{w_1}
-2\sum_{i=3}^D(i-2)\ket{w_i}\!\bra{w_i}$.
Combining Eqs.~\eqref{eq:riskshift} and~\eqref{eq:weightbound} gives
\begin{align}
 q\,\E_x\norm{\widehat\rho_x-\rho}_2^2
 &=2D-3-\Tr\rho^2+2\E_x\bra{w_1}\rho\ket{w_1}
 -2\E_x\sum_{i=3}^D(i-2)\bra{w_i}\rho\ket{w_i}
 -\E_x\Tr\!\left[(\widehat\rho_x-\rho)C_W\right]\nonumber\\
 &=2D-2-\E_x\norm{\rho-\ket{w_1}\!\bra{w_1}}_2^2
 -2\E_x\sum_{i=3}^D(i-2)\bra{w_i}\rho\ket{w_i}
 -\E_x\Tr\!\left[(\widehat\rho_x-\rho)C_W\right]\leq2D-2 .
 \label{eq:meansquare}
\end{align}
\end{samepage}

To implement the recovery with finitely many outcomes, recall from
Eq.~\eqref{eq:twomoments} that the purity $\sum_i\lambda_i^2/q^2$ is
constant at fixed $\lambda$. It suffices to preserve the probability
of each diagram and the mean estimate in that sector. For each
$\lambda$ the operators $d_\lambda P_{\lambda,W}\otimes\widehat\rho_{(\lambda,W)}$
form a compact set in a finite-dimensional real vector space.
By Carath\'eodory's theorem there are finitely many unitaries $W_b$
and weights $\omega_b\geq0$ with $\sum_b\omega_b=1$, depending only
on $\lambda$ and the dimensions, such that
\begin{align}
 d_\lambda\int P_{\lambda,W}\otimes\widehat\rho_{(\lambda,W)}\,dW
 =\sum_b\omega_b d_\lambda P_{\lambda,W_b}\otimes\widehat\rho_{(\lambda,W_b)},
 \qquad \sum_b\omega_b d_\lambda P_{\lambda,W_b}=\Pi_\lambda .
 \label{eq:finite}
\end{align}
The second equality follows by tracing out the estimate in the first.
Contracting the measurement operators with $\rho^{\otimes q}$ shows
that the finite measurement attains the same mean squared error for
every $\rho$.

For each of these outcomes we now use the decoder chosen in
Eq.~\eqref{eq:effectrisk}. The dimension $d$ of the retained half
of each probe cancels the factor $1/d$ in the marginal of the
decoding effect. By Eq.~\eqref{eq:meansquare}, for every noise channel,
\begin{align}
 \Fopt(\N)-\Fe(\B_{\N}\circ\N\circ\V)
 &\leq\sqrt{\frac{2d_B}{d}\,\E_x\norm{\widehat\rho_x-\rho}_2^2}
 \leq\sqrt{\frac{2d_B}{d}\,\frac{2d\,d_B-2}{q}}
 \leq\frac{2d_B}{\sqrt q}.
 \label{eq:sufficiency}
\end{align}
Hence $\lceil 4d_B^2/\delta^2\rceil$ parallel queries suffice.
Together with Eq.~\eqref{eq:necessity} this proves
Theorem~\ref{thm:approx}. Even when the encoding adds just one physical
qubit, $n=k+1$, the number of additional uses of the unknown channel
required to approach the optimal entanglement fidelity at fixed
$0<\delta\leq1/4$ grows as $4^k$.

\allowdisplaybreaks[1]
\section{Worst-case entanglement fidelity}
\label{sec:wc}

The Bell test in Eq.~\eqref{eq:bell} assigns equal weight to all logical
directions. How many queries are needed if a single decoder must protect
every logical input, including inputs entangled with a reference?
For a purification $\ket{\psi_\sigma}_{L'L}$ of a density
operator $\sigma$ on $L$ and a logical channel $\Lambda$ with Kraus operators
$K_\mu$, the entanglement fidelity~\cite{Schumacher} is
\begin{align}
 \Fe(\sigma,\Lambda)
 &=\bra{\psi_\sigma}(\id_{L'}\otimes\Lambda)
    (\ket{\psi_\sigma}\!\bra{\psi_\sigma})\ket{\psi_\sigma}
 =\sum_\mu\left|\bra{\psi_\sigma}I_{L'}\otimes K_\mu\ket{\psi_\sigma}\right|^2
 =\sum_\mu|\Tr(\sigma K_\mu)|^2 .
 \label{eq:wc-fidelity}
\end{align}
We use the squared fidelity convention of Sec.~S1, so that
$\Fe(\Lambda)=\Fe(I_L/d,\Lambda)$. Minimizing over all logical density
operators gives the worst-case entanglement fidelity~\cite{BOwc}
$\Fwc(\Lambda)=\min_\sigma\Fe(\sigma,\Lambda)$.
For known noise its optimum is
$\Fbest(\N)=\max_{\D:B\to L}\Fwc(\D\circ\N\circ\V)$.
For unknown noise we average over the private outcomes of the protocol to
obtain the channel $\B_\N$ before minimizing over the input. Thus the
analogue of Eq.~\eqref{eq:loss} is
\begin{align}
 \sup_{\N:B\to B}\big[\Fbest(\N)-\Fwc(\B_\N\circ\N\circ\V)\big]
 &=\sup_{\N,\sigma}\big[\Fbest(\N)-\Fe(\sigma,\B_\N\circ\N\circ\V)\big]\leq\delta .
 \label{eq:wc-task}
\end{align}
We denote by $Q_{\mathrm{wc}}(k,n,\delta)$ the least number of additional
queries with which an ordinary circuit can satisfy Eq.~\eqref{eq:wc-task}, with the query limit
imposed on every branch.

The two channels of Corollary~\ref{cor:pair} each admit a perfect recovery.
A protocol attaining both worst-case optima would in particular attain unit
fidelity on the Bell input for both channels. The corollary therefore gives
$Q_{\mathrm{wc}}(k,n,0)=\infty$. For approximate recovery, minimizing
over the input leaves the asymptotic query complexity of Sec.~S3 unchanged.

\begin{samepage}
\begin{theorem}\label{thm:wc}
For any known encoding of $k$ logical qubits into $n$ physical qubits,
with $n>k\geq1$ and $0<\delta\leq1/4$,
\begin{align}
 Q_{\mathrm{wc}}(k,n,\delta)=\Theta\!\left(\frac{4^n}{\delta^2}\right).
 \label{eq:wc-law}
\end{align}
The implicit constants are independent of $k,n$ and $\delta$.
The lower bound holds for every deterministic quantum supermap satisfying
Eqs.~\eqref{eq:process} and~\eqref{eq:normalization}. An adaptive circuit attains the upper bound
using the additional queries on encoded probes alone.
\end{theorem}
\end{samepage}

For the noise family of Sec.~S3.A, the maximally mixed input and the
decoder $\D_U$ form a saddle point. Indeed, Eq.~\eqref{eq:coherenceloss}
bounds the Bell fidelity of any $\D$, while the dephasing channel in
Eq.~\eqref{eq:logicaldephasing} gives, for every $\sigma$,
\begin{align}
 \Fe(I_L/d,\D\circ\N_U\circ\V)
 &\leq \Fe(I_L/d,\D_U\circ\N_U\circ\V)
 =\frac{1+a}{2}
 \leq \frac{1+a}{2}+\frac{1-a}{2}|\Tr(\sigma Z_1)|^2
 =\Fe(\sigma,\D_U\circ\N_U\circ\V).
 \label{eq:wc-saddle}
\end{align}
Thus $\Fbest(\N_U)=\Fopt(\N_U)=(1+a)/2$ on the entire family.
The Haar average in Eq.~\eqref{eq:worstloss} thus gives a lower bound on the
loss in Eq.~\eqref{eq:wc-task}. Using Eqs.~\eqref{eq:coherenceloss}
and~\eqref{eq:meanbound}, we obtain
\begin{align}
 \delta
 &\geq\E_U\!\left[\tfrac{1+a}{2}-\Fwc(\B_{\N_U}\circ\N_U\circ\V)\right]
 \geq \E_U\!\left[\tfrac{1+a}{2}-\Fe(I_L/d,\B_{\N_U}\circ\N_U\circ\V)\right]
 \geq\frac a2\left(1-\frac{a\sqrt q}{h}\right).
 \label{eq:wc-converse}
\end{align}
Taking $a=4\delta$ recovers $q\geq(d_B-d)^2/(256\delta^2)$ as in
Eq.~\eqref{eq:necessity}, with the same freedom in the causal order of the queries.

For general noise the least favorable input can concentrate on a small
subspace of $L$. The Bell probe assigns weight $1/d$ to each logical
direction. To resolve the directions that matter for recovery, we shall
vary the reduced state of the probes in response to earlier measurements.

\subsection{Recovery from calibration data}
\label{sec:wc-recovery}

To see how the input enters the decoder optimization, write
$J=J^{\N\circ\V}_{L'B}=d\rho_{L'B}$ and
$X_\D=J^{\D^\dagger}_{L'B}=dE_\D$ as in
Eqs.~\eqref{eq:state} and~\eqref{eq:effect}. In the same basis put
$r=\sigma^T$. For Kraus operators $N_i$ and $D_\mu$ of the noise and
decoder, respectively, Eq.~\eqref{eq:wc-fidelity} becomes
\begin{align}
 \Fe(\sigma,\D\circ\N\circ\V)
 &=\sum_{\mu,i}|\Tr(\sigma D_\mu N_iV)|^2
 =\sum_{\mu,i}\left|\brabra{D_\mu^\dagger}
       (r\otimes I_B)\ketket{N_iV}\right|^2 \nonumber\\
 &=\Tr\!\left[\left(\sum_\mu\ketket{D_\mu^\dagger}\!\brabra{D_\mu^\dagger}\right)
 (r\otimes I_B)\left(\sum_i\ketket{N_iV}\!\brabra{N_iV}\right)(r\otimes I_B)\right]
 \nonumber\\
 &=\Tr[X_\D(r\otimes I_B)J(r\otimes I_B)]
 =\hs{\sqrt{X_\D}(r\otimes I_B)\sqrt J}^{\,2}.
 \label{eq:wc-choi}
\end{align}
Hereafter we suppress tensor factors of the identity on logical operators and write
$f_J(X,r)=\Tr(XrJr)$. The allowed $X$ are precisely the positive
semidefinite operators with $\Tr_{L'}X=I_B$. In particular,
$\Tr X=d_B$. For $r\succeq0$ of trace at most one,
\begin{align}
 \op{\sqrt X\sqrt r}^{\,2}
 &=\op{(\id_{L'}\otimes\D^\dagger)
      [\sqrt r\,(d\Phi_L)\sqrt r]}
 \leq\Tr r,\qquad
 \hs{\sqrt X\sqrt r}^{\,2}=\Tr(Xr)\leq d_B\op r .
 \label{eq:wc-unital}
\end{align}
The first inequality follows from unitality of $\D^\dagger$.
Also $\hs{\sqrt r\sqrt J}^2=\Tr r$ since $\Tr_B J=I_{L'}$.
By decomposing a Hermitian difference into its positive and negative parts
we obtain $\hs{\sqrt X(r-r')\sqrt J}\leq\tn{r-r'}$, so $f_J(X,\cdot)$
is $2$-Lipschitz in trace norm on this set. At $r=I_{L'}/d$ we recover
Eq.~\eqref{eq:overlap}. For general $r$ the operator paired with $\rho_{L'B}$ in
Eq.~\eqref{eq:wc-choi} is $d\,rXr$. Its Hilbert--Schmidt norm satisfies
\begin{align*}
 \hs{d\,rXr}
 \leq d\op r\,\hs{\sqrt r X\sqrt r}
 \leq d\op r\sqrt{\op{\sqrt r X\sqrt r}\Tr(rX)}
 \leq d\sqrt{d_B}\op r^{3/2}.
\end{align*}
This bound is $\sqrt{d_B/d}$ for $r=I_{L'}/d$ but $d\sqrt{d_B}$ for
a pure input, a factor of $d^{3/2}$ larger. Inserting it into the argument of Eq.~\eqref{eq:effectrisk}
with the global error of Eq.~\eqref{eq:meansquare} would lose the
cancellation of $d$ in Sec.~S3.B.

The supremum in Eq.~\eqref{eq:wc-task} suggests considering an ensemble
of pairs $(\N_\theta,\sigma_\theta)$. For the moment the receiver knows
a finite list of such pairs and their prior probabilities. The label
specifies both the channel and a test state, but only the channel can
be queried. We shall bound the average of the difference in
Eq.~\eqref{eq:wc-task} for every prior and then use the minimax theorem
to obtain one protocol for all pairs.

For each channel choose a decoder attaining $\Fbest(\N_\theta)$, which
exists by compactness, and denote the Choi operator of its adjoint by
$X^\star_\theta$. Let $\hist$ be the record of the private random
choices and measurement outcomes. With $\tau_\theta=\sigma_\theta^T$,
the posterior means
\begin{align}
 X=\E[X^\star_\theta\mid\hist],\qquad r=\E[\tau_\theta\mid\hist]
 \label{eq:wc-posterior}
\end{align}
specify a feasible decoder and an input $m=r^T$ for the next probe.
Both are martingales as the record grows. We write $J=J^{\N_\theta\circ\V}$
and use $\E_\hist$ for conditional expectation given the record,
including the average over the posterior distribution of $\theta$.

The receiver performs $M=T d_B^2$ rounds of measurements before the
data arrive, where $T\geq2$ is an integer. In each round we record $X$
after any preliminary measurements and just before the experiment of
that round. The receiver decodes the data with the uniform mixture of
the recorded decoders. Write $\av$ for expectation at a uniformly chosen
round, including the label and the measurement record.
Since $\Fbest(\N_\theta)\leq f_J(X^\star_\theta,r)$ at the mean input,
linearity in the decoder gives
\begin{align}
 \E_\theta\!\left[\Fbest(\N_\theta)-
 \Fe(\sigma_\theta,\B_{\N_\theta}\circ\N_\theta\circ\V)\right]
 &=\av\big[\Fbest(\N_\theta)-f_J(X,\tau_\theta)\big]\nonumber\\
 &\leq\av\Tr[(X^\star_\theta-X)rJr]
       +\av\big[f_J(X,r)-f_J(X,\tau_\theta)\big].
 \label{eq:wc-two}
\end{align}
The first term compares two decoders on a common input. The second
compares two inputs for the same decoder. We shall control both by the
changes in the posterior means induced by the measurements. Our target
is an average of order $T^{-1/2}$ with $O(Td_B^2)$ queries. All implicit
constants below are numerical.

Consider an experiment which extends the record from $\hist$ to $\hist'$.
Suppose its outcome gives an $\hist'$-measurable estimate $\widehat G$
with $\E[\widehat G\mid\theta,\hist]=G_\theta$. For the updated
$Y=\E[X^\star_\theta\mid\hist']$ and any prediction $H$ determined by
$\hist$, successive conditioning gives~\cite{ZLwc}
\begin{align}
 \E_\hist\Tr[(X^\star_\theta-X)G_\theta]
 &=\E_\hist\Tr[(X^\star_\theta-X)\widehat G]
 =\E_\hist\Tr[(\E[X^\star_\theta\mid\hist']-X)\widehat G]
 =\E_\hist\Tr[(Y-X)(\widehat G-H)] .
 \label{eq:wc-conditioning}
\end{align}
The last equality follows from $\E_\hist Y=X$. In particular $H$ may be
an earlier estimate of the same quantity. The identity also holds for
the input mean in Eq.~\eqref{eq:wc-posterior}.

We will need to control the change of the square root of the decoder
operator over many rounds. For this purpose we use the Bregman divergence of
$R(X)=-\Tr\log(I+X)$ with the natural logarithm. With $L_X=(I+X)^{1/2}$, we have
\begin{align}
 \divg(Y|X)
 &=R(Y)-R(X)+\Tr[(I+X)^{-1}(Y-X)]\nonumber\\
 &=\hs{(L_Y-L_X)L_X^{-1}}^2
 +2\big[\Tr(L_Y L_X^{-1}-I)-\log\det(L_Y L_X^{-1})\big]
 \geq\hs{(L_Y-L_X)L_X^{-1}}^2 .
 \label{eq:wc-potential}
\end{align}
Indeed $L_Y L_X^{-1}$ is similar to a positive definite matrix.
Since $-d_B\leq R(X)\leq0$ and $\Tr[(I+X)^{-1}Y]\leq d_B$,
$\divg(Y|X)\leq2d_B$. On averaging at the earlier record, the tangent
term in the first line vanishes. The expected divergence between two
observations therefore equals the sum of the expected divergences
of all intervening updates.

In a given round let $p_e$ be the probability of performing experiment
$e$, determined by the incoming record. Let $Y_e$ be the posterior mean
of $X^\star_\theta$ after that experiment. Each summand below uses
the outcome distribution of the indicated experiment. Only one
experiment is selected in each round. Summing the increments of $R$
and dropping the nonnegative expected increments from preliminary
measurements gives
\begin{align}
 \av\sum_e p_e\divg(Y_e|X)
 =\frac1M\sum_{t=1}^M\E\big[R(X'_t)-R(X_t)\big]
 \leq\frac{d_B}{M}=\frac1{T d_B},
 \label{eq:wc-total}
\end{align}
where $X_t$ and $X'_t$ are the means just before and after the selected
experiment. This single bound will control all spectral bands of the input at once.

We first control the input contribution in Eq.~\eqref{eq:wc-two}.
Write $m=\sum_i p_i\ket i\!\bra i$ on its support $\Pi$.
Every $\sigma_\theta$ of positive posterior probability is supported
there. For Kraus operators $K_a$ of the current decoded logical channel,
put $c_a=\Tr(mK_a)$ and $H_0=\sum_a\overline{c_a}K_a$.
Expanding Eq.~\eqref{eq:wc-fidelity} about $m$ gives
\begin{align}
 f_J(X,r)-f_J(X,\tau_\theta)
 &=-\Tr[(\sigma_\theta-m)(H_0+H_0^\dagger)]
   -\sum_a|\Tr[(\sigma_\theta-m)K_a]|^2 .
 \label{eq:wc-gradient}
\end{align}
The quadratic term is nonpositive. It therefore suffices to estimate
the restriction of $H_0+H_0^\dagger$ to the support of $m$. This
operator appears in the interference between a purification of $m$
and an eigenstate of $m$.

Choose $i$ with probability $\pi_i=p_i^{1/4}/\sum_j p_j^{1/4}$,
prepare $(\ket0\ket{\psi_m}+\ket1\ket b\ket i)/\sqrt2$ with a fixed
unit vector $\ket b$ on the reference, and apply the encoding, noise and
current decoder to the same logical wire in both branches. Project onto
the direct sum of $\mathbb C\ket0\ket{\psi_m}$ and
$\ket1\ket b\otimes\ran\Pi$. In this space use the effects
$4^{-\rank\Pi}\bigl(\begin{smallmatrix}1\\y\end{smallmatrix}\bigr)
 (1\;\;y^\dagger)$,
where the coordinates of the column $y$ run independently over the
fourth roots of unity.
Their sum is the identity on this space. Set $y=0$ on its complement.
Let $\rho_i$ be the compression of the output to the indicated subspace
and $\E_0$ the uniform average over phases. The Born rule gives
\begin{align}
 \rho_i&=\frac12\sum_a
 \begin{pmatrix} |c_a|^2 & c_a\bra i K_a^\dagger\Pi\\
   \overline{c_a}\Pi K_a\ket i & \Pi K_a\ket i\!\bra i K_a^\dagger\Pi
 \end{pmatrix},\nonumber\\[-1pt]
 2\E[y\mid\theta,\hist,i]
 &=2\E_0\!\left[y(1\;\;y^\dagger)\rho_i\begin{pmatrix}1\\y\end{pmatrix}\right]\nonumber\\
 &=\sum_a\E_0\!\left[y\left(
 |c_a|^2+\overline{c_a}y^\dagger\Pi K_a\ket i
 +c_a\bra iK_a^\dagger\Pi y+|y^\dagger\Pi K_a\ket i|^2\right)\right]
 =\Pi H_0\ket i .
 \label{eq:wc-interference}
\end{align}
Here $\E_0 yy^\dagger=\Pi$, $\E_0 yy^T=0$ and the third moments vanish.
Consequently $G=2(y\bra i+\ket i y^\dagger)/\pi_i$ estimates
$\Pi(H_0+H_0^\dagger)\Pi$ without bias.
For $m'=\E[\sigma_\theta\mid\hist,i,y]$, the input version of
Eq.~\eqref{eq:wc-conditioning} yields
$g:=\E_\hist\Tr[(\sigma_\theta-m)(H_0+H_0^\dagger)]
=\E_\hist\Tr[(m'-m)G]$.

The change in $\Tr\sqrt m$ controls the precision of this estimate.
Put $Z=\sqrt{m'}-\sqrt m$, taking inverses on $\ran\Pi$, and let
$\eta=\Tr\sqrt m-\E_\hist\Tr\sqrt{m'}$. Using $\E_\hist m'=m$ and
$m'-m=Z\sqrt m+\sqrt m Z+Z^2$ gives
\begin{align}
 \tfrac12\E_\hist\hs{m^{-1/4}Z}^2
 &=\tfrac12\E_\hist\Tr[m^{-1/2}(m'-m)]+\Tr\sqrt m-\E_\hist\Tr\sqrt{m'}
 =\eta,\nonumber\\
 |g|&\leq 2\sqrt{2\eta}\left(\E_\hist\Tr[\sqrt m\,GmG]\right)^{1/2}
       +2\eta\sup_{i,y}\op{m^{1/4}Gm^{1/4}},\nonumber\\
 \E_\hist\Tr[\sqrt m\,GmG]
 &\leq 8\sum_i\frac{p_i\Tr\sqrt m+\sqrt{p_i}}{\pi_i}
 =8\Big(\sum_j p_j^{1/4}\Big)
 \Big(\Tr\sqrt m\sum_i p_i^{3/4}+\sum_i p_i^{1/4}\Big)\leq16d^{3/2}.
 \label{eq:wc-root}
\end{align}
For the linear terms we used
$\Tr(Z\sqrt m\,G)=\Tr[(m^{-1/4}Z)(\sqrt m\,Gm^{1/4})]$.
The bound $|y_i|\leq1$ gives the last line and
$\op{m^{1/4}Gm^{1/4}}\leq4(\sum_i p_i^{1/4})\hs{m^{1/4}y}\leq4d$.
The choice $\pi_i\propto p_i^{1/4}$ minimizes
$\sum_i\sqrt{p_i}/\pi_i$ and makes $p_i^{1/4}/\pi_i$ independent of $i$.

We reserve probability at least $1/2$ for this experiment in every
round. By concavity of $\Tr\sqrt m$, the other observations can only
decrease its conditional expectation. Summing the expected decrements
therefore gives $M\av\eta/2\leq\sqrt d$. Averaging
Eqs.~\eqref{eq:wc-gradient} and~\eqref{eq:wc-root}, we obtain
\begin{align}
 \av[f_J(X,r)-f_J(X,\tau_\theta)]
 &\leq\av|g|\lesssim d^{3/4}\sqrt{\av\eta}+d\av\eta
 \lesssim\frac d{\sqrt M}+\frac{d^{3/2}}M
 \lesssim\frac{d}{d_B\sqrt T}.
 \label{eq:wc-input}
\end{align}
The decoder contribution in Eq.~\eqref{eq:wc-two} depends on the full
operator $rJr$. Even a decomposition $r=r_1+r_2$ into two positive
operators produces cross terms $r_1Jr_2$ and $r_2Jr_1$ which cannot
in general be recovered from the two diagonal terms alone.

\subsection{Collective measurements on encoded probes}
\label{sec:wc-probes}

Suppose two filters $F_i:L'\to R_i$ satisfy $\Tr F_i^\dagger F_i\leq1$.
To observe the coherence between the two filtered inputs, apply the
column $(\ket0\otimes F_1+\ket1\otimes F_2)/\sqrt2$ on the reference
half of $\sum_j\ket j\ket j$ and send the other half through $\N\circ\V$.
The squared norm of the prepared vector is
$(\Tr F_1^\dagger F_1+\Tr F_2^\dagger F_2)/2\leq1$.
We prepare its normalized version with this probability, and otherwise
use the query on a fixed encoded state, discard its output and record an
orthogonal flag. On the
two indicated subspaces of the output the state is
\begin{align}
 \frac12\begin{pmatrix}
 (F_1\otimes I_B)J(F_1^\dagger\otimes I_B)&
 (F_1\otimes I_B)J(F_2^\dagger\otimes I_B)\\
 (F_2\otimes I_B)J(F_1^\dagger\otimes I_B)&
 (F_2\otimes I_B)J(F_2^\dagger\otimes I_B)
 \end{pmatrix}
 =\frac12\begin{pmatrix}
 C_1 C_1^\dagger&C_1 C_2^\dagger\\
 C_2 C_1^\dagger&C_2 C_2^\dagger
 \end{pmatrix},\qquad C_i=(F_i\otimes I_B)\sqrt J .
 \label{eq:wc-probe}
\end{align}
We prepare the copies independently, using one forward query per copy. A single filter $F$ gives
$C_F C_F^\dagger$ with the same flag convention, where $C_F=F\sqrt J$
and we again suppress $I_B$. In particular, taking $F=\sqrt{r_i}$
with range $\supp r_i$ gives $F^\dagger C_F=r_i\sqrt J$.
The cross term $r_1Jr_2$ can thus be read off from the off-diagonal
block of Eq.~\eqref{eq:wc-probe} by multiplying on the left by
$F_1^\dagger$ and on the right by $F_2$ and restoring the factor of two.

In Sec.~S3.B the total mean squared error sufficed. Here the two sides
of the measured block act on different subspaces and will carry different
weights. We use the Schur--Weyl decomposition preceding Eq.~\eqref{eq:keyl},
with a Gaussian integral on each summand. The number of rows plays the
role of the auxiliary dimension in the purification construction
of Ref.~\cite{PSTWwc}. Keeping the radial variable as in
Ref.~\cite{SpectrumWC} allows us to obtain the weighted second moment
and the statistics along a fixed direction from the same integral.

\begin{samepage}
\begin{lemma}\label{lem:wc-gaussian}
Let $\omega$ be a state on $\mathbb C^m$. Weak Schur sampling on $b$ copies yields a
Young diagram $\lambda\vdash b$ with projector $\Pi_\lambda$.
Let $\ell=\ell(\lambda)\leq m$ be its number of nonzero rows. With $Z\in\mathbb C^{m\times\ell}$ and
$\dd\gamma(Z)=\pi^{-m\ell}e^{-\Tr ZZ^\dagger}\dd Z$ in real and imaginary
coordinates, the joint measurement and its moment generating function are
\begin{align}
 \dd M_\lambda(Z)
 &=\frac{\dim\mathcal P_\lambda}{b!\dim\mathcal Q_\lambda^{(\ell)}}
     \Pi_\lambda(ZZ^\dagger)^{\otimes b}\Pi_\lambda\,\dd\gamma(Z),
 &\int e^{\Tr(HZZ^\dagger)}\dd M_\lambda(Z)
 &=\frac{\Pi_\lambda[(I-H)^{-1}]^{\otimes b}\Pi_\lambda}{\det(I-H)^\ell}
 \quad(H=H^\dagger\prec I).
 \label{eq:wc-mgf}
\end{align}
Here $\mathcal Q_\lambda^{(\ell)}$ is the irreducible representation
of $\mathrm U(\ell)$ with highest weight $\lambda$. Under the Born law
$\Tr[\omega^{\otimes b}\dd M_\lambda(Z)]$, the estimate
$\widehat\omega=(ZZ^\dagger-\ell I)/b$ has mean $\omega$.
For $\Delta=\widehat\omega-\omega$ and $M,N\succeq0$,
\begin{align}
 \E\hs{M^{1/2}\Delta N^{1/2}}^2
 &=\frac{\Tr(M\omega)\Tr N+\Tr(N\omega)\Tr M-\Tr(M\omega N\omega)}b
 +\frac{\E\ell}{b^2}\Tr M\Tr N .
 \label{eq:wc-cov}
\end{align}
\end{lemma}
\end{samepage}

\begin{proof}
In the Wick expansion~\cite{CNwc}, each cycle of a permutation $\pi$
leaves one column index free. Writing $P_\pi$ for the permutation of the
$b$ copies, $c(\pi)$ for its number of cycles and $\chi_\lambda$ for
the character of $\mathcal P_\lambda$, we obtain
\begin{align}
 \int\prod_{a=1}^b(ZZ^\dagger)_{i_a j_a}\,\dd\gamma(Z)
 &=\sum_{h_1,\ldots,h_b=1}^{\ell}\sum_{\pi\in S_b}
 \prod_{a=1}^b\delta_{i_a j_{\pi(a)}}\delta_{h_a h_{\pi(a)}}
 =\sum_{\pi\in S_b}\ell^{c(\pi)}\prod_{a=1}^b\delta_{i_a j_{\pi(a)}},
 \nonumber\\
 \Pi_\lambda\int(ZZ^\dagger)^{\otimes b}\dd\gamma(Z)\,\Pi_\lambda
 &=\Pi_\lambda\sum_{\pi\in S_b}\ell^{c(\pi)}P_\pi\Pi_\lambda
 =\frac{\sum_{\pi\in S_b}\ell^{c(\pi)}\chi_\lambda(\pi)}
        {\dim\mathcal P_\lambda}\Pi_\lambda
 =\frac{b!\dim\mathcal Q_\lambda^{(\ell)}}{\dim\mathcal P_\lambda}\Pi_\lambda .
 \label{eq:wc-wick}
\end{align}
The sum is central, and $\ell^{c(\pi)}$ is the character of the permutation
representation on $(\mathbb C^\ell)^{\otimes b}$. Character orthogonality
gives the last equality. The multiplicity is positive since $\lambda$
has $\ell$ rows. Thus the integrated effects sum to $\sum_\lambda\Pi_\lambda=I$.

For $H\prec I$ put $D_H=(I-H)^{-1/2}$ and denote the prefactor in
Eq.~\eqref{eq:wc-mgf} by $c_\lambda$. Substituting $Z=D_HY$ gives
one Jacobian factor $\det(I-H)^{-1}$ per complex column. Since
$D_H^{\otimes b}$ commutes with $\Pi_\lambda$,
\begin{align*}
 \int e^{\Tr(HZZ^\dagger)}\dd M_\lambda(Z)
 &=c_\lambda\int\Pi_\lambda(ZZ^\dagger)^{\otimes b}\Pi_\lambda
       e^{-\Tr Z^\dagger(I-H)Z}\frac{\dd Z}{\pi^{m\ell}}\\
 &=\frac{D_H^{\otimes b}}{\det(I-H)^\ell}
 \left[c_\lambda\Pi_\lambda\int(YY^\dagger)^{\otimes b}\dd\gamma(Y)\,\Pi_\lambda\right]D_H^{\otimes b}
 =\frac{\Pi_\lambda[(I-H)^{-1}]^{\otimes b}\Pi_\lambda}{\det(I-H)^\ell}.
\end{align*}
Centering by the observed $\ell$ in each summand and using the
collective generator $G(H)=\sum_{a=1}^b H^{(a)}$ in Eq.~\eqref{eq:generators} gives
\begin{align}
 \int e^{t\Tr[H(ZZ^\dagger-\ell I)]}\dd M_\lambda(Z)
 &=\Pi_\lambda\exp\!\left[
 -\ell t\Tr H-\ell\Tr\log(I-tH)-\sum_{a=1}^b[\log(I-tH)]^{(a)}
 \right]\Pi_\lambda \nonumber\\
 &=\Pi_\lambda\!\left[I+tG(H)+\frac{t^2}{2}
 \big(G(H)^2+G(H^2)+\ell\Tr(H^2)I\big)\right]\Pi_\lambda+O(t^3).
 \label{eq:wc-differentiate}
\end{align}
Taking the trace against $\omega^{\otimes b}$ and summing over $\lambda$
gives $\E\Tr(H\widehat\omega)=\Tr(H\omega)$ and
\begin{align}
 b^2\E\big[(\Tr H\Delta)^2\big]
 &=\Tr\!\left[\omega^{\otimes b}\big(G(H)^2+G(H^2)\big)\right]
   +\E\ell\,\Tr H^2-b^2(\Tr H\omega)^2\nonumber\\
 &=2b\Tr(H^2\omega)-b(\Tr H\omega)^2+\E\ell\,\Tr H^2 .
 \label{eq:wc-second}
\end{align}
To apply this identity to the two sides of the coherence, let $\mathbb F$
exchange two copies of $\mathbb C^m$. Polarization and
$\Tr[(H\otimes K)\mathbb F]=\Tr(HK)$ give
\begin{align*}
 b^2\E[\Tr(H\Delta)\Tr(K\Delta)]
 &=b\Tr[\omega(HK+KH)]-b\Tr(H\omega)\Tr(K\omega)+\E\ell\,\Tr(HK)\\
 &=\Tr\!\left[(H\otimes K)
 \left\{b[(\omega\otimes I+I\otimes\omega)\mathbb F-\omega^{\otimes2}]+\E\ell\,\mathbb F\right\}\right].
\end{align*}
Tensor products of Hermitian operators span the real space of Hermitian
operators on the two copies. Hence the expression in braces is
$b^2\E[\Delta^{\otimes2}]$. Contracting once more with the swap gives
\begin{align}
 b^2\E\hs{M^{1/2}\Delta N^{1/2}}^2
 &=b^2\Tr[(M\otimes N)\E[\Delta^{\otimes2}]\mathbb F]\nonumber\\
 &=\Tr\!\left[(M\otimes N)\left\{b(\omega\otimes I+I\otimes\omega
        -\omega^{\otimes2}\mathbb F)+\E\ell\,I\otimes I\right\}\right]\nonumber\\
 &=b\big[\Tr(M\omega)\Tr N+\Tr(N\omega)\Tr M-\Tr(M\omega N\omega)\big]
   +\E\ell\,\Tr M\Tr N .
 \label{eq:wc-contract}
\end{align}
\end{proof}

Let $V_i$ embed $R_i\otimes B$ into the full output space in
Eq.~\eqref{eq:wc-probe}, including the flag. The block of interest is
$\omega_{12}=C_1 C_2^\dagger=2V_1^\dagger\omega V_2$.
Its estimate $2V_1^\dagger\widehat\omega V_2$ has rectangular error
$\Delta_{12}=2V_1^\dagger\Delta V_2$, so that
\begin{align*}
 \E\hs{M^{1/2}\Delta_{12} N^{1/2}}^2
 =4\,\E\Tr[(V_1 M V_1^\dagger)\Delta(V_2 N V_2^\dagger)\Delta].
\end{align*}
Thus Eq.~\eqref{eq:wc-cov} applies with the two weights supported on
different paths of the probe.

\begin{samepage}
To locate the subspaces of appreciable weight in a diagonal block,
we use $B_0=ZZ^\dagger/b=\widehat\omega+(\ell/b)I\succeq0$.
For a unit vector $v$ put $a_v=\bra v\omega\ket v$ and take
$H=t\ket v\!\bra v$, $t<1$, in Eq.~\eqref{eq:wc-mgf}.
The occupation projectors $P_h$ of $G(\ket v\!\bra v)$ commute with
$\Pi_\lambda$. Writing $\boldsymbol\lambda$ for the observed diagram gives
\begin{align}
 \E\!\left[e^{tb\bra v B_0\ket v}\ind_{\{\boldsymbol\lambda=\lambda\}}\right]
 =\sum_{h=0}^b\frac{\Tr(\omega^{\otimes b}\Pi_\lambda P_h)}{(1-t)^{h+\ell}},\qquad
 \sum_\lambda\Tr(\omega^{\otimes b}\Pi_\lambda P_h)
 =\binom bh a_v^h(1-a_v)^{b-h}.
 \label{eq:wc-gamma}
\end{align}
\end{samepage}
Thus $b\bra v B_0\ket v$ is a mixture of gamma variables of unit
scale and shape $h+\ell$. The auxiliary occupation number $h$ has
a binomial marginal and can be correlated with $\ell$.

We need two bounds on $\ell$. Besides $\ell\leq m$, we have
\begin{align}
 \pr\{\ell\geq l\}
 &\leq\binom bl\Tr(\omega^{\otimes l}\Pi_{\wedge^l})
 =\binom bl\sum_{i_1<\cdots<i_l}\omega_{i_1}\cdots\omega_{i_l}
 \leq\frac1{l!}\binom bl\leq(e^2 b/l^2)^l,
 &(\E\ell^p)^{1/p}&\lesssim\sqrt b+p .
 \label{eq:wc-rows}
\end{align}
Here $\omega_i$ are the eigenvalues of $\omega$. To see the first
inequality, sum the antisymmetric projections over all $l$ positions
chosen from the $b$ copies. The sum is central in the permutation
algebra. In each Specht module with at least $l$ rows, a column
antisymmetrization supplies a unit vector fixed by one of the
projections. The sum therefore acts there as a scalar at least one.
Summing the geometric tail above $2e\sqrt b$ gives the moment bound
for $p\geq1$.

For $p\geq2$ let $\norm{\cdot}_{L^p}$ denote the scalar moment norm.
A binomial or unit-scale gamma variable of mean $\mu$ has centered log
moment generating function at most $C\mu t^2$ for $|t|\leq1/2$,
by $e^t-1-t$ and $-\log(1-t)-t$, respectively. The exponential Markov inequality
and integration of the resulting tail $2\exp[-c\min(x^2/\mu,x)]$
give a centered $L^p$ norm at most $C(\sqrt{\mu p}+p)$.
Applying this estimate conditionally in Eq.~\eqref{eq:wc-gamma} and
then to $h$ gives
\begin{align}
 \norm{b\bra v B_0\ket v-ba_v}_{L^p}
 &\lesssim\sqrt{p\norm{h+\ell}_{L^{p/2}}}+p+
           \norm{h-ba_v}_{L^p}+\norm{\ell}_{L^p}
 \lesssim\sqrt{ba_v p}+p+\norm{\ell}_{L^p}.
 \label{eq:wc-direction}
\end{align}

All measurements below can have finitely many outcomes. For any chosen
maximum moment order $p_*$ apply the positive Gauss--Hermite quadrature
with $b+p_*+1$ nodes to each real coordinate of $Z$ in
Eq.~\eqref{eq:wc-mgf}. The effect density relative to $\gamma$ times
any monomial of degree at most $p_*$ in the entries of $B_0$ has degree
at most $2(b+p_*)$ in the real coordinates. The product rule therefore
preserves these operator integrals exactly, including normalization.
We choose $p_*$ to cover both even orders used in
Eq.~\eqref{eq:wc-direction}, namely $d_B=2^n$ and the order in the next proof.

\begin{samepage}
\begin{lemma}\label{lem:wc-projection}
Given a positive operator $\omega$ of trace at most one on $\mathbb C^m$
and $0<t\leq1$, a measurement on $b\geq C(m+\log d_B)/t$ copies
with a flag for the missing probability gives an orthogonal projection
$P$ of rank at most $2/t$. For $Q=I-P$,
\begin{align}
 \pr\{\op{Q\omega Q}>C't\}\leq d_B^{-24},\qquad
 \E[Q\omega Q]\preceq C'\big[\min(\omega,tI)+(b^{-1/2}+d_B^{-24})I\big],
 \label{eq:wc-projection}
\end{align}
where the minimum acts on the eigenvalues of $\omega$.
\end{lemma}
\end{samepage}
\begin{proof}
Restrict $B_0$ to the original space and take an even $p$ of order
$m+\log d_B$. For $v=(\omega+tI)^{-1/2}u$ with $\hs u=1$,
$\hs v^2\leq1/t$ and $\bra v\omega\ket v\leq1$. By homogeneity,
Eq.~\eqref{eq:wc-direction} with $\ell\leq m+1$ bounds the $L^p$ norm
of $\bra v(B_0-\omega)\ket v$ by $C_1(\sqrt{p/(bt)}+p/(bt))$.
Take a $1/4$-net of the unit sphere with at most $9^{2m}$ points.
The norm of a Hermitian matrix is at most twice its largest absolute
quadratic form on the net. By Markov's inequality at $1/16$, choosing
the constant in $p$ and then $C$ large enough gives, except with
probability $d_B^{-24}$,
\begin{align}
 -\tfrac18(\omega+tI)\preceq B_0-\omega\preceq\tfrac18(\omega+tI).
 \label{eq:wc-relative}
\end{align}
Take $P=\ind_{[t,\infty)}(B_0)$, setting it to zero if its rank exceeds
$2/t$. On the event in Eq.~\eqref{eq:wc-relative} the rank test always
passes, since $P\omega P\succeq(7t/9)P$. On this event
\begin{align}
 Q\omega Q\preceq\tfrac97t I,\qquad
 Q\omega Q\preceq2\omega+2P\omega P
 \preceq2\omega+\tfrac{18}7 P B_0 P\preceq2\omega+\tfrac{18}7 B_0 .
 \label{eq:wc-pinching}
\end{align}
The two estimates apply on opposite sides of the cutoff in the
spectrum of $\omega$. Put $E=\ind_{(t,\infty)}(\omega)$ and $E^\perp=I-E$.
Since $\E B_0=\omega+(\E\ell/b)I$, Eq.~\eqref{eq:wc-rows} bounds the
shift by $O(b^{-1/2})$. Using $Q\omega Q\preceq I$ on failure and
pinching in the two fixed subspaces, we obtain
\begin{align*}
 \E[Q\omega Q]
 &\preceq 2E\E[Q\omega Q]E+2E^\perp\E[Q\omega Q]E^\perp\\
 &\preceq C'\big[tE+E^\perp\omega E^\perp+(b^{-1/2}+d_B^{-24})I\big]
 =C'\big[\min(\omega,tI)+(b^{-1/2}+d_B^{-24})I\big].
\end{align*}
\end{proof}

We next relate the measurement error to the change in the decoder
in Eq.~\eqref{eq:wc-conditioning}. For a product
$U_1 C_1 C_2^\dagger U_2^\dagger$ let
$U_i:R_i\otimes B\to L'\otimes B$ be known maps satisfying, for
every feasible $X$,
\begin{align}
 \op{L_X U_i}\lesssim1,\qquad \hs{L_X U_i}^2\lesssim d_B .
 \label{eq:wc-weights}
\end{align}
For $U_i=F_i^\dagger\otimes I_B$ these follow from
Eq.~\eqref{eq:wc-unital} with $r=F_i^\dagger F_i$ and
$\Tr F_i^\dagger F_i\leq1$. Both bounds persist under right
multiplication by a projection.

\begin{samepage}
\begin{lemma}\label{lem:wc-pair}
Fix $X,U_1,U_2$ before measuring $b$ copies of the probe in
Eq.~\eqref{eq:wc-probe}. Let $P$ be a fixed projection on $R_2\otimes B$,
and let $V$ be a fixed map from $R_1\otimes B$ into $L'\otimes B$, with
$M=V^\dagger L_X^2 V$ and $\op M\lesssim1$. For every feasible $Y$,
\begin{align}
 |\Tr[(Y-X)V\Delta_{12}P U_2^\dagger]|
 &\lesssim\sqrt{\divg(Y|X)}\,\hs{L_X V\Delta_{12}P},\nonumber\\
 \E\hs{L_X V\Delta_{12}P}^2
 &\lesssim\frac{\Tr M+\rank P}{b}+\frac{\Tr M\,\rank P}{b^{3/2}} .
 \label{eq:wc-small}
\end{align}
For $b=d_B^2$ one can omit the projection, with
$|\Tr[(Y-X)U_1\Delta_{12} U_2^\dagger]|\leq\sqrt{\divg(Y|X)}\,K$
and $\E K^2\lesssim 1/d_B$, where $K$ may depend on the outcome
but is common to all $Y$.
\end{lemma}
\end{samepage}
\begin{proof}
Let $L=L_X$ and $Z=L_Y-L$. Factoring $Y-X=L_Y Z+ZL$ leaves
the factor on the left of the error free to depend on $X$. Indeed,
\begin{align*}
 |\Tr[(Y-X)V\Delta_{12}P U_2^\dagger]|
 &=\left|\Tr\!\left[(U_2^\dagger L_Y ZL^{-1}
       +U_2^\dagger L L^{-1}Z)LV\Delta_{12}P\right]\right|\\
 &\leq(\op{L_YU_2}+\op{LU_2})\hs{ZL^{-1}}\hs{LV\Delta_{12}P}
 \lesssim\sqrt{\divg(Y|X)}\,\hs{LV\Delta_{12}P}.
\end{align*}
We used $\hs{ZL^{-1}}=\hs{L^{-1}Z}$ and
Eqs.~\eqref{eq:wc-potential} and~\eqref{eq:wc-weights}.
The second estimate follows from Eq.~\eqref{eq:wc-cov} with
$V_1 M V_1^\dagger$, $V_2 P V_2^\dagger$ and $\E\ell\lesssim\sqrt b$.
For a general operator $G$ the expansion $Y-X=LZ+ZL+Z^2$ gives
\begin{align}
 |\Tr[(Y-X)G]|&\leq2\hs{ZL^{-1}}\hs{LGL}+|\Tr(Z^2G)|,\nonumber\\
 |\Tr(Z^2G)|&=|\Tr[(ZL^{-1})(LGL)(L^{-1}Z)]|
 \leq\hs{ZL^{-1}}^2\op{LGL}.
 \label{eq:wc-pair}
\end{align}

\begin{samepage}
For the second assertion extend $U_i$ by zero to the full probe
space, absorbing the factor of two into the constants.
The same factorization gives Eq.~\eqref{eq:wc-small} for the full
error $\Delta$ and any projection on this space, using
Eq.~\eqref{eq:wc-cov} directly. For $b=d_B^2$ split the error in the eigenbasis of $\omega$ as
$P\Delta+Q\Delta P+Q\Delta Q$, where $P=\ind_{(1/d_B,\infty)}(\omega)$
and $Q=I-P$. These projections are used only in the bound.
The first two terms obey Eq.~\eqref{eq:wc-small} by taking adjoints for the first term and using $\rank P\leq d_B$.
For $G=U_1Q\Delta Q U_2^\dagger$, Eq.~\eqref{eq:wc-cov} gives
$\E\hs{LGL}^2\lesssim1/d_B$. To control the quadratic term of
Eq.~\eqref{eq:wc-pair} we need the stronger estimate
$\E\op{LGL}^2\lesssim d_B^{-2}$.

Stack $LU_1$ and $LU_2$ vertically into $W$, extending the maps by
zero on the unused blocks. Then $\op W\lesssim1$, $\hs W^2\lesssim d_B$.
The contributions of $\omega$ and $\ell I/b$ to $WQ\Delta QW^\dagger$
already have the required bound by the cutoff and Eq.~\eqref{eq:wc-rows}.
For every unit $v\in\ran Q$, Eqs.~\eqref{eq:wc-rows} and
\eqref{eq:wc-direction} with $p=d_B$ give
$\norm{\bra v B_0\ket v}_{L^{d_B}}\lesssim1/d_B$.
For $A=WQB_0QW^\dagger\succeq0$ take an independent standard complex
Gaussian vector $g$ in its output space. Keeping the largest eigenvalue
for the lower estimate and conditioning on $g$ for the upper estimate,
we obtain
\begin{align}
 d_B!\,\E\op A^{d_B}
 &\leq\E(g^\dagger A g)^{d_B}
 \leq(C/d_B)^{d_B}\E\hs{QW^\dagger g}^{2d_B}
 \nonumber\\
 &\leq (C/d_B)^{d_B}d_B!\,t^{-d_B}\det(I-tWQW^\dagger)^{-1}
 \leq d_B!\,(C'/d_B)^{d_B}.
 \label{eq:wc-operator}
\end{align}
Here $v^{d_B}\leq d_B!t^{-d_B}e^{tv}$ for $v\geq0$ and, for fixed
sufficiently small $t>0$, the Gaussian integral is
$\E_g e^{t\hs{QW^\dagger g}^2}=\det(I-tWQW^\dagger)^{-1}
\leq e^{2t\hs W^2}$. Cancelling $d_B!$ bounds the $L^2$ norm of
$\op A$ by $C''/d_B$. Taking the off-diagonal block gives the claimed
bound on $LGL$. Since $\divg(Y|X)\leq2d_B$, the quadratic term is bounded
by $\sqrt{\divg(Y|X)}\sqrt{2d_B}\op{LGL}$, as required.
\end{samepage}
\end{proof}

The distinction between the two estimates in Lemma~\ref{lem:wc-pair}
is central to the query count. A projection of sufficiently small rank
allows us to measure the coherence in Eq.~\eqref{eq:wc-probe} with
fewer than $d_B^2$ copies. For the coherence between the complementary
subspaces we will use the estimate with $b=d_B^2$.

\subsection{Adaptive calibration and the query complexity}
\label{sec:wc-adaptive}

The decoder term of Eq.~\eqref{eq:wc-two} involves $rJr$, whereas
the probe in Eq.~\eqref{eq:wc-probe} measures one block at a time.
Decomposing $r$ into spectral bands lets us choose a different
reference dimension for each band. How long can we reuse a measurement
as the posterior changes? We first bound the variation of the bands
and then use the earlier measurement as the prediction in
Eq.~\eqref{eq:wc-conditioning}.

Divide the $M$ rounds into $T$ intervals of length $d_B^2$. At scale
$s=2^j$, $0\leq j\leq k$, subdivide each interval into
$n_j=2^{\lfloor\alpha j\rfloor}$ equal blocks, with $\alpha=1/32$.
These nested blocks have integer lengths. The slow growth of $n_j$
lets us update bands of smaller eigenvalues more often while retaining
enough copies for each collective measurement. When several blocks
start together, process them in increasing order of $j$. Let
$\hist^{[j]}$ be the record just before the preliminary measurements
at scale $j$, including all observations at the smaller indices.
Write $r^{[j]},X^{[j]}$ for the means at that instant.

To separate the bands continuously as the eigenvalues vary, let
$g_c(x)=\min(x,c)$ for $x\geq0$ and use the partition
\begin{align}
 f_j(x)&=3g_{1/s}(x)-2g_{1/(2s)}(x)-g_{2/s}(x)\ (j<k),\quad
 f_k(x)=2g_{1/d}(x)-g_{2/d}(x),\quad
 \sum_{j=0}^k f_j(x)=x\quad(0\leq x\leq1).
 \label{eq:wc-bands}
\end{align}
The sum telescopes. Each $f_j$ lies in $[0,1/s]$ and for $j<k$
vanishes below $1/(2s)$.
At the beginning of the block, retain the fraction of $f_j(r^{[j]})$
that fits in the remaining trace. More precisely, set
$w_j=\min\{\Tr f_j(r^{[j]}),1-\sum_{i<j}w_i\}$ and, for $w_j>0$,
$r_j=f_j(r^{[j]})/\Tr f_j(r^{[j]})$. All earlier bands are fixed
throughout this block. The stored input therefore satisfies
\begin{align}
 z=\sum_j w_j r_j,\qquad \sum_j w_j\leq1,\qquad
 w_j r_j\preceq I/s,\qquad \rank r_j\leq 2s .
 \label{eq:wc-spectrum}
\end{align}
We omit zero weights. The last band obeys the rank bound by dimension.

To estimate the loss from using the stored bands put
$F_c(x)=\int_0^x g_c(u)\,\dd u$. Since $g_c$ is increasing and
$1$-Lipschitz, $|g_c(x)-g_c(y)|^2/2\leq F_c(x)-F_c(y)-g_c(y)(x-y)$,
as follows by integrating the difference from the initial height.
For spectral decompositions $r=\sum_i x_i\ket i\!\bra i$ and
$r^{[j]}=\sum_l y_l\ket{v_l}\!\bra{v_l}$ this implies
\begin{align}
 \E\hs{g_c(r)-g_c(r^{[j]})}^2
 &=\E\sum_{i,l}|\langle i|v_l\rangle|^2|g_c(x_i)-g_c(y_l)|^2\nonumber\\
 &\leq2\E\Tr\!\left[F_c(r)-F_c(r^{[j]})-g_c(r^{[j]})(r-r^{[j]})\right]
 =2\E\Tr[F_c(r)-F_c(r^{[j]})].
 \label{eq:wc-variation}
\end{align}
The last equality uses the conditional mean at the block start.
The expected trace of $F_c$ increases and is bounded by $c$.
We can extend each increment to the end of its block and sum over
$Tn_j$ disjoint blocks of equal duration. The difference of two bands
has rank at most $4s$, so Eqs.~\eqref{eq:wc-bands} and
\eqref{eq:wc-variation} give, with $\widetilde z=\sum_j f_j(r^{[j]})$,
\begin{align}
 \av\tn{f_j(r)-f_j(r^{[j]})}^2
 &\lesssim\frac{s}{Tn_j}\left(\frac1{2s}+\frac1s+\frac2s\right)
 \lesssim\frac1{Tn_j},\nonumber\\
 \av\tn{r-z}
 &\leq\av\!\left[\tn{r-\widetilde z}+(\Tr\widetilde z-1)_+\right]
 \lesssim\sum_{j=0}^k\frac1{\sqrt{T n_j}}
 \lesssim\frac1{\sqrt T}\sum_{j\geq0}2^{-\alpha j/2}\lesssim T^{-1/2}.
 \label{eq:wc-freeze}
\end{align}
Indeed $\widetilde z-z\succeq0$ has trace $(\Tr\widetilde z-1)_+$.
By Eq.~\eqref{eq:wc-unital} the replacement of $rJr$ by $zJz$ in
Eq.~\eqref{eq:wc-two} costs at most $4\tn{r-z}$ in each round.

We turn to the measurements made at the beginning of a block. Write
$w=w_j$, $u=u_j=w+s^{-\alpha}$ and $b=b_j=\lceil d_B^2 u/n_j\rceil$.
We allocate $O(b)$ preliminary queries per block. Averaged over
$d_B^2/n_j$ rounds, this is $O(u)$ per round, and $\sum_j u\lesssim1$.
In particular $b\geq d_B^2/s^{2\alpha}$. The term $s^{-\alpha}$
allows us to measure even a band of very small weight.

\begin{samepage}
The rank of $r_j$ can be as large as $2s$. We now reduce the reference
space needed to measure the coherences of such a band. Let $F_j$ be
a filter and $P_j$ a projection on its output tensored with $B$.
Write $A_j=F_j^\dagger P_j F_j$ and $A=\sum_jw_jA_j$, both acting on
$L'\otimes B$. The measurements that determine $P_j$ also update the
decoder. To isolate this dependence, retain the terms of first order
in $z-A$ and complete the square,
\begin{align}
 zJz
 &=AJA+(z-A)JA+AJ(z-A)+(z-A)J(z-A)\nonumber\\
 &=zJA+AJz-AJA+(z-A)J(z-A),\nonumber\\
 \Tr[(X^\star_\theta-X)zJz]
 &=\Tr[(X^\star_\theta-X)(zJA+AJz-AJA)]
   +\hs{\sqrt{X^\star_\theta}(z-A)\sqrt J}^2-\hs{\sqrt X(z-A)\sqrt J}^2\nonumber\\
 &\leq\Tr[(X^\star_\theta-X)(zJA+AJz-AJA)]
  +\hs{\sum_jw_j\sqrt{X^\star_\theta}(r_j-A_j)\sqrt J}^{\,2}.
 \label{eq:wc-approx}
\end{align}
The square containing the current decoder enters with a minus sign.
We therefore need an approximation only for the optimal decoder
$X^\star_\theta$ fixed by the channel.
\end{samepage}

For $s<T^2$ take $F_j=\sqrt{r_j}:L'\to\supp r_j$ and $P_j=I$, so
$A_j=r_j$. For $s\geq T^2$, condition on $\theta$ and $\hist^{[j]}$.
Draw $p=\lfloor s^{1/4}\rfloor$ indices independently with replacement
from $r_j=\sum_i a_i\ket i\!\bra i$, using a separate reference label
for each draw. The empirical distribution gives a normalized probe,
\begin{align}
 F_j&=\frac1{\sqrt p}\sum_{a=1}^p\ket a\!\bra{i_a},\qquad
 \mu=F_j^\dagger F_j=\frac1p\sum_{a=1}^p\ket{i_a}\!\bra{i_a},\qquad
 (F_j\otimes I_L)\sum_t\ket t\ket t
 =\frac1{\sqrt p}\sum_{a=1}^p\ket a\ket{\overline{i_a}} .
 \label{eq:wc-empirical}
\end{align}
Here conjugation is in the basis of Sec.~S1. Repeated eigenvectors
have distinct reference labels. Let $\E_\mu$ average over the ordered
sample and put $M_v=\sqrt{X^\star_\theta}v\sqrt J$,
$T_\mu=\sqrt{X^\star_\theta}F_j^\dagger$. Since $T_\mu C_{F_j}=M_\mu$,
independence and Eqs.~\eqref{eq:wc-unital} and~\eqref{eq:wc-spectrum} yield
\begin{align}
 \E_\mu\hs{M_\mu-M_{r_j}}^2
 &=\frac1p\left(\sum_i a_i\hs{M_{\ket i\!\bra i}}^2-\hs{M_{r_j}}^2\right)\leq\frac1p,
 \nonumber\\
 \op{T_\mu}^2&\leq1,\qquad
 \E_\mu\hs{T_\mu}^2=\E_\mu\Tr(X^\star_\theta\mu)
 =\Tr(X^\star_\theta r_j)\leq\frac{d_B}{sw}.
 \label{eq:wc-sampling}
\end{align}

\begin{samepage}
Fix the sampled indices. Apply Lemma~\ref{lem:wc-projection} to
$\omega=C_{F_j}C_{F_j}^\dagger$ at $t=\sqrt s/d_B$, using
$b_0=\lceil C d_B^2/s^{1/4}\rceil$ copies, since
$(p d_B+\log d_B)/t\lesssim d_B^2/s^{1/4}\lesssim b$.
The resulting $P_j$ has rank at most $2d_B/\sqrt s$.
To bound the weight discarded by $Q_j=I-P_j$, we need the truncated
moment of $\omega$ in Eq.~\eqref{eq:wc-projection}. Set
$H=\min(I,t\omega^{-1})$ on its support and $H=I$ on its kernel.
Then $H^2\omega\preceq tI$ and $H^2\preceq H$. With
$\tn{M_{r_j}}\leq\hs{\sqrt{X^\star_\theta}\sqrt{r_j}}\hs{\sqrt{r_j}\sqrt J}
\leq\sqrt{d_B/(sw)}$, we find
\begin{align}
 h&=\Tr[T_\mu\min(\omega,tI)T_\mu^\dagger]
 =\Tr[M_\mu^\dagger T_\mu H C_{F_j}]
 \geq\hs{T_\mu H C_{F_j}}^2,\nonumber\\
 h&\leq\tn{M_{r_j}}\op{T_\mu H C_{F_j}}
       +\hs{M_\mu-M_{r_j}}\hs{T_\mu H C_{F_j}}
 \leq\sqrt{\frac{d_B t}{sw}}+\tfrac12\hs{M_\mu-M_{r_j}}^2+\tfrac h2 .
 \label{eq:wc-truncated}
\end{align}
Averaging first over the measurement for this sample and then over
the sample itself gives
\begin{align}
 w^2\E\hs{\sqrt{X^\star_\theta}(r_j-A_j)\sqrt J}^2
 &\leq 2w^2\E\!\left[\hs{M_{r_j}-M_\mu}^2+
      \Tr(T_\mu Q_j\omega Q_j T_\mu^\dagger)\right]\nonumber\\
 &\lesssim w^2\left[\frac1p+\E_\mu h+
        (b_0^{-1/2}+d_B^{-24})\E_\mu\hs{T_\mu}^2\right]\nonumber\\
 &\lesssim\frac{w^2}p+w^{3/2}s^{-1/4}+w s^{-7/8}+w d_B^{-23}/s
 \lesssim w s^{-1/4}.
 \label{eq:wc-compression}
\end{align}
Removing the conditioning and using the triangle inequality in $L^2$
bounds the mean square in Eq.~\eqref{eq:wc-approx} by
$C(\sum_{2^j\geq T^2}2^{-j/8})^2\lesssim T^{-1/2}$.
This estimate allows all of the bands to depend on the earlier observations.
\end{samepage}

We next identify the blocks needed to evaluate the trace in
Eq.~\eqref{eq:wc-approx}. With $A_{\leq j}=\sum_{i\leq j}w_iA_i$ and
the analogous notation for $z$, group the terms by the larger index
of each pair. Writing $\re B=(B+B^\dagger)/2$, we have
\begin{align}
 S&=zJA+AJz-AJA
 =\sum_{i,j}w_iw_j(r_iJA_j+A_iJr_j-A_iJA_j)\nonumber\\
 &=2\re\sum_jw_j\left[r_jJA_{\leq j}+
        (z_{<j}-A_{<j})JA_j-\tfrac12 w_j A_jJA_j\right].
 \label{eq:wc-group}
\end{align}
The half weight counts the diagonal only once. For $s<T^2$ the
bracket reduces to $r_jJ(z_{<j}+w_jr_j/2)$. For $s\geq T^2$
the last two terms already contain $P_j$ on the right.
The first term can be measured with a single pair of filters. Stack
$F_{\leq j}=\operatorname{col}_{i\leq j}(\sqrt{w_i}F_i)$ vertically
and set $P_{\leq j}=\bigoplus_{i\leq j}P_i$. Then
\begin{align*}
 A_{\leq j}&=F_{\leq j}^\dagger P_{\leq j}F_{\leq j}
 =\sum_{i\leq j}w_i F_i^\dagger P_iF_i,\qquad
 r_jJA_{\leq j}=\sqrt{r_j}^{\,\dagger}
       \big[\sqrt{r_j}JF_{\leq j}^\dagger\big]P_{\leq j}F_{\leq j}.
\end{align*}
The bracket on the right is twice the off-diagonal block in
Eq.~\eqref{eq:wc-probe}. For the corresponding terms with $z$, use $\sqrt{r_i}$
in the stack and the identity on each $\supp r_i\otimes B$, halving
$w_j$ for the diagonal term when $s<T^2$.
The bound $\sum_iw_i\leq1$ ensures that each stack has squared
Hilbert--Schmidt norm at most one. Its output including $B$ has
dimension $O(sd_B)$ since $\sum_{i\leq j}2^i<2s$.

Thus a constant number of experiments per band suffices. To use
Eq.~\eqref{eq:wc-small} with fewer copies, we seek terms of the form
\begin{align}
 G=U_1 C_1 C_2^\dagger P U_2^\dagger,\qquad
 \rank P\lesssim (j+1)d_Bs^{-1/8},
 \label{eq:wc-projected}
\end{align}
up to adjoints, with $U_i$ satisfying Eq.~\eqref{eq:wc-weights}.
For $s\geq T^2$ only $r_jJA_{\leq j}$ still requires attention.

If $s>T^4$, the indices with $2^i\geq\sqrt s$ already have
$2^i\geq T^2$, and the sum of their projection ranks is
$O(d_Bs^{-1/4})$. For the remaining indices write $F$ for their
stack and $P_0$ for the direct sum of their projections. Their
contribution to $A_{\leq j}\sqrt J$ is $U C_F$ with $U=F^\dagger P_0$.
The output dimension is $O(d_B\sqrt s)$, so we can apply
Lemma~\ref{lem:wc-projection} to $C_FC_F^\dagger$ at
$t=s^{3/4}/d_B$ using $O(d_B^2s^{-1/4})$ queries. Keep
$U P C_F=F^\dagger P_0 P C_F$. For either decoder $Y=X,X^\star_\theta$
the omitted part, with $Q=I-P$, obeys
\begin{align}
 w_j|\Tr[Y r_j\sqrt J(U Q C_F)^\dagger]|
 &\leq w_j\hs{\sqrt Y\sqrt{r_j}}\hs{C_{\sqrt{r_j}}}
       \op{\sqrt Y U}\op{Q C_F}
 \lesssim\sqrt{d_B w_j/s}\,\op{Q C_F}.
 \label{eq:wc-large}
\end{align}
Since $\op{Q C_F}\leq1$ even on failure, the expectation is
$O(\sqrt{w_j}\,s^{-1/8})$ conditional on the label and the record before this
measurement. Summing over $2^j>T^4$ costs $O(T^{-1/2})$.

For $s\leq T^4$ the complementary subspaces can still contribute
appreciably. Write the outstanding term as $U_1 C_1 C_2^\dagger U_2^\dagger$,
with $U_1=\sqrt{r_j}^{\,\dagger}$, $C_1=\sqrt{r_j}\sqrt J$ and any
earlier projection on the second side included in $U_2$.
We use the initial decoder $X^{[j]}$ to select subspaces on both sides
at a threshold $\Lambda_s=s^\beta/d_B$, $\beta=1/8$.

\begin{samepage}
\begin{lemma}\label{lem:wc-split}
With $O(b)$ preliminary queries the product $U_1 C_1 C_2^\dagger U_2^\dagger$
can be decomposed into two terms of the form~\eqref{eq:wc-projected},
up to adjoints, and a remainder $G$. For $L=L_{X^{[j]}}$,
\begin{align}
 \op{LGL}\lesssim\Lambda_s,\qquad
 \hs{LGL}^2\lesssim\frac{u}{d_B w}
 \label{eq:wc-remainder}
\end{align}
except with probability $O(d_B^{-20})$ conditional on the label and
the preceding record. On every branch $\hs{LGL}\lesssim1$.
\end{lemma}
\end{samepage}
\begin{proof}
For either side, write $U=U_i$ and $\omega=C_iC_i^\dagger$. Resolve
$U^\dagger L^2 U$ into dyadic spectral intervals down to $1/s$
and a final interval below $1/s$. Denote the projections by $E_v$,
their ranks by $m_v$ and the upper endpoints by $v$. For the last
interval take $v=1/s$. The number of intervals $l$ is $O(j+1)$,
$\sum_v v\lesssim1$ and $\sum_v v m_v\lesssim d_B$ by
Eq.~\eqref{eq:wc-weights} and the dimension $O(sd_B)$ of the sample space.

Measure each compression $E_v\omega E_v$, appending a flag on its
complement, with the threshold $t_v=\Lambda_s/(lv)$ of
Lemma~\ref{lem:wc-projection}. For $t_v>1$ use the zero projection.
The sum $P$ of the resulting projections has complementary projection
$Q=I-P$. The rank and query count obey
\begin{align}
 \rank P&\leq\frac{2l}{\Lambda_s}\sum_v v\lesssim (j+1)d_B s^{-1/8},&
 \sum_{v:t_v\leq1}\frac{m_v+\log d_B}{t_v}
 &\leq\frac l{\Lambda_s}\sum_v v(m_v+\log d_B)
 \lesssim (j+1)d_B^2 s^{-\beta}\lesssim b .
 \label{eq:wc-cost}
\end{align}
Since $\beta>2\alpha$, the cost fits within the block.
The spaces $LU\ran E_v$ are orthogonal and $[Q,E_v]=0$. Hence on success
$\op{LUQC_i}^2\leq\sum_v v\op{E_v Q\omega Q E_v}
\lesssim\sum_v v t_v=\Lambda_s$.

Denote the two new pairs of projections by $\widetilde P_i,\widetilde Q_i$.
Their order relative to any earlier projection in $U_i$ is fixed by
the decomposition
\begin{align}
 C_1 C_2^\dagger
 &=\widetilde P_1 C_1 C_2^\dagger+\widetilde Q_1 C_1 C_2^\dagger \widetilde P_2+\widetilde Q_1 C_1 C_2^\dagger \widetilde Q_2,
 &G&=U_1 \widetilde Q_1 C_1 C_2^\dagger \widetilde Q_2 U_2^\dagger .
 \label{eq:wc-split}
\end{align}
For $R_i=LU_i \widetilde Q_i C_i$, $LGL=R_1R_2^\dagger$, and
$\op{R_i}^2\lesssim\Lambda_s$ on success, while $\hs{R_i}\lesssim1$
always. On the first side Eq.~\eqref{eq:wc-spectrum} improves the trace
bound. With $X_0=X^{[j]}$,
\begin{align}
 \hs{R_1}^2
 &=\hs{U_1\widetilde Q_1 C_1}^2+\hs{\sqrt{X_0}U_1 \widetilde Q_1 C_1}^2\nonumber\\
 &\leq\frac1{sw}
   +\op{\sqrt{X_0}U_1 \widetilde Q_1 C_1}\tn{\sqrt{X_0}U_1 \widetilde Q_1 C_1}
 \lesssim\frac1{sw}+\sqrt{\Lambda_s}\hs{\sqrt{X_0}U_1}\hs{C_1}
 \lesssim\frac1{sw}+\sqrt{\frac{d_B\Lambda_s}{sw}},\nonumber\\
 \hs{LGL}^2
 &\leq\hs{R_1}^2\op{R_2}^2
 \lesssim\frac{s^{\beta-1}+s^{(3\beta-1)/2}\sqrt w}{d_B w}
 \lesssim\frac{u}{d_B w}.
 \label{eq:wc-split-bound}
\end{align}
Here $\beta-1=-7/8$, $(3\beta-1)/2=-5/16$ and $u\geq s^{-\alpha}$, and the total failure probability is
$O((j+1)d_B^{-24})=O(d_B^{-20})$.
\end{proof}

For each product in Eq.~\eqref{eq:wc-projected} we now measure $b$ copies
of the probe in Eq.~\eqref{eq:wc-probe} and store the estimate
$\widehat\omega_0$ of $\omega_{12}$. This completes the preliminary
measurements. The estimate enters the posterior, so a later decoder
$X$ may give large weight precisely to directions of large error.

To determine the precision needed in each direction, resolve $X$
into the spectral projections $E_l$ for $[0,x_1]$, $(x_1,x_2]$ and
$(x_2,\infty)$, with $x_0=1$, $x_3=s$. On interval $l$ we use
$b_l=\lceil b/x_l\rceil$ fresh copies. The target, estimate and
prediction in Eq.~\eqref{eq:wc-conditioning} are
\begin{align}
 G_{l,\theta}=E_lU_1\omega_{12}P U_2^\dagger,\qquad
 \widehat G_l=E_lU_1\widehat\omega_l P U_2^\dagger,\qquad
 H_l=E_lU_1\widehat\omega_0 P U_2^\dagger .
 \label{eq:wc-renew}
\end{align}
The record determines all three projections, and $\sum_lG_{l,\theta}=G$.
Choose experiment $l$ with probability $cn_jx_l/d_B^2$.

\begin{samepage}
Put $M_l=U_1^\dagger E_l(I+X)E_l U_1$. Equation~\eqref{eq:wc-weights}
gives $\op{M_l}\lesssim1$ and $\Tr M_1\lesssim d_B$. For $l>1$ the
large eigenvalues of $X$ occupy fewer dimensions, giving
$\Tr M_l\lesssim\rank E_l\leq d_B/x_{l-1}$. Consequently, for
$\Delta_l=\widehat\omega_l-\omega_{12}$, Eq.~\eqref{eq:wc-small} yields
\begin{align}
 \E\!\left[\hs{L_X E_l U_1\Delta_l P}^2\mid\theta,\hist\right]
 &\lesssim\frac{\Tr M_l+\rank P}{b_l}
      +\frac{\Tr M_l\,\rank P}{b_l^{3/2}}
 \lesssim\frac{d_B}{b_l}
 \left[1+(j+1)s^{-1/8+\alpha}\frac{\sqrt{x_l}}{x_{l-1}}\right].
 \label{eq:wc-fresh}
\end{align}
In the last step we used $\sqrt b\geq d_Bs^{-\alpha}$.
Balancing the three ratios $\sqrt{x_l}/x_{l-1}$ fixes the two
interior thresholds,
\begin{align}
 (x_1,x_2,x_3)&=(s^{1/7},s^{3/7},s),\qquad
 (j+1)s^{-1/8+\alpha}\frac{\sqrt{x_l}}{x_{l-1}}
 =(j+1)s^{-1/8+1/32+1/14}=(j+1)s^{-5/224}\lesssim1 .
 \label{eq:wc-layers}
\end{align}
\end{samepage}
\begin{samepage}
The mean square is therefore $O(x_l d_B/b)$. To obtain the same
bound for the prediction, we must account for the dependence of $X$
on $\Delta_0=\widehat\omega_0-\omega_{12}$. First separate the updated
decoder $Y_l$ by Eq.~\eqref{eq:wc-small},
\begin{align}
 |\Tr[(Y_l-X)(\widehat G_l-H_l)]|
 &\lesssim\sqrt{\divg(Y_l|X)}\,K_l,\qquad
 K_l=\hs{L_X E_lU_1(\widehat\omega_l-\widehat\omega_0)P}.
 \label{eq:wc-difference}
\end{align}
Given $\theta,\hist$, the fresh error has mean zero and the old error
is fixed. The mixed term therefore vanishes in $K_l^2$. For $l=1,2$
we have $M_l\preceq2x_l U_1^\dagger U_1$, while
$M_3\preceq C I=Cx_3 I/s$. It follows that
\begin{align}
 \E[K_l^2\mid\theta,\hist]
 &=\E\!\left[\hs{L_XE_l U_1\Delta_l P}^2\mid\theta,\hist\right]
       +\Tr(P\Delta_0^\dagger M_l\Delta_0 P)\nonumber\\
 &\lesssim\frac{x_l d_B}b+
   x_l\Tr\!\left[P\Delta_0^\dagger(U_1^\dagger U_1+I/s)\Delta_0P\right],\nonumber\\
 \E[K_l^2\mid\theta,\hist^{[j]}]
 &\lesssim\frac{x_l d_B}b+
 x_l\E\!\left[\frac{d_B+\rank P}b+\frac{d_B\,\rank P}{b^{3/2}}
     \,\middle|\,\theta,\hist^{[j]}\right]\nonumber\\
 &\lesssim\frac{x_l d_B}b\left[1+(j+1)s^{-1/8}
          +(j+1)s^{-3/32}\right]\lesssim\frac{x_l d_B}b .
 \label{eq:wc-reuse}
\end{align}
Both weights in the second line are fixed just before measuring
$\widehat\omega_0$. At that record Eq.~\eqref{eq:wc-cov} applies since
$\Tr(U_1^\dagger U_1+I/s)\lesssim d_B$. Averaging back to the start
of the block also averages over $P$. The last line uses
$\rank P\lesssim(j+1)d_Bs^{-1/8}$ and $\sqrt b\geq d_Bs^{-1/32}$.
\end{samepage}

\begin{samepage}
For the remaining term $G$ of Eq.~\eqref{eq:wc-split} there is no stored
estimate. With probability $cu/d_B^2$ use $d_B^2$ fresh copies, include
$\widetilde Q_i$ in the respective maps and take $H=0$ in Eq.~\eqref{eq:wc-conditioning}. Lemma~\ref{lem:wc-pair}
controls $\widehat G-G$. To use Eq.~\eqref{eq:wc-remainder} for $G$
itself, we must relate the present decoder to $X_0=X^{[j]}$.
For the updated decoder $Y$, put $L=L_{X_0}$ and $W=LGL$. Expanding
both square roots about the same $L$ yields
\begin{align}
 Y-X
 &=(L_Y-L)^2-(L_X-L)^2+(L_Y-L_X)L+L(L_Y-L_X),\nonumber\\
 (L_Y-L_X)L^{-1}
 &=(L_Y-L_X)L_X^{-1}\big[I+(L_X-L)L^{-1}\big],\nonumber\\
 |\Tr[(Y-X)G]|
 &\leq\big[\divg(Y|X_0)+\divg(X|X_0)\big]\op W
   +2\sqrt{\divg(Y|X)}\,\hs W
   +2\sqrt{\divg(Y|X)\divg(X|X_0)}\,\op W .
 \label{eq:wc-anchor}
\end{align}
\end{samepage}
For the quadratic terms we used Eq.~\eqref{eq:wc-pair} at $X_0$,
and for the linear terms $\left|\Tr(ABC)\right|\leq\hs A\hs B\op C$.
On the event of Eq.~\eqref{eq:wc-remainder} we can now bound the
two norms of $W$ separately. On failure $\hs{L_X G L_X}\lesssim1$
by Eq.~\eqref{eq:wc-weights} and $\tn{\omega_{12}}\leq1$, so
Eq.~\eqref{eq:wc-pair} bounds the signal by $C\sqrt{d_B\divg(Y|X)}$.
Including the measurement error gives
\begin{align}
 |\Tr[(Y-X)\widehat G]|
 &\lesssim\sqrt{\divg(Y|X)}\,K
    +\Lambda_s\big[\divg(Y|X)+\divg(Y|X_0)+\divg(X|X_0)\big],\nonumber\\
 \E[K^2\mid\theta,\hist^{[j]}]
 &\lesssim \frac1{d_B}+\frac{u}{d_B w}+d_B\,O(d_B^{-20})
 \lesssim\frac{u}{d_Bw}.
 \label{eq:wc-residual}
\end{align}
On failure the contribution to $K^2$ is only $O(d_B)$ in addition
to the measurement error. Averaging this contribution in the second
line keeps the bound uniform as $\delta$ tends to zero at fixed dimension.

\begin{samepage}
We can now combine the estimates at different scales. Each band
contributes a bounded number of experiments, with probabilities
$p_e=cn_jx_l/d_B^2$ for Eq.~\eqref{eq:wc-renew} and $p_e=cu_j/d_B^2$
for Eq.~\eqref{eq:wc-residual}. Since $\sum_j u_j\lesssim1$ and
$\sum_j n_j 2^j\lesssim d^{1+\alpha}\leq d_B^2$, a sufficiently small
absolute $c$ leaves at least half the probability for the input
measurement in Eq.~\eqref{eq:wc-interference}.

Let $I$ denote the single experiment drawn in a round, independently
of the label given $\hist$. Pairing each term with its adjoint in
Eq.~\eqref{eq:wc-group} gives real coefficients $a_e$ with $|a_e|\leq2$
after extracting the weight $w_{j(e)}$ of its band. Sum over
decoder experiments and assign zero contribution to the input
experiment. By Eq.~\eqref{eq:wc-conditioning},
\begin{align}
 \sum_e a_e w_{j(e)}\re\,\E_\hist\Tr[(X^\star_\theta-X)G_{e,\theta}]
 &=\sum_e a_e w_{j(e)}\re\,\E_\hist\Tr[(Y_e-X)(\widehat G_e-H_e)]\nonumber\\
 &=\E_\hist\!\left[
 \frac{a_Iw_{j(I)}}{p_I}\re\Tr[(Y_I-X)(\widehat G_I-H_I)]\right].
 \label{eq:wc-common}
\end{align}
The factor $1/p_I$ restores the full sum at the incoming record,
with zero contribution from missing terms. As in Eq.~\eqref{eq:wc-total},
the earlier record retains its original probability.
\end{samepage}

Applying Cauchy--Schwarz jointly to all the square root terms in
Eqs.~\eqref{eq:wc-difference} and~\eqref{eq:wc-residual}, we obtain
\begin{align}
 \av\!\left[\frac{w_{j(I)}}{p_I}\sqrt{\divg(Y_I|X)}K_I\right]
 &=\av\sum_e w_{j(e)}\sqrt{\divg(Y_e|X)}K_e\nonumber\\
 &\leq\left(\av\sum_e p_e\divg(Y_e|X)\right)^{1/2}
 \left(\av\sum_e\frac{w_{j(e)}^2}{p_e}K_e^2\right)^{1/2}\nonumber\\
 &\lesssim\left\{\frac{d_B^2}{Td_B}\av\sum_{j:w_j>0}\left[
    \sum_{l=1}^3\frac{w_j^2}{n_jx_l}\frac{x_l d_B}{b_j}
     +\frac{w_j^2}{u_j}\frac{u_j}{d_Bw_j}\right]\right\}^{1/2}\nonumber\\
 &\lesssim\left\{\frac1T\av\sum_{j:w_j>0}
     \left(\frac{d_B^2 w_j^2}{n_j b_j}+w_j\right)\right\}^{1/2}
 \leq\left\{\frac1T\av\sum_{j:w_j>0}
      \left(\frac{w_j^2}{u_j}+w_j\right)\right\}^{1/2}\nonumber\\
 &\leq\left(\frac2T\av\sum_jw_j\right)^{1/2}\leq \sqrt{2/T}.
 \label{eq:wc-joint}
\end{align}
Here the first factor uses Eq.~\eqref{eq:wc-total} once for the
entire round. In the second, $w_j,u_j,b_j$ are known at $\hist^{[j]}$,
so Eqs.~\eqref{eq:wc-reuse} and~\eqref{eq:wc-residual} apply by
iterated expectation. The factor $x_l$ in the variance cancels against
the probability of measuring that interval. The remaining sum is
controlled by the total weight of the input.

\begin{samepage}
The linear divergence terms in Eq.~\eqref{eq:wc-residual} occur only at
$s\leq T^4$. At the incoming record,
$\E_\hist\divg(Y|X_0)=\divg(X|X_0)+\E_\hist\divg(Y|X)$ by the martingale
property. At any fixed scale the expected divergence from the initial
decoder to a round is bounded by the expected increment of $R$ over
the whole block. Summing over $Tn_j$ blocks gives
$\av\divg(X|X^{[j]})\leq d_B/(Tn_j)$. Summing over the remainder
experiments $\mathrm R$, using $w\leq u$, $p_e=cu/d_B^2$ and
Eq.~\eqref{eq:wc-total}, we obtain
\begin{align}
 &\av\sum_{\rm R}w\Lambda_s
  \big[\divg(Y|X)+\divg(Y|X_0)+\divg(X|X_0)\big]\nonumber\\
 &\quad\lesssim
 \frac{\max_{s\leq T^4}s^\beta}{d_B}\av\sum_{\rm R}u\divg(Y|X)
 +\sum_{2^j\leq T^4}\frac{2^{j\beta}}{d_B}\frac{d_B}{Tn_j}
 \nonumber\\
 &\quad\lesssim
 \frac{T^{4\beta}}{d_B}\frac{d_B^2}{c}\frac{1}{T d_B}
 +\frac1T\sum_{2^j\leq T^4}2^{j(\beta-\alpha)}
 \lesssim T^{-1+4\beta}+T^{-1+4(\beta-\alpha)}
 =T^{-1/2}+T^{-5/8}.
 \label{eq:wc-joint-rest}
\end{align}
\end{samepage}
Equations~\eqref{eq:wc-large}, \eqref{eq:wc-joint} and~\eqref{eq:wc-joint-rest}
bound the contribution of $S$ in Eq.~\eqref{eq:wc-group}.
Restoring the square in Eq.~\eqref{eq:wc-approx} and the current
input using Eqs.~\eqref{eq:wc-compression} and~\eqref{eq:wc-freeze}, we obtain
\begin{align*}
 \av\Tr[(X^\star_\theta-X)rJr]
 &\leq \av\Tr[(X^\star_\theta-X)S]
   +\av\hs{\sqrt{X^\star_\theta}(z-A)\sqrt J}^2+4\av\tn{r-z}\\
 &\lesssim T^{-1/2}+\sum_{2^j>T^4}2^{-j/8}
 +\left(\sum_{2^j\geq T^2}2^{-j/8}\right)^2+\sum_{j=0}^k(Tn_j)^{-1/2}
 \lesssim T^{-1/2}.
\end{align*}
Together with Eq.~\eqref{eq:wc-input}, this bounds the ensemble average in Eq.~\eqref{eq:wc-two} by $O(T^{-1/2})$.

\begin{samepage}
The query limit in Eq.~\eqref{eq:wc-task} must hold on every branch.
The preliminary measurements cost $O(b_j)$ per block of $d_B^2/n_j$
rounds. Spreading this cost uniformly over the block gives a total
of $O(\sum_{t=1}^M\sum_j u_j(t))=O(Td_B^2)$ on each branch, where
$u_j(t)$ is the value stored at round $t$. For the experiment drawn
in round $t$, let $C_t$ be its query count and $\hist_t$ the record
just before the draw. Since $b_j/x_l\geq d_B^2/s^{1+2\alpha}\geq1$,
we have $0\leq C_t\leq C_0 d_B^2$ and
\begin{align*}
 \E_{\hist_t} C_t
 &\lesssim 1+\sum_j\left[\sum_{l=1}^3\frac{c n_jx_l}{d_B^2}
       \left\lceil\frac{b_j}{x_l}\right\rceil
     +\frac{cu_j}{d_B^2}d_B^2\right]
 \lesssim 1+\sum_j\left(\frac{n_j b_j}{d_B^2}+u_j\right)
 \lesssim 1+\sum_j u_j\lesssim1 .
\end{align*}
It follows that
$\E_{\hist_t}e^{C_t/(C_0d_B^2)}
\leq1+(e-1)\E_{\hist_t}C_t/(C_0d_B^2)\leq e^{C_1/d_B^2}$
by convexity on $[0,1]$. Successive conditioning gives
\begin{align}
 \pr\!\left\{\sum_{t=1}^{T d_B^2}C_t>C_0(C_1+1)Td_B^2\right\}
 &\leq e^{-(C_1+1)T}\E\exp\left(\sum_{t=1}^{T d_B^2}\frac{C_t}{C_0d_B^2}\right)
 \leq e^{-(C_1+1)T+C_1T}=e^{-T}.
 \label{eq:wc-cap}
\end{align}
Stop before exceeding
this limit and use a fixed decoder, also used on histories of zero prior
probability. Since the score lies in $[0,1]$, stopping changes its prior
mean by at most $e^{-T}$. The resulting cap $q=O(Td_B^2)$ is uniform
over ensembles.
\end{samepage}

The protocol still depends on the ensemble. To remove this dependence
let $\mathcal C_q$ consist of process matrices of finite mixtures of
adaptive calibration circuits using only encoded probes before the
data arrive, followed by a decoder chosen from the record.
Pad shorter branches with unused encoded queries as in Sec.~S1.
In the vectorization convention of Sec.~S1,
define $Z_{\N,\sigma}=\sum_i\ketket{\sigma V^\dagger N_i^\dagger}
\!\brabra{\sigma V^\dagger N_i^\dagger}$ on $BL$.
By Eqs.~\eqref{eq:process} and~\eqref{eq:wc-choi}, the score on each
pair is linear in $W$,
\begin{align}
 \Fe(\sigma,\B_\N\circ\N\circ\V)
 &=\sum_{i,\mu}|\Tr(\sigma D_\mu N_i V)|^2
 =\Tr[Z_{\N,\sigma}J^{\B_\N}_{BL}]
 =\Tr\!\left[W\left(Z_{\N,\sigma}\otimes
                [(J^\N)^T]^{\otimes q}\right)\right],
 \label{eq:wc-linear}
\end{align}
where the $D_\mu$ describe the decoder $\B_\N^W$ induced by $W$.
If $S_{L'B}$ interchanges the two factors and identifies $L'$ with
$L$ in the chosen basis, then
$Z_{\N,\sigma}=(I_B\otimes\sigma)S_{L'B}J^T S_{L'B}^\dagger(I_B\otimes\sigma)$,
with $J=J^{\N\circ\V}$. Hence this operator is continuous in the
pair $(\N,\sigma)$. The optimum $\Fbest(\N)$ is also continuous,
since both optimizations are over fixed compact sets.

\begin{samepage}
Averaging over a prior in Eq.~\eqref{eq:wc-linear} amounts to taking
a convex combination of the score operators together with their
corresponding optima. Consider the compact convex set
\begin{align*}
 \mathcal H=\operatorname{conv}\left\{\left(\Fbest(\N),
 Z_{\N,\sigma}\otimes[(J^\N)^T]^{\otimes q}\right)
 \,\middle|\,\N:B\to B\ \text{a channel},\ \sigma\ \text{a state on }L\right\}.
\end{align*}
Each point represents a finite prior, and the payoff is affine separately in
the process matrix and the pair in $\mathcal H$. Since $\mathcal C_q$
is convex, the minimax theorem~\cite{SionWC} gives
\begin{align}
 \inf_{W\in\mathcal C_q}\max_{(a,B)\in\mathcal H}[a-\Tr(WB)]
 &=\max_{(a,B)\in\mathcal H}\inf_{W\in\mathcal C_q}[a-\Tr(WB)]
 \leq C_2/\sqrt T .
 \label{eq:wc-minimax}
\end{align}
The inequality is the ensemble bound for the capped protocol.
Choose a finite mixture within $1/\sqrt T$ of the infimum. Each
constituent circuit obeys the same query limit, so the receiver can
implement the mixture by a private random choice.
Averaging over the record gives a single decoder $\B_\N$ for each
$\N$. Taking the minimum over logical inputs only after this average,
we obtain
\begin{align}
 \sup_\N\big[\Fbest(\N)-\Fwc(\B_\N\circ\N\circ\V)\big]
 &=\sup_{\N,\sigma}\big[\Fbest(\N)-\Fe(\sigma,\B_\N\circ\N\circ\V)\big]
 \leq\frac{C_2+1}{\sqrt T}.
 \label{eq:wc-close}
\end{align}
Choosing $T=\lceil(C_2+1)^2/\delta^2\rceil$ gives
$q=O(d_B^2/\delta^2)$ and completes the proof of Theorem~\ref{thm:wc}.
Thus protecting every logical input with a single decoder requires the
same asymptotic number of queries as the Bell test in Sec.~S3.

\end{samepage}

\clearpage
\bibliographystyle{apsrev4-2-compact}
\renewcommand{\encodingdefault}{T1}\normalfont
\renewcommand{\bibfont}{\linespread{1}\fontsize{9}{10}\selectfont}
\raggedright
\bibliography{ref}